\documentclass[twoside, reqno]{amsart}
\usepackage{upgreek}
\usepackage{amssymb}
\usepackage{amsfonts}
\usepackage{graphicx}
\usepackage{psfrag}
\usepackage{float}
\usepackage{subcaption}
\usepackage{amsmath}
\usepackage{amsthm}
\usepackage{physics}
\usepackage{enumitem}
\usepackage{ mathrsfs}
\usepackage[pagewise]{lineno}

\usepackage[left=2.5cm, right=2.5cm, top=3cm, bottom=2.5cm]{geometry}
\usepackage[colorlinks=true,linkcolor=blue,citecolor=blue,urlcolor=blue,pdfstartview=FitV]{hyperref}
\usepackage{cleveref}

\usepackage{amsfonts, amssymb, amsmath, amsthm, mathrsfs, bbm, cjhebrew, gensymb, textcomp, mathtools, dsfont,tikz}
\usepackage[normalem]{ulem}

\theoremstyle{plain}
\newtheorem{theorem}{Theorem}[section]

\newtheorem{proposition}[theorem]{Proposition}
\newtheorem{coro}[theorem]{Corollary}
\theoremstyle{definition}

\newtheoremstyle{myremark}
  {3pt}
  {3pt}
  {\normalfont}
  {}
  {\bfseries}
  {.}
  {0.5em}
  {}

\theoremstyle{myremark}
\newtheorem{remark}{Remark}[section]

\numberwithin{equation}{section}

\makeatletter

\def\Tr@nsmogrify#1#2.{\expandafter\newcommand\csname #1#2\endcsname
{\mathchardef\Tr@ns@temp=\mathcode\lccode`#1\relax
\mathcode\lccode`#1=\mathcode`#1\lowercase{\csname#1#2\endcsname}\mathcode\lccode`#1=\Tr@ns@temp\relax}}

\@for\x:=Sin,Cos,Max,Min,Lim,Limsup,Liminf,Inf\do{\expandafter\Tr@nsmogrify \x.}

\makeatother

\newcommand{\ka}{\kappa}

\newcommand{\E}{\mathfrak{E}}

\newcommand{\ex}{\mathrm{e}}
\newcommand{\es}{\mathsf{e}}

\newcommand{\ckr}{c_{\mathrm{Kr}}}
\newcommand{\Gd}{G_{f}}
\newcommand{\Gs}{G_{\Phi}}

\newcommand{\bkap}{\bar{\kap}_{f}}
\newcommand{\kapb}{\underline{\kap}_f}
\newcommand{\bkaps}{\bar{\kap}_{\Phi}}
\newcommand{\kapbs}{\underline{\kap}_\Phi}

\newcommand{\NN}{\mathbb{N}}

\newcommand{\RR}{\mathbb{R}}

\newcommand{\Acal}{\mathcal{A}}

\newcommand{\Lcal}{\mathcal{L}}

\newcommand{\kap}{\kappa}

\begin{document}

\title[2D turbulence with mixed forcing]{An effective Grashof number for two-dimensional turbulence with mixed stochastic and deterministic forcing}

\author{Chengzhang Fu$^{1}$}
\address{$^1$ Department of Mathematics and Statistics, 
McMaster University, Hamilton, Ontario}
\author{Michael S. Jolly$^{2}$}
\address{$^2$ Department of Mathematics, Indiana University, Bloomington, IN}
\author{Ricardo M. S. Rosa$^{3,\dagger}$}
\address{$^{3}$ Instituto de Matem\'atica, Universidade Federal do Rio de Janeiro, Rio de Janeiro, Brazil}
\thanks{$^{\dagger}$Corresponding author.}

\email[C. Fu]{fuc49@mcmaster.ca}
\email[M. S. Jolly]{msjolly@iu.edu}
\email[R. M. S. Rosa]{rrosa@im.ufrj.br}

\thanks{C.F. was supported by a Britton Postdoctoral Fellowship at McMaster University. M.S.J. was supported by Simons grant MP-TSM-00002337. R.M.S.R. was supported by the grants Coordena\c{c}\~ao de Aperfei\c{c}oamento de Pessoal de N\'{\i}vel Superior (CAPES), Brasil, no. 001, and Conselho Nacional de Desenvolvimento Cient\'{\i}fico e Tecnol\'ogico (CNPq), Bras\'{\i}lia, Brasil, no. 408751/2023-1. 
The computational component was supported in part by Lilly Endowment, Inc., through its support for the Indiana University Pervasive Technology Institute.}

\begin{abstract}
The different effects of deterministic and stochastic forcing on the features of 2D turbulence are analyzed.  Estimates for the dissipation wavenumber  and enstrophy injection rate are quantified in terms of the classical Grashof number for deterministic forces and an analogous Grashof number in the stochastic case. A particular combination of the two is introduced as an effective Grashof number for the case of mixed forcing. A high-pass Taylor-like wavenumber is shown to be a good proxy for the presence of a pronounced enstrophy cascade with stochastic forcing.  Numerical computations are presented to illustrate the rigorous results and compare the different scalings of the dimension of the (random) global  attractor 
suggested by the Landau--Lifshitz degrees of freedom. \end{abstract}
\maketitle
\today

\section{Introduction}

It is common to model two-dimensional turbulence by the Navier--Stokes equations with an external force that is deterministic, stochastic, or a mix of the two \cite{PhysRevE,BalciFoiasJollyRosa2010,Brzezniak18,CONSTANTIN1988284,Dascaliuc2008,foias2005kraichnan,FJMR2002,HairerMattingly2006,KuksinShirikyan2012,LiuLu2025}. It is expected that the stronger the forcing term and/or the smaller the kinematic viscosity, the ``more turbulent'' the flow is. For numerical purposes, a fundamental problem is to relate these parameters of the flow, which are given a~priori and, thus, controllable, with their effect on the dynamics of the flow, such as the energy and enstrophy transfer rates, the extent of the inertial ranges, the location of the dissipation scales, the total energy dissipation rate, the total enstrophy dissipation rate, and so on. These relations also depend on the type of force used.  This paper studies the different ways in which the features of turbulence respond to these two types of forces, separately or combined. In particular, we identify a single \emph{effective} Grashof number $G_{\mathrm{eff}}$, given in \eqref{G_eff}, that directly measures the combined effect of the deterministic and stochastic forces on the hallmarks of turbulent flows (see e.g. \eqref{ketadeponGeff}). This effective Grashof number correlates better with the parameters of turbulent flows not only in the mixed force case but also when the force is purely deterministic or purely stochastic.

Two-dimensional viscous flows are largely affected by the dynamics of two quantities that are invariants in the inviscid, unforced case, namely kinetic energy (i.e. mean-square velocity) and enstrophy (i.e. mean-square vorticity). In Kraichnan's theory of two-dimensional turbulence \cite{K67}, the presence of the viscous term and of a forcing term concentrated on intermediate scales leads to a double-cascade scenario, where kinetic energy is mostly transferred from intermediate to larger length scales of the flow, while mean-square vorticity is mostly transferred from intermediate to smaller length scales. Conversely, in terms of wavenumbers denoted $\ka$, these correspond to a downward transfer of kinetic energy and an upward transfer of enstrophy, with dissipation occurring predominantly at their respective terminal scales.

When the forcing is relatively large, or, equivalently, when viscosity is relatively small, the rates of transfer (or fluxes) of kinetic energy and of enstrophy are nearly constant within certain ``inertial'' ranges of wavenumbers, which are known as the (inverse) energy cascade and the (direct) enstrophy cascade. These cascades are a signature of two-dimensional turbulence, and simulating them is of major interest.

In the general case of a mixed force, the equations can be written as a stochastic differential equation in a functional space as
\begin{equation} \label{eqnsemixed}
    du + (\nu Au + B(u,u))\,dt = f\,dt + \zeta \Phi\, dW_t,
\end{equation}
where $u$ is periodic with period $L$ in both directions.  See Section \ref{sect:prelim} for details of each term.

Among the fundamental quantities of turbulence are the mean kinetic energy dissipation rate $\epsilon$, the mean enstrophy dissipation rate $\eta $, the Kraichnan dissipation wavenumber $\kappa_\eta = (\eta/\nu^3)^{1/6}$, and the mean enstrophy flux $\langle\E_\kappa \rangle$ towards modes with wavenumbers larger than a given wavenumber $\kappa$. For a deterministic force restricted to a wavenumber range $(\underline\kappa_f, \bar\kappa_f]$ and a stochastic force restricted to a wavenumber range $(\underline\kappa_\Phi, \bar\kappa_\Phi]$, we expect that, for relatively strong forces, the dissipation wavenumber $\kappa_\eta$ is relatively large, the inertial range, denoted $[\underline\ka_i,\bar\ka_i]$, is relatively wide, and the mean enstrophy flux $\langle\E_\kappa \rangle \approx \eta$ is nearly constant and approximately equal to the enstrophy dissipation rate $\eta$ within the inertial range.
Here $\langle \cdot \rangle$ is an ensemble average or an asymptotic time average, as explained in Section \ref{sect:prelim}.

A usual nondimensional measure of the combined effect of a deterministic forcing term and the viscosity is the (deterministic) Grashof number
\begin{equation} 
    \Gd = \frac{|f|}{\ka_0^2\nu^2}\;,
    \qquad\text{where } \ka_0=\frac{2\pi}{L}.
\end{equation}
Apart from some pathological cases \cite{Marchioro1986,Marchioro1987}, it is expected that the larger the Grashof number, the wider the inertial range and the larger the dissipation wavenumber. A similar nondimensional Grashof number can be defined for the stochastic term, namely
\begin{equation} 
    \Gs = \frac{\zeta\|A^{1/2}\Phi\|_{\textrm{HS}}}{\ka_0^2\nu^{3/2}},
\end{equation}
where $A^{1/2}$ is the square root of the positive self-adjoint Stokes operator $A$, and $\|\cdot\|_{\textrm{HS}}$ denotes the Hilbert--Schmidt operator norm of $\Phi$.

Our aim is, more precisely, to compare the effects of the two types of Grashof numbers, $\Gd$ and $\Gs$. We specifically look for the difference between how the dissipation wavenumber $\kappa_\eta$ scales with  $\Gd$ as opposed to $\Gs$, in turbulent flows. To this end, we derive a number of theoretical results establishing relations between these nondimensional numbers and the mean characteristic quantities of the flow. We also present several numerical simulations exploring these relations. In the numerical simulations, we focus on the enstrophy cascade, and set the forcing wavenumber not too far from the smallest wavenumber. An inverse energy cascade is not evident in this case, but the direct enstrophy cascade can be readily seen. This choice of wavenumbers allows us to simulate a wide enstrophy inertial range without too much computational burden. For a well-defined dual cascade simulation, see \cite{PhysRevE}.

One difficulty in comparing the effects of $\Gs$ and $\Gd$ is that they are related to the enstrophy balance equations in different ways. In the purely stochastic case, the enstrophy balance equation takes the form
\begin{equation}
    \nu \langle |Au|^2 \rangle = \tfrac12 \zeta^2 \|A^{1/2}\Phi\|_{\textrm{HS}}^2= \tfrac12 \nu^3\kappa_0^4\Gs^2\;.
\end{equation}
The left-hand side is the enstrophy dissipation term and the right-hand side is the enstrophy injection rate, which are in equilibrium in a statistically stationary regime. In this case, the stochastic Grashof number $\Gs$ is directly related to the enstrophy injection rate.

On the other hand, in the purely deterministic case, the enstrophy balance equation takes the form
\begin{equation}
    \nu \langle |Au|^2 \rangle = \langle (Au,f) \rangle,
\end{equation}
and we see that the enstrophy injection rate $\langle (Au,f) \rangle$ is not directly related to the deterministic Grashof number $\Gd$. Nevertheless, $\Gd$ is usually taken as a measure of the strength of $f$. When we want to compare both Grashof numbers, however, we need to account for exactly how they affect the corresponding enstrophy injection rates. For that, we introduce the \emph{relative mean enstrophy injection rate}
\begin{equation} \label{GammaDef}
    \Gamma = \frac{\nu \langle (f, Au) \rangle}{|f|^2},
\end{equation}
so that the balance equation can be written as
\begin{equation}
    \nu \langle |Au|^2 \rangle = \Gamma \frac{|f|^2}{\nu}=\Gamma \nu^3\kappa_0^4\Gd^2.
\end{equation}
Theorem~\ref{GammaEst} establishes that, in the purely deterministic case with $f\ne0$, one has $\Gamma\leq1$ and, if $\Gd \geq 1$, one also has $\Gd^{-1}\lesssim\Gamma$. Moreover, if the $\kappa^{-3}$ spectrum holds within a sufficiently wide enstrophy inertial range and the remaining assumptions of Theorem~\ref{thm:keta4} hold, then $\Gamma\sim\Gd^{-1/2}$ up to logarithmic corrections and factors of $(\bkap/\ka_0)$
(see \eqref{Gammapower}). The latter relation is confirmed numerically in Section \ref{Num:2} (see Figure \ref{Fig:kappaeta} (left)). It is associated with the previously known results \cite{FJMR2003, Dascaliuc2008} that, in turbulent flows, it is expected that $\eta / \kappa_0^6 \nu^3 \sim \Gd^{3/2}$ and $\kappa_\eta / \kappa_0 \sim \Gd^{1/4}$, up to logarithmic corrections. This is in contrast with the purely stochastic case, where the enstrophy balance yields precisely $\eta / \kappa_0^6 \nu^3 = (1/2)\Gs^2$ and $\kappa_\eta / \kappa_0 = (1/2)^{1/6}\Gs^{1/3}$ (see Theorem \ref{Thm:pure_sto}).

Another major difference between the purely deterministic and the purely stochastic cases is how they affect the Taylor-like wavenumber $\kappa_\sigma$ given by $\kappa_\sigma^2 = \langle |Au|^2 \rangle / \langle |A^{1/2}u|^2 \rangle$. This is the two-dimensional enstrophy-related analogue of the Taylor wavenumber defined by $\kappa_\tau^2 = \langle |A^{1/2}u|^2 \rangle / \langle |u|^2 \rangle$ that appears in the three-dimensional case. In three dimensions, a relatively large value of $\kappa_\tau$ is associated with a direct energy cascade. This has been proved rigorously in \cite{FMRT2001c}. Likewise, in the two-dimensional case with a deterministic force, it has been proved \cite{FJMR2002,Dascaliuc2008} that a relatively large value of $\kappa_\sigma$ is related to a direct enstrophy cascade, and that $\kappa_\sigma$ correlates well with $\kappa_\eta$. In the purely stochastic case, however, the value of $\kappa_\sigma$ is pinned to the forcing wavenumbers, with, more precisely, $\kappa_\sigma = \|A^{1/2}\Phi\|_{\textrm{HS}}/\|\Phi\|_{\textrm{HS}}$, hence $\underline\kappa_\Phi \leq \kappa_\sigma \leq \bar\kappa_\Phi$, as proved in Theorem \ref{Thm:pure_sto}.

In order to clarify this constraint and to better evaluate the existence of an enstrophy cascade, we define the high-pass Taylor-like wavenumber
\begin{equation}
    \kappa_{\sigma, \kappa}^2 = \frac{\langle |A Q_\kappa u|^2\rangle}{\langle |A^{1/2} Q_\kappa u|^2 \rangle},
\end{equation}
where $Q_\kappa = I - P_\kappa$, and $P_\kappa$ is the orthogonal projector onto the modes with wavenumbers less than or equal to $\kappa$.

We then show in Theorem \ref{cascadehighpass} that, with $\overline{\kappa}_{\textrm{m}} = \max\left\{\bkap,\bkaps\right\}$, a relatively large value of $\kappa_{\sigma,\overline{\kappa}_{\textrm{m}}}$ implies that the enstrophy flux is nearly constant over a significantly wide inertial range. We also prove in
Theorem \ref{thmhighpassksigmaketa} that the high-pass wavenumber $\kappa_{\sigma, \underline{\kappa}_i}$ scales with $\underline{\kappa}_i$ and $\kappa_\eta$, up to logarithmic corrections. These rigorous results are verified and illustrated numerically in Sections~\ref{seccomputedenstrophyflux} and \ref{num_wave_rel}.

The results in Theorems \ref{cascadehighpass} and \ref{thmhighpassksigmaketa} regarding the high-pass Taylor-like wavenumber and the enstrophy cascade are valid, in fact, in the more general case of mixed deterministic and stochastic forcing. In that case, the enstrophy balance equation reads as
\begin{equation}
    \nu \langle |Au|^2 \rangle = \langle (Au,f) \rangle + \tfrac12 \zeta^2 \|A^{1/2}\Phi\|_{\textrm{HS}}^2,
\end{equation}
which is proportional to the nondimensional quantity $\Gamma \Gd^2 + (1/2)\Gs^2$. The fact that $\Gamma \sim \Gd^{-1/2}$ for turbulent flows in the purely deterministic case (see \eqref{Gammapower}) suggests that an \emph{effective} Grashof number for the mixed case should be defined in terms of $\Gd^{3/2} + \Gs^2$. In that regard, we show, in Corollary \ref{corokappaetaGeff2} and in Theorem \ref{thmkappaetaGefflowerbound} that, in turbulent flows,
\begin{equation}
    \frac{\Gs}{G_{\mathrm{eff}}} \frac{G_{\mathrm{eff}}^{1/3}}
{\left(1+\ln G_{\mathrm{eff}}^{2/3}\right)^{1/4}} \lesssim \frac{\kappa_\eta}{\kappa_0} \lesssim \left( 1 + \ln G_{\mathrm{eff}}^{2/3}\right)^{1/8} G_{\mathrm{eff}}^{1/3}
\end{equation}
for an \emph{effective} Grashof number defined by
\begin{equation} \label{G_eff}
    G_{\mathrm{eff}} = \left(\left(\frac{\bar\ka_f}{\kappa_0}\right)^{3/2}\Gd^{3/2} + \Gs^2\right)^{1/2}. 
\end{equation}
This is expected to correlate better with $\kappa_\eta$ than the more naive choice $\Gd + \Gs$. Indeed, numerical results support this definition, indicating that 
\begin{equation}
    \label{ketadeponGeff}
    \frac{\kappa_\eta}{\kappa_0} \sim G_{\mathrm{eff}}^{1/3}
\end{equation}
up to a logarithmic correction (see Figures \ref{Fig:Geff} and \ref{Fig:Geff_total48}).

\section{Mathematical preliminaries}\label{sect:prelim}

We start with the mathematical setting and some background results.

\subsection{Functional Setting}
We consider the two-dimensional incompressible Navier--Stokes equations (NSE)
\[
\frac{\partial u}{\partial t}
-\nu \Delta u
+(u\cdot\nabla)u
+\nabla p
=F,
\qquad
\nabla\cdot u=0,
\]
on $\Omega=(0,L)^2$ with periodic boundary conditions, subject to the zero-mean and initial conditions
\[
\int_\Omega u\,dx=0,
\qquad
\int_\Omega F\,dx=0,
\qquad
u(x,0)=u_0(x).
\]

Let $H$ denote the space of square-integrable, divergence-free, mean-zero periodic vector fields on $\Omega$. Applying the Leray projector $\mathcal{P}$ onto $H$, the NSE can be written in the abstract form
\begin{equation}\label{eq:det}
\frac{du}{dt}
+\nu Au
+B(u,u)
=f,
\end{equation}
where
\[
A=-\mathcal{P}\Delta,
\qquad
B(u,v)=\mathcal{P}((u\cdot\nabla)v),
\qquad
f=\mathcal{P} F.
\]
The inner product and norm on $H$ are
\[
(u,v)=\int_{\Omega}u(x)\cdot v(x)\,dx,
\qquad
|u|=(u,u)^{1/2}.
\]
Every $u\in H$ admits the Fourier representation
\[
u
=
\sum_{k\in\mathbb Z^2\setminus\{0\}}
\hat u_k e^{i\kappa_0 k\cdot x},
\qquad
k\cdot\hat u_k=0,
\qquad
\hat u_{-k}=\overline{\hat u_k},
\]
where $\kappa_0=2\pi/L$.
Parseval's identity takes the form
\[
|u|^2
=
L^2
\sum_{k\in\mathbb Z^2\setminus\{0\}}
|\hat u_k|^2.
\]

The Stokes operator $A$ is positive and self-adjoint with eigenvalues
\[
0<\lambda_0=\kappa_0^2
\le \lambda_1\le \lambda_2\le\cdots,
\]
and corresponding orthonormal eigenfunctions $\{w_j\}_{j=0}^\infty$. Thus,
\[
u=\sum_{j=0}^\infty (u,w_j)w_j,
\qquad
A^s w_j=\lambda_j^s w_j,
\quad s > 0,
\]
while for $\kappa>0$ we define
\[
P_\kappa u
=
\sum_{\lambda_j\le \kappa^2}(u,w_j)w_j,
\qquad
Q_\kappa=I-P_\kappa,
\qquad
u_{\kappa,\kappa'}
=
(P_{\kappa'}-P_\kappa)u.
\]
We consider deterministic forcing supported on the Fourier modes
\[
f
=
\sum_{\kapb < \ka_0|k| \le \bkap}
\hat f_k e^{i\ka_0k\cdot x}
,
\]
where $0<\kapb<\bkap$. 
\subsection{Basic setup for the stochastic NSE}
The stochastic system with additive white noise forcing is
\begin{equation} \label{eq:wnoise}
du + (\nu Au + B(u,u))\,dt
=
f\,dt + \zeta \Phi\, dW_t,
\end{equation}
where $\zeta\geq 0$ is the noise amplitude, and $W_t$ is a standard Wiener process in $\mathbb{R}^{2m}$. The linear operator
\[
\Phi:\mathbb{R}^{2m}\to H
\]
injects independent noise components into the prescribed Fourier modes. The stochastic forcing is applied only in a subset $K$ of wavevectors satisfying
\[
\kapbs^2 < \ka_0^2( k_x^2 + k_y^2) \le \bkaps^2
\quad \text{(i.e., } \kapbs < \ka_0|k| \le \bkaps \text{)}.
\]
Let $K_+=\left\{ k \in K\ \vert \  k=(0,k_y), k_y >0 \text{ or } k=(k_x,k_y), k_x>0\right\}$. Thus $K_+$ contains half of the modes in $K$, $|K_+|=m$, and the noise on the remaining half is determined by conjugacy to ensure real-valued noise. Each mode in $K_+$ has two independent real Brownian components, driving the real and imaginary parts of its noise coefficient. It is then natural to represent the noise using two independent Brownian motions for each mode. In that case, the stochastic NSE may be written as
\begin{equation} \label{sto_noise}
du + (\nu Au + B(u,u))\,dt
=
f\,dt
+
\zeta
\sum_{k\in K_+}
\left(
\es_k\, d\beta_t^{(k)}
-
\,\es_{-k}\, \overline{d\beta_t^{(k)}}
\right),
\end{equation}
where
\[
    \es_k(x)
    =
    \frac{k^\perp}{|k|}
    e^{i\kappa_0 k\cdot x},
    \qquad
    k^\perp=(-k_y,k_x)\;,
\] 
and
$
    d\beta_t^{(k)} = d\beta_t^{(k,1)} + i\,d\beta_t^{(k,2)},
$
for mutually independent standard Brownian motions $\{\beta_t^{(k,1)}\}_{k\in K_+}$ and $\{\beta_t^{(k,2)}\}_{k\in K_+}$. Since $\es_{-k}=-\overline{\es_k}$, this  preserves the reality condition for the velocity field. For $h=(h^{(k,1)},h^{(k,2)})_{k\in K_+}\in\mathbb{R}^{2m}$, the corresponding linear operator is given by
\begin{equation} \label{phi_def_speci}
    \Phi h
    =\sum_{k\in K_+}
    \left(\es_kh^{(k)}-\es_{-k}\overline{h^{(k)}}\right),
    \qquad h^{(k)}=h^{(k,1)}+i\,h^{(k,2)}.
\end{equation}
With this definition, $\Phi$ is dimensionless.

We will use the following form of It\^o's formula; see, for example,
\cite{DaPratoZabczyk2014}. Let $u$ be an
$H$-valued It\^o process of the form
\[
    du = F\,dt + \zeta \Phi\,dW_t,
\]
where $W_t$ and $\Phi$ are as defined before. It\^o's formula is the
stochastic analogue of the chain rule. In this paper, we use it only for quadratic functionals of the form $\frac12 |\Lcal u|^2$, where $\Lcal$ is a linear operator. Formally, It\^o's formula gives
\[
    d\left(\frac12 |\Lcal u|^2\right)
    =
    (\Lcal u,\Lcal F)\,dt
    +
    \zeta (\Lcal u,\Lcal \Phi\,dW)
    +
    \tfrac12 \zeta^2\|\Lcal \Phi\|_{\mathrm{HS}}^2\,dt .
\]
The last term is the It\^o correction, which arises from the quadratic variation of the noise. We have
\[
\|\Lcal\Phi\|_{\mathrm{HS}}^2
=\operatorname{Tr}
\bigl((\Lcal\Phi)^*(\Lcal\Phi)\bigr),
\]
where $*$ denotes the adjoint and the trace is taken on the noise space $\mathbb{R}^{2m}$. In the applications, we take $\Lcal = I$ and $\Lcal = A^{1/2}$, corresponding, respectively, to the energy and enstrophy balances.

\subsection{Invariant measures and mean quantities}

The deterministic two-dimensional NSE possess a global attractor and admit invariant probability measures \cite{bercovici1995exponential,FMRT2001}. An invariant probability measure $\mu$ associated with a given trajectory can be constructed using a generalized limit, so that 
\[
\int_H \varphi(u)\,d\mu(u)
=
\operatorname*{Lim}_{T\to\infty}
\frac{1}{T}
\int_0^T
\varphi(u(t))\,dt,
\]
where $\varphi$ is a suitable test function and $\operatorname*{Lim}$ is a generalized limit constructed through the Hahn--Banach Theorem, which agrees with the ordinary limit whenever it exists. The Birkhoff Ergodic Theorem \cite{dunford1963linear2} guarantees that the ordinary limit exists for $\mu$-almost every trajectory, whenever $\varphi$ is continuous and bounded. The associated invariant measure is obtained through the Riesz--Markov--Kakutani Representation Theorem and may depend on the trajectory and the chosen generalized limit (see [14] for more details). 

In the stochastic case, a similar result can be achieved via the Krylov--Bogoliubov construction of limits of time averages of probability distributions \cite{KuksinShirikyan2012,DaPratoZabczyk2014}, in which Prokhorov's theorem \cite{Prokhorov1956} provides the required tightness . The stochastically forced wavevectors used here generate $\mathbb{Z}^2$ through integer linear combinations and include wavevectors of different lengths, with both real and imaginary components forced nontrivially. For $\zeta>0$, these conditions ensure uniqueness of the invariant measure and ergodicity in the purely stochastic case \cite{HairerMattingly2006}. The mixed case is covered in \cite{LiuLu2025}, where quasi-periodic deterministic forcing is considered together with degenerate additive stochastic forcing. Our smooth, time-independent forcing $f$ is a special case of their framework. Under the conditions on the forced modes stated above and for $\zeta>0$, their result yields a unique invariant probability measure for the mixed system. The probability distribution of the solution converges exponentially to this invariant measure in a weighted Wasserstein distance, implying mixing and, in particular, ergodicity of the mixed-force system. In particular, the ordinary limit of time averages equals $\langle\varphi\rangle$ for $\mu$-almost every initial condition and almost every realization of the noise.

In any case, the long-time statistical properties of the flow can be characterized through ensemble averages with respect to invariant measures. With this in mind, for any $\mu$-integrable observable $\varphi$, we define
\[
\langle \varphi \rangle
=
\int_H \varphi(u)\,d\mu(u),
\]
where $\mu$ is an invariant probability measure associated with the dynamics. 

In the numerical computations, these quantities are approximated by sufficiently long time averages (see \cite{foias2005kraichnan} for a study of the error).  This approach is applied to the random attractor in the case of the stochastic NSE, whose fibers are the attracting sets associated with each realization of the noise \cite{Crauel94}.

\subsection{Order relations}

We denote order-relation symbols as follows. Let $a$ and $b$ be two physical quantities with the same physical dimensions. We say that $0 < a \ll b$ when there exists a small nondimensional quantity $0 < \delta < 1$ (e.g. $\delta = 10^{-j}$, for some $j\in\NN$) such that $0 \leq a/b < \delta$, with $\delta$ universal in the sense of being independent of any physical parameter in the system. We write $a \lessapprox b$ when $a/b \leq 1 + \delta$ for a small universal nondimensional quantity $0 < \delta < 1$ and  write $a\approx b$ when both $a \lessapprox b$ and $b \lessapprox a$ hold. We distinguish the above from the less sharp relation $a \lesssim b$ to be written when there exists a nondimensional universal quantity $C > 0$ such that $a/b \leq C$, along with $a\sim b$, written when both $a \lesssim b$ and $b \lesssim a$ hold. 
When $a$ and $b$ do not necessarily have the same dimension but they scale in a similar way when other dimensional parameters are kept fixed, we use the notation $a \propto b$, meaning, more precisely, that there exist possibly dimensional quantities $D_1$ and $D_2$ independent of $a$ and $b$ such that $D_1 b \leq a \leq D_2 b$.

\section{Prior results}
We define the mean (twice) kinetic energy, energy dissipation rate, and enstrophy dissipation rate, each per unit mass, by 
\[
\ex=\kappa_0^2\langle |u|^2\rangle,
\qquad
\epsilon=\nu\kappa_0^2\langle |A^{1/2}u|^2\rangle,
\qquad
\eta=\nu \kappa_0^2\langle |Au|^2\rangle.
\]

\subsection{Energy Spectrum and the Inertial Range}

In turbulence theory, it is customary to interpret mean values of shell-localized quantities in terms of an energy spectrum \cite{Frisch1995, Lesieur2008, FMRT2001, FJMR2002, Dascaliuc2008}. The averaged energy per unit mass contained in a shell of wavenumbers 
$$
4\pi^2\sum_{\ka \le \ka_0|k| < 2\ka} \langle|\hat u_k|^2\rangle
$$
may be viewed as a discrete approximation to a spectral density $\mathcal{E}(\kappa)$ integrated over a wavenumber range of width $\kappa$, i.e., it amounts to a Riemann sum approximation of the integral
\[
\int_{\ka}^{2\ka} \mathcal{E} (\chi) d\chi .
\]

In Kraichnan's theory of two-dimensional turbulence \cite{K67},  assuming that the enstrophy flux is approximately constant and comparable to the enstrophy dissipation rate $\eta$ over the range $\underline{\kappa}_i \le \kappa \lesssim \kappa_\eta$ leads to the classical scaling
\begin{equation} \label{pure_ES}
\mathcal{E}(\kappa)
\sim
\eta^{2/3}\kappa^{-3},
\qquad
\underline{\kappa}_i \le \kappa \lesssim \kappa_\eta,
\end{equation}
where
\begin{equation} \label{ketadef}
\kappa_\eta
=
\left(
\frac{\eta}{\nu^3}
\right)^{1/6}
=
\left(
\frac{\kappa_0^2\langle |Au|^2\rangle}
{\nu^2}
\right)^{1/6}
\end{equation}
is the Kraichnan dissipation wavenumber beyond which viscous effects are expected to dominate.

This is one of several heuristic derivations of \eqref{pure_ES}.  There is no rigorous proof from basic principles, but many numerical studies  suggest that this power law, or something close to it, holds, perhaps with a logarithmic correction.  We will make clear when we assume it holds in order to conclude other aspects of turbulence.

\subsection{Energy and Enstrophy Balance}

Applying It\^o's formula to \eqref{eq:wnoise}, we obtain
\begin{equation*}
d\left( \tfrac12 |u|^2 \right)
=
(u,du)
+
\tfrac12 (du,du)
=
\left(
-\nu |A^{1/2}u|^2
+
(u,f)
+
\tfrac12 \zeta^2 \|\Phi\|_{\textrm{HS}}^2
\right)dt +\zeta (u,\Phi dW_t).
\end{equation*}
Taking the stationary time average yields
\begin{equation}\label{en_bal}
\nu \langle |A^{1/2}u|^2 \rangle
=
\langle (u,f) \rangle
+
\tfrac12 \zeta^2 \|\Phi\|_{\textrm{HS}}^2 .
\end{equation}
Similarly, applying It\^o's formula to $\frac12|A^{1/2}u|^2$ and taking the stationary time average gives
\begin{equation}\label{ens_bal}
\nu \langle |Au|^2 \rangle
=
\langle (Au,f) \rangle
+
\tfrac12 \zeta^2 \|A^{1/2}\Phi\|_{\textrm{HS}}^2 .
\end{equation}

\subsection{Enstrophy cascade}

A central question in two-dimensional turbulence concerns the transfer of enstrophy across scales. Let
\[
p_\kappa=P_\kappa u,
\qquad
q_\kappa=Q_\kappa u,
\]
denote the low- and high-mode spectral projections, respectively. For the deterministic case, taking the inner product of \eqref{eq:det} with $Aq_\kappa$ yields the enstrophy balance
\begin{equation}\label{Frak}
\frac12\frac{d}{dt}|A^{1/2}q_\kappa|^2
+\nu |Aq_\kappa|^2
=
\ka_0^{-2} \mathfrak{E}_\kappa
+
(f,Aq_\kappa),
\end{equation}
where
$\mathfrak{E}_\kappa
=
\mathfrak{E}_\kappa^\rightarrow
-
\mathfrak{E}_\kappa^\leftarrow$
denotes the enstrophy flux \cite{FJMR2002}, which is determined by the rates of enstrophy transfer from low to high modes and from high to low modes, respectively,
\[
\mathfrak{E}_{\kappa}^{\rightarrow}(u)
=
-\ka_0^2
\bigl(B(p_{\kappa},p_{\kappa}),Aq_{\kappa}\bigr),
\qquad
\mathfrak{E}_{\kappa}^{\leftarrow}(u)
=
-\ka_0^2
\bigl(B(q_{\kappa},q_{\kappa}),Ap_{\kappa}\bigr).
\]

If the stochastic force is present, the analogue of \eqref{Frak} is 
\begin{equation} \label{stochFrak}
\frac12 d (|A^{1/2}q_\kappa|^2)
+\nu |Aq_\kappa|^2 dt
=
\ka_0^{-2} \mathfrak{E}_\kappa dt
+
(f,Aq_\kappa)dt +\zeta(Aq_\ka, \Phi dW_t) + 
\frac12\zeta^2\Tr (\Phi^*AQ_\ka \Phi) dt .
\end{equation}
For both \eqref{Frak} and \eqref{stochFrak}, if the forcing is spectrally localized to a finite range of modes, then for $\kappa$ above the forcing scale one has 
\begin{equation} \label{FrakA}  
\langle\mathfrak{E}_\kappa \rangle=\nu\ka_0^2 \langle|Aq_\ka|^2\rangle \ge 0\;,\end{equation}
indicating a net transfer of enstrophy from large to small scales. 
The range $\underline \ka_i \le \ka \le \overline \ka_i$ over which both $\langle \mathfrak{E}_\kappa \rangle$ is nearly constant and \eqref{pure_ES} holds
(should it exist)
is referred to as the {\it inertial range}.

It was shown in \cite{FJMR2002}  for the deterministic NSE that 
\begin{equation} \label{cascest}
    1-\left(\frac{\kappa}{\kappa_{\sigma}}\right)^2
    \leq \frac{\langle \E_{\kappa}\rangle}{\eta} \leq 1 \;, \quad \text{for} \quad \kap>\bkap\;,
\end{equation}
provided
\begin{equation} \label{ksigdef}
\kappa_\sigma
=
\left(
\frac{\langle |Au|^2\rangle}
{\langle |A^{1/2}u|^2\rangle}
\right)^{1/2} > \bkap.
\end{equation}
Thus, a large value of  $\kappa_\sigma$ is sufficient to guarantee a direct enstrophy cascade. 
Since the Kraichnan spectrum in \eqref{pure_ES}  is expected to hold up to $\ka_\eta$, it is natural to relate it to $\ka_\sigma$. 
The following theorem was proved in \cite{Dascaliuc2008}. A similar result under slightly different assumptions is in \cite{FJMR2002}. 

\begin{theorem} \label{thm:keta_ksigma_relation}
If, for the deterministic NSE, 
\begin{equation} \label{cons:ckr}
\mathcal{E}(\kappa)
\approx
\ckr\eta^{2/3}\kappa^{-3},
\qquad
\underline{\kappa}_i \le \kappa \lesssim \kappa_\eta, \quad \text{with} \quad 4\underline{\kappa}_i \le \kappa_\eta
\end{equation}
and
\begin{equation} \label{cons:ki_keta}
\langle |A^{1/2}u|^2 \rangle
\sim
\langle |Q_{\underline{\kappa}_i} A^{1/2}u|^2 \rangle
 ,
\end{equation}
then
\begin{equation} \label{wnum_rel}
\kappa_\eta^2
\sim
\kappa_\sigma^2
\log\left({\kappa_\eta}/{\underline{\kappa}_i}\right).
\end{equation}
\end{theorem}
By \eqref{wnum_rel}, we can ensure that $\ka_\sigma$ is large enough to support an enstrophy cascade by controlling $\ka_\eta$. This control is possible because, as shown in \cite{FMT1993}, every deterministic NSE flow, whether turbulent or not, must satisfy
\begin{align} \label{FMTest}
\ \Gd^{1/6} \lesssim \frac{\ka_\eta}{\ka_0} \le \Gd^{1/3} \;,
\end{align}
provided that $\Gd > 1$ (or, more generally, that $\Gd \gtrsim 1$), where 
\begin{equation} \label{G_usu}
\Gd
=
\frac{
 |f|}
{\nu^2 \ka_0^2},
\end{equation}
is the usual dimensionless Grashof number.
Later, it was shown in \cite{FJMR2003, Dascaliuc2008} that if the $\ka^{-3}$ spectrum holds, and $\Gd$ is sufficiently large, then the dissipation wavenumber estimate can be sharpened to one-quarter
scaling (see \cite[Corollary 6.2]{Dascaliuc2008}).

\begin{theorem} \label{thm:keta4} If the conditions of Theorem \ref{thm:keta_ksigma_relation} hold together with
$
\Gd \gtrsim
\left(\bkap / \kappa_0\right)^2,
$
then
    \begin{align}
        \left(\frac{\ka_0}{\bkap}\right)^{1/4}\frac{\Gd^{1/4}}{(\ln\Gd)^{1/4}} \lesssim \frac{\ka_\eta}{\ka_0} \lesssim \left(\frac{\bkap}{\ka_0}\right)^{1/4}\Gd^{1/4}(\ln\Gd)^{1/8}, \label{keta4_a} \\
        \left(\frac{\ka_0}{\bkap}\right)^{5/4}\frac{\Gd^{1/4}}{(\ln\Gd)^{3/2}} \lesssim \frac{\ka_\sigma}{\ka_0} \lesssim \left(\frac{\bkap}{\ka_0}\right)^{5/4}\Gd^{1/4}(\ln\Gd)^{3/8}. \label{keta4_b}
    \end{align}
\end{theorem}

\section{New results}

\subsection{Deterministic case}

The quotient
\[
\Gamma
=
\frac{\nu\langle(f,Au)\rangle}{|f|^2}
\]
is a \emph{relative mean enstrophy injection rate}, quantifying the fraction of the nominal deterministic forcing that is effectively transferred into the flow, i.e. the quotient between the mean enstrophy injection rate $\kappa_0^2 \langle (f, Au) \rangle$ and the maximum possible enstrophy injection rate $\kappa_0^2|f|^2/\nu$.

\begin{remark}
    \label{rmkGammaandcorrelationpuredet}
    In the purely deterministic case, \eqref{ens_bal} reduces to $\nu \langle |Au|^2 \rangle = \langle (f, Au) \rangle,$ so $\Gamma$ can be related to the correlation $\rho$ between the external force $f$ and the field $Au$. This correlation is given by
    \begin{align}  \label{defcorrelationrho}
        \rho = \frac{\langle (f, Au)\rangle}{|f|\langle |Au|^2\rangle^{1/2}}.
    \end{align}
    Then, we have
    \[  
        \rho^2 = \frac{\langle (f, Au)\rangle^2}{|f|^2\langle |Au|^2\rangle} = \frac{\langle (f, Au)\rangle \nu \langle |Au|^2 \rangle}{|f|^2\langle |Au|^2\rangle} = \frac{\nu\langle (f, Au)\rangle}{|f|^2} = \Gamma.
    \]
    For the mixed-force case, the relation is different, as discussed in Remark \ref{rmkGammaandcorrelationmixed}.
\end{remark}
The next result states that the relative mean enstrophy injection rate can be controlled by the Grashof number.
\begin{theorem}\label{GammaEst}
For the deterministic NSE with $f\ne0$, we have $\Gamma\leq1$.
If, in addition, $\Gd \geq 1$, then
\begin{equation}\label{gamgen}
    \Gd^{-1}\lesssim\Gamma\leq1.
\end{equation}

Moreover, if the assumptions in Theorem \ref{thm:keta4} hold, then we find $\Gamma \sim \Gd^{-1/2}$ up to logarithmic corrections, i.e. more precisely
\begin{equation} \label{Gammapower}
    \left(\frac{\ka_0}{\bkap}\right)^{3/2}\frac{\Gd^{-1/2}}{(\ln\Gd)^{3/2}} \lesssim \Gamma \lesssim \left(\frac{\bkap}{\ka_0}\right)^{3/2}\Gd^{-1/2}(\ln\Gd)^{3/4}.
\end{equation}
\end{theorem}

\begin{proof}
Take the inner product of the NSE with $Au$ and apply Jensen's inequality and the Cauchy--Schwarz inequality to obtain
 \begin{align} \label{byAu}
 \nu \langle|Au|\rangle^2 \le    \nu \langle|Au|^2\rangle =\langle(f,Au) \rangle \le |f|\langle |Au|\rangle .
 \end{align}
So $\langle |Au|\rangle \le |f|/\nu$, which, when substituted in the final term of  \eqref{byAu}, yields $\nu \langle |Au|^2\rangle \le |f|^2/\nu$. Thus 
$$
\Gamma= \frac{\nu\langle (f,Au)\rangle}{|f|^2}=\frac{\nu^2\langle |Au|^2\rangle}{|f|^2} \le 1.
$$

We rewrite $\Gamma$ as
\begin{equation} \label{gamma_det_rel}
\Gamma=\frac{\nu\langle (f,Au)\rangle}{|f|^2}=\frac{\nu\ka_0^2\langle (f,Au)\rangle}{\ka_0^2|f|^2}=\frac{\nu^2\ka_0^2\langle |Au|^2\rangle}{\ka_0^2|f|^2}
=\frac{\nu\eta}{\ka_0^2|f|^2}=\frac{\nu^4\ka_0^4 \eta}{\ka_0^6|f|^2\nu^3}=\frac{1}{\Gd^2}\left(\frac{\ka_\eta}{\ka_0}\right)^6.
\end{equation}
So the lower bound in \eqref{gamgen} follows from
 \eqref{FMTest}. The relation in \eqref{Gammapower} follows from \eqref{keta4_a}.
\end{proof}

In special cases, such as the Marchioro-type steady state, one has $\Gamma=1$ \cite{Marchioro1986, Marchioro1987} (see Proposition \ref{propGammamax}). More generally, we expect
$\Gamma <1$,
with smaller values indicating a less efficient transfer of forcing into enstrophy production. The numerical results suggest that $\Gamma$ can be significantly smaller than unity in turbulent regimes (see Figure \ref{Fig:kappaeta} (left)).

\begin{proposition}
    \label{propGammamax}
    In the deterministic case, the maximum value $\Gamma = 1$ in \eqref{gamgen} is achieved for steady forces of the form $f = \phi w_j$, on a single mode $w_j$ of the Stokes operator, for arbitrary $\phi\in\RR\setminus \{0\}$ and $j\in\NN$.
\end{proposition}

\begin{proof}
    For the Marchioro-type force $f = \phi w_j$, we have $B(w_j, w_j) = 0$, so that $S_j = \{ u = \alpha w_j:\ \alpha \in \RR\}$ is an invariant subspace for the NSE. The NSE on $S_j$ reduce to $\alpha_t w_j + \nu \lambda_j \alpha w_j = \phi w_j$, for $\alpha = \alpha(t)$. Thus, the vector field $u = \alpha w_j$ is a fixed point of the NSE when $\alpha$ is a constant satisfying $\nu \lambda_j \alpha w_j = \phi w_j,$ i.e. $\alpha = \phi / (\nu \lambda_j)$. The invariant Dirac delta measure concentrated on this fixed point satisfies $Au = \lambda_j\alpha w_j$ almost surely, so that
    \[
        \Gamma = \frac{\nu \langle (f, Au) \rangle}{|f|^2} = \frac{\nu \phi \lambda_j \alpha}{\phi^2} = \frac{\nu\lambda_j \alpha}{\phi} = 1,
    \]
    which proves that $\Gamma = 1$ is achieved.
\end{proof}

\subsection{The case of purely stochastic forcing}

Throughout this subsection, we consider purely stochastic forcing with
$f=0$, $\zeta>0$, and $\Phi\ne0$. A natural candidate for a Grashof number for a purely stochastic force is
\begin{equation} \label{G_usu_sto}
\Gs
=
\frac{
\zeta \|A^{1/2}\Phi\|_{\textrm{HS}}
}
{\nu^{3/2} \ka_0^2}\;,
\end{equation}
where $\|\cdot\|_{\textrm{HS}}$ is the Hilbert--Schmidt norm. Define the characteristic wavenumber of the noise by
\begin{equation}\label{kappa_phi}
\kappa_\Phi
:=
\frac{\|A^{1/2}\Phi\|_{\mathrm{HS}}}
     {\|\Phi\|_{\mathrm{HS}}}.
\end{equation}
Thus, $\kappa_\Phi^2$ is the ratio of the stochastic enstrophy
injection rate to the stochastic energy injection rate. We find significant differences in the way $\kappa_\eta$ and $\ka_\sigma$ behave in the case of a purely stochastic force. In contrast to the purely deterministic case, $\kappa_\sigma$ is actually independent of $\Gs$, and $\ka_\eta$ grows at a faster rate as $\Gs$ increases.

\begin{theorem} \label{Thm:pure_sto} For a purely stochastic force with $\Phi$ fixed, we have
\begin{equation}
\label{kappa_pure_sto}
\kappa_\sigma
=
\kappa_\Phi,
\qquad
\kappa_\eta
=2^{-1/6}
\kappa_0\Gs^{1/3}.
\end{equation}

\end{theorem}
\begin{proof}
Since $f=0$, identities \eqref{en_bal} and \eqref{ens_bal} reduce to
\[
\nu \langle |A^{1/2}u|^2\rangle
=
\tfrac12\zeta^2\|\Phi\|_{\textrm{HS}}^2,
\qquad
\nu \langle |Au|^2\rangle
=
\tfrac12\zeta^2\|A^{1/2}\Phi\|_{\textrm{HS}}^2,
\]
so that
\[
\kappa_\sigma^2
=
\frac{\langle |Au|^2\rangle}
{\langle |A^{1/2}u|^2\rangle}
=
\frac{
\tfrac12\zeta^2 \|A^{1/2}\Phi\|_{\textrm{HS}}^2/\nu
}{
\tfrac12\zeta^2 \|\Phi\|_{\textrm{HS}}^2/\nu
}
=
\frac{\|A^{1/2}\Phi\|_{\textrm{HS}}^2}{\|\Phi\|_{\textrm{HS}}^2} = \kappa_\Phi^2.
\]
From the second balance above,
\[
\kappa_\eta
=
\left(
\frac{\kappa_0^2\langle |Au|^2\rangle}{\nu^2}
\right)^{1/6}
=
\left(
\frac{\kappa_0^2\zeta^2 \|A^{1/2}\Phi\|_{\textrm{HS}}^2}
{2\nu^3}
\right)^{1/6} = {2}^{-1/6} \ka_0 \Gs^{1/3} .
\]
\end{proof}

The proof of Theorem \ref{thm:keta_ksigma_relation} does not require that the force be deterministic. Thus, the contrast between the relations in \eqref{kappa_pure_sto} and those for the deterministic case \eqref{keta4_a}, \eqref{keta4_b} and \eqref{wnum_rel} means that at least one of the assumptions in
Theorem~\ref{thm:keta_ksigma_relation} fails in the purely stochastic case. 
Indeed, Corollary \ref{rbndcor} below shows that \eqref{cons:ki_keta} fails (see also Remark \ref{rmknegligeablequotientr}).

\subsubsection{2D Dissipation laws for the purely stochastic case}

The classical Kolmogorov dissipation law in three-dimensional turbulence can be written as
\[
    \epsilon_{\mathrm{3D}}
    \sim
    \kappa_0
    {U_{\mathrm{3D}}^3},
    \qquad
    \text{where}\qquad
    \epsilon_{\mathrm{3D}}
    = \nu \kappa_0^3
    \langle |A^{1/2}u|^2\rangle,
    \qquad
    U_{\mathrm{3D}}
    =
    \kappa_0^{3/2}\langle |u|^2\rangle^{1/2}.
\]
In 2D, the analogous relation involves the mean enstrophy dissipation rate and is written as
\begin{equation}\label{rel:etau_NSE}
\eta \sim \kappa_0^3 U^3,
\qquad
U
=
\kappa_0\langle |u|^2\rangle^{1/2}.
\end{equation}
 For the deterministic 2D NSE, the rigorous upper bound
\[
    \eta \lesssim \kappa_0^3 U^3
\]
found in \cite{FJMR2002} holds in general, without any turbulence assumptions. The corresponding lower bound is proved in \cite{Dascaliuc2008} under the assumptions in Theorem \ref{thm:keta_ksigma_relation}.
Our next result shows that such a lower bound cannot hold in the purely stochastic forcing case.
\begin{theorem}
Consider the statistically stationary regime with $\zeta$ and $\Phi$ held
fixed as $\nu\to0$. Then
\begin{equation} \label{rel:U_bounds}
\frac{\epsilon}{\sqrt{\eta}}\nu^{-1/2}
\le U\le
\frac{\sqrt{\epsilon}}{\kappa_0}\nu^{-1/2},
\end{equation}
and
\begin{equation} \label{rel:J_nu}
\frac{\eta}{\kappa_0^3 U^3}
\propto G_\Phi^{-1} \to 0 \quad \text{as} \quad \nu \to 0.
\end{equation}
\end{theorem}

\begin{proof}
In the purely stochastic case $f=0$, the stationary energy and enstrophy
balances give
\[
\epsilon
=
\frac{\zeta^2\kappa_0^2}{2}\|\Phi\|_{\rm HS}^2,
\qquad
\eta
=
\frac{\zeta^2\kappa_0^2}{2}
\|A^{1/2}\Phi\|_{\rm HS}^2,
\]
so both $\epsilon$ and $\eta$ are positive and independent of $\nu$.

By the Poincar\'e inequality,
\[
U^2
=
\kappa_0^2\langle |u|^2\rangle
\le
\langle |A^{1/2}u|^2\rangle
=
\frac{\epsilon}{\nu\kappa_0^2},
\]
and hence
\begin{equation} \label{U_bound_upper}
U\le
\frac{\sqrt{\epsilon}}{\kappa_0}\nu^{-1/2}.
\end{equation}
On the other hand, by applying the Cauchy--Schwarz inequality (twice), we have
\[
\frac{\epsilon}{\nu\kappa_0^2}=\langle (u,Au)\rangle
\le
 \langle |u|\,|Au| \rangle  \le
\langle |u|^2\rangle^{1/2}
 \langle |Au|^2\rangle^{1/2}
= \frac{U}{\kappa_0} \left(\frac{\eta}{\nu\kappa_0^2}\right)^{1/2},
\]
which gives
\begin{equation} \label{U_bound_lower}
U\ge
\frac{\epsilon}{\sqrt{\eta}}\nu^{-1/2}.
\end{equation}
Using \eqref{U_bound_upper}, we have
\begin{align*}
    \frac{\eta}{\kappa_0^3U^3}
    \ge
    \frac{\eta}{\epsilon^{3/2}}\nu^{3/2}
    =
    \sqrt{2}\,
    \frac{\|A^{1/2}\Phi\|_{\rm HS}^2}
         {\zeta\kappa_0\|\Phi\|_{\rm HS}^3}
    \nu^{3/2}
    =
    \sqrt{2}\,
    \frac{\|A^{1/2}\Phi\|_{\rm HS}^3}
         {\kappa_0^3\|\Phi\|_{\rm HS}^3}
    \frac{\nu^{3/2}\kappa_0^2}
         {\zeta\|A^{1/2}\Phi\|_{\rm HS}}
    =
    \sqrt{2}
    \left(
        \frac{\kappa_\sigma}{\kappa_0}
    \right)^3
    G_\Phi^{-1}.
\end{align*}
Similarly, by \eqref{U_bound_lower}, we obtain 
\begin{align*}    
    \frac{\eta}{\kappa_0^3U^3}
    \le
    \frac{\eta^{5/2}}{\kappa_0^3\epsilon^3}\nu^{3/2}
    =
    \sqrt{2}\,
    \frac{\|A^{1/2}\Phi\|_{\rm HS}^5}
         {\zeta\kappa_0^4\|\Phi\|_{\rm HS}^6}
    \nu^{3/2}
    =
    \sqrt{2}
    \left(
        \frac{\kappa_\sigma}{\kappa_0}
    \right)^6
    G_\Phi^{-1}.
\end{align*}
Since $\kappa_\sigma$ is independent of $\zeta$ and $\nu$ by
Theorem~\ref{Thm:pure_sto}, it follows that \eqref{rel:J_nu} holds.
\end{proof}

Following the enstrophy dissipation discussion in
\cite{BalciFoiasJollyRosa2010}, let
\[
    E
    =
    \kappa_0^2 \langle |A^{1/2}u|^2 \rangle
\]
denote the mean enstrophy. In the deterministic 2D NSE, taking the
characteristic transfer time to be the rotational time scale
\[
    \tau_r=E^{-1/2}
\]
leads to the dissipation relation
\[
    \eta\sim \frac{E}{\tau_r}=E^{3/2}.
\]
Equivalently, with $\omega=E^{1/2}$ denoting the root-mean-square
vorticity, one has
$
    \eta\sim\omega^3.
$
Alternatively, using the characteristic turnover time
\[
    \tau_o=(\kappa_0U)^{-1}
\]
gives
\[
    \eta\sim\frac{E}{\tau_o}
    =\kappa_0EU.
\]
These are heuristic estimates. We next show rigorously that the one-sided bounds
\begin{equation}\label{rel:eta_E}
    \eta\lesssim E^{3/2},
\end{equation}
and
\begin{equation}\label{rel:eta_EU}
    \eta\lesssim\kappa_0EU
\end{equation}
remain valid in the stochastic setting, but in contrast to the deterministic case, the corresponding lower bounds do not.

\begin{theorem}
The upper bounds \eqref{rel:eta_E} and \eqref{rel:eta_EU} hold in the case of purely stochastic forcing  for all sufficiently small $\nu>0$, with $\zeta>0$ and $\Phi\ne0$ held fixed.  Moreover,
\[
\frac{\eta}{E^{3/2}}\to 0,
\qquad\text{and}\qquad
\frac{\eta}{\kappa_0EU}\to 0
\quad\text{as }\nu\to0.
\]

\end{theorem}

\begin{proof}
Since
$
E=\epsilon/\nu,
$
we immediately obtain
\[
\frac{\eta}{E^{3/2}}
=
\frac{\eta}{(\epsilon/\nu)^{3/2}}
=
\frac{\eta}{\epsilon^{3/2}}\nu^{3/2}.
\]
For the second estimate, by \eqref{rel:U_bounds}, we have
\begin{align*}
\frac{\eta}{\kappa_0 E U}
=
\frac{\eta\nu}{\kappa_0\epsilon U} 
\leq
\frac{\eta\nu}{\kappa_0\epsilon}
\frac{\sqrt{\eta}}{\epsilon}\nu^{1/2}
=
\frac{\eta^{3/2}}{\kappa_0\epsilon^2}\nu^{3/2}.
\end{align*}
Since $\epsilon$ and $\eta$ are independent of $\nu$ in the purely stochastic case, both quotients are $O(\nu^{3/2})$ as $\nu \to 0$, and hence tend to zero. Therefore, for all sufficiently small $\nu > 0$, we have the claimed one-sided bounds \eqref{rel:eta_E} and \eqref{rel:eta_EU}, while the corresponding two-sided scaling relations do not persist.
\end{proof}

\subsection{Results for the mixed case}
For situations where energy accumulates in the low modes and the energy dissipation occurs mostly below the forcing scales, the quantity $\kappa_\sigma$ may not scale like $\kappa_\eta$ and may be too small to imply a direct cascade of enstrophy.
This occurs with purely stochastic forcing, where  $\kappa_\sigma=\kappa_\Phi$,
as shown in \eqref{kappa_pure_sto}.
The following theorem extends this comparison to the mixed forcing case.

\begin{theorem}
For the mixed forcing case, we have
\begin{equation} \label{kappasigma_mixed}
\left|\kappa_\sigma^2-\kappa_\Phi^2\right|
\le
\frac{
2\left|A^{1/2}f-\kappa_\Phi^2 A^{-1/2}f\right|
}{
\sqrt{|A^{-1/2}f|^2
      +2\nu\zeta^2\|\Phi\|_{\mathrm{HS}}^2}
-|A^{-1/2}f|
}.
\end{equation}
In particular, with $\nu$, $f$, and $\Phi$ fixed,
\begin{equation} \label{unif_converge}
\kappa_\sigma^2
=
\kappa_\Phi^2
+
O\!\left(
\frac{
\left|A^{1/2}f-\kappa_\Phi^2 A^{-1/2}f\right|
}{
\sqrt{\nu}\,\|\Phi\|_{\mathrm{HS}}
}\zeta^{-1}
\right)
\qquad\text{as }\zeta\to\infty.
\end{equation}
Thus, as the noise amplitude increases, the
wavenumber $\kappa_\sigma$ converges to $\kappa_\Phi$.
\end{theorem}

\begin{proof}
The energy balance \eqref{en_bal} gives
\[
\nu\langle |A^{1/2}u|^2\rangle
+|A^{-1/2}f|
 \langle |A^{1/2}u|^2\rangle^{1/2}
-\frac{\zeta^2}{2}\|\Phi\|_{\mathrm{HS}}^2
\ge0.
\]
Solving this quadratic inequality for
$\langle |A^{1/2}u|^2\rangle^{1/2}$ yields
\begin{equation} \label{Ahalfu_lower_bound}
\langle |A^{1/2}u|^2\rangle^{1/2}
\ge
\frac{
\sqrt{|A^{-1/2}f|^2
      +2\nu\zeta^2\|\Phi\|_{\mathrm{HS}}^2}
-|A^{-1/2}f|
}{2\nu}.
\end{equation}

Subtracting $\kappa_\Phi^2$ times the energy balance
\eqref{en_bal} from the enstrophy balance \eqref{ens_bal},
the stochastic input terms cancel, and we obtain
\begin{align*}
\nu\left(
\langle |Au|^2\rangle
-\kappa_\Phi^2\langle |A^{1/2}u|^2\rangle
\right)
=\langle
(Au,f)-\kappa_\Phi^2(u,f)
\rangle
=\langle
(
A^{1/2}u,\,
A^{1/2}f-\kappa_\Phi^2A^{-1/2}f
)
\rangle.
\end{align*}
Applying Cauchy--Schwarz,
we obtain
\[
\nu\left|
\langle |Au|^2\rangle
-\kappa_\Phi^2\langle |A^{1/2}u|^2\rangle
\right|
\le
\left|A^{1/2}f-\kappa_\Phi^2A^{-1/2}f\right|
\langle |A^{1/2}u|^2\rangle^{1/2}.
\]
Dividing by
$\nu\langle |A^{1/2}u|^2\rangle>0$
and using \eqref{Ahalfu_lower_bound}, we obtain \eqref{kappasigma_mixed}.

Finally, with $\nu$, $f$, and $\Phi$ fixed, the denominator of \eqref{kappasigma_mixed} satisfies
\[
\sqrt{|A^{-1/2}f|^2+2\nu\zeta^2\|\Phi\|_{\mathrm{HS}}^2}
-|A^{-1/2}f|
\sim \sqrt{2\nu}\,\zeta\|\Phi\|_{\mathrm{HS}},
\qquad\text{as }\zeta\to\infty.
\]
Consequently, we have \eqref{unif_converge}.
\end{proof}

In view of the diminishing effect the stochastic force has on $\ka_\sigma$, we consider the high-pass Taylor-like wavenumber $\kappa_{\sigma, \kappa}$ defined by
\begin{equation}
    \label{highpassTaylorlike}
    \kappa_{\sigma, \kappa}^2 = \frac{\langle |A Q_\kappa u|^2\rangle}{\langle |A^{1/2} Q_\kappa u|^2 \rangle},
\end{equation}
for a given threshold $\kappa \geq \kappa_0$, and the high-mode enstrophy dissipation rate
\[
    \eta_{\kappa,\infty} = \nu \kappa_0^2 \langle |A Q_\kappa u|^2 \rangle.
\]

In the next subsections, we present a result on the enstrophy cascade based on the high-pass Taylor-like wavenumber, as well as some general bounds, and bounds for turbulent flows.

\subsubsection{Conditions for the enstrophy cascade}

Using the high-pass Taylor-like wavenumber \eqref{highpassTaylorlike}, we obtain a criterion similar to \eqref{cascest} for the direct cascade of enstrophy in the mixed case. 

\begin{theorem}
    \label{cascadehighpass}
    Let $\overline{\kappa}_{\textrm{m}}=\max\{\bar\kappa_f,\bar\kappa_\Phi\}$ and assume $\eta_{\overline{\kappa}_{\textrm{m}},\infty}>0$. Then
    \begin{equation}
        \label{cascadeinequalityhighpass}
        1 - \left( \frac{\kappa}{\kappa_{\sigma, \overline{\kappa}_{\textrm{m}}}} \right)^2 \leq \frac{\langle \E_\kappa\rangle}{\eta_{\overline{\kappa}_{\textrm{m}}, \infty}} \leq 1,
    \end{equation}
    for any $\kappa \geq \overline{\kappa}_{\textrm{m}}.$
\end{theorem}

\begin{proof}
   As noted in \eqref{FrakA}, we have for $\kappa \geq \overline{\kappa}_{\textrm{m}}$

\[ 
        \langle \E_\kappa\rangle = \eta_{\kappa,\infty} \leq \eta_{\overline{\kappa}_{\textrm{m}},\infty},
    \]
    which establishes the right-hand side of \eqref{cascadeinequalityhighpass}.

    For the lower bound, we write
    \begin{align*}
        \langle \E_\kappa\rangle & = \nu \kappa_0^2 \langle |A Q_\kappa u|^2 \rangle \\
        & = \nu \kappa_0^2 \langle |A Q_{\overline{\kappa}_{\textrm{m}}} u|^2 \rangle - \nu \kappa_0^2 \langle |A (Q_{\overline{\kappa}_{\textrm{m}}} - Q_\kappa) u|^2 \rangle \\ 
        & \geq \nu \kappa_0^2 \langle |A Q_{\overline{\kappa}_{\textrm{m}}} u|^2 \rangle - \nu \kappa_0^2 \kappa^2 \langle |A^{1/2} (Q_{\overline{\kappa}_{\textrm{m}}} - Q_\kappa) u|^2 \rangle \\ 
        & \geq \nu \kappa_0^2 \langle |A Q_{\overline{\kappa}_{\textrm{m}}} u|^2 \rangle - \nu \kappa_0^2 \kappa^2 \langle |A^{1/2} Q_{\overline{\kappa}_{\textrm{m}}} u|^2 \rangle \\ 
        & = \nu \kappa_0^2 \langle |A Q_{\overline{\kappa}_{\textrm{m}}} u|^2 \rangle - \nu \kappa_0^2 \kappa^2 \frac{\langle |A^{1/2} Q_{\overline{\kappa}_{\textrm{m}}} u|^2 \rangle}{\langle |A Q_{\overline{\kappa}_{\textrm{m}}} u|^2 \rangle} \langle |A Q_{\overline{\kappa}_{\textrm{m}}} u|^2 \rangle \\ 
        & = \eta_{\overline{\kappa}_{\textrm{m}}, \infty} - \frac{\kappa^2}{\kappa_{\sigma, \overline{\kappa}_{\textrm{m}}}^2} \eta_{\overline{\kappa}_{\textrm{m}}, \infty}.
    \end{align*}
    Dividing by $\eta_{\overline{\kappa}_{\textrm{m}}, \infty}$ yields the left hand side of \eqref{cascadeinequalityhighpass}.
\end{proof}

Theorem \ref{cascadehighpass} implies that, if $\kappa_{\sigma, \overline{\kappa}_{\textrm{m}}}^2 \gg \overline{\kappa}_{\textrm{m}}^2$, then $\langle \E_\kappa\rangle \approx \eta_{\overline{\kappa}_{\textrm{m}}, \infty}$, for $\overline{\kappa}_{\textrm{m}} \leq \kappa \ll \kappa_{\sigma, \overline{\kappa}_{\textrm{m}}}$, i.e. within this range of wavenumbers, the enstrophy flux is approximately $\eta_{\overline{\kappa}_{\textrm{m}}, \infty}$ and nearly constant.

\subsubsection{General bounds}

We can relate $\kappa_\eta$ directly to $\Gamma$ and the Grashof numbers as follows.

\begin{proposition}
    In the mixed-force case we have
    \begin{equation}
        \label{kappaetaintermsofGammaandGrashofs}
        \left(\frac{\kappa_\eta}{\kappa_0}\right)^6 = \Gamma \Gd^2+ \tfrac12 \Gs^2 .
    \end{equation}   
\end{proposition}

\begin{proof}
    Dividing the enstrophy balance \eqref{ens_bal} by $|f|^2/\nu$ and using the definitions of $\Gamma$ and $\eta$, we find that
    \[ 
        \frac{\nu^2 \langle |Au|^2 \rangle}{|f|^2} = \frac{\nu\langle (Au,f) \rangle}{|f|^2} + \tfrac12 \frac{\nu\zeta^2 \|A^{1/2}\Phi\|_{\textrm{HS}}^2}{|f|^2}.
    \]
    Using the definitions of $\eta$, $\Gamma$ and the Grashof numbers, this reads
    \[ 
        \frac{\eta}{\kappa_0^6\nu^3\Gd^2} = \Gamma + \tfrac12\left(\frac{\Gs}{\Gd}\right)^2.
    \]
    Using the definition of $\kappa_\eta$, this becomes exactly \eqref{kappaetaintermsofGammaandGrashofs}.
\end{proof}

Concerning the quantity $\Gamma$ defined in \eqref{GammaDef}, in contrast to the deterministic case, $\Gamma$ can assume positive or negative values when a stochastic force is present. Nevertheless, we have the following rigorous bounds.

\begin{theorem}
    In the mixed-force case, the relative
    mean enstrophy injection rate $\Gamma$ satisfies
    \begin{equation}
        \label{boundsforGamma}
        -\frac{1}{\sqrt{2}}\frac{\Gs}{\Gd} \leq \Gamma \leq 1 + \frac{1}{\sqrt{2}}\frac{\Gs}{\Gd}.
    \end{equation}
\end{theorem}

\begin{proof}
    Using the Cauchy--Schwarz inequality and the enstrophy balance \eqref{ens_bal} we find that
    \[ 
        \langle (f, Au) \rangle^2 \leq |f|^2 \langle |Au|^2 \rangle = \frac{|f|^2}{\nu}\left( \langle (Au,f) \rangle + \tfrac12 \zeta^2 \|A^{1/2}\Phi\|_{\textrm{HS}}^2  \right).
    \]
    Dividing the inequality by $|f|^4/\nu^2$ yields
    \[ 
        \Gamma^2 \leq \Gamma + \tfrac12\left(\frac{\Gs}{\Gd}\right)^2.
    \]
    Solving the quadratic inequality, we have
    \[ 
        \tfrac12 \left( 1 - \sqrt{1 + 2\left(\frac{\Gs}{\Gd}\right)^2}\right) \leq \Gamma \leq \tfrac12 \left( 1 + \sqrt{1 + 2\left(\frac{\Gs}{\Gd}\right)^2}\right)
    \]
    Using  $\sqrt{1 + 2s^2} \leq 1 + \sqrt{2}s$, for $s\geq 0$, yields \eqref{boundsforGamma}.
\end{proof}

\begin{remark}
    \label{rmkGammaandcorrelationmixed}
    In the mixed-force case, the relation between $\Gamma$ and the correlation $\rho$ defined in \eqref{defcorrelationrho} is different from that discussed in Remark \ref{rmkGammaandcorrelationpuredet}. We have instead
    \[  
        \rho^2 = \frac{\langle (f, Au)\rangle^2}{|f|^2\langle |Au|^2\rangle} = \frac{\Gamma^2 |f|^4}{\nu^2 |f|^2\langle |Au|^2\rangle} = \frac{\Gamma^2 |f|^2}{\nu^2 \langle |Au|^2\rangle}.
    \]
    Using the enstrophy  balance
    \eqref{ens_bal}, the denominator is written as
    \[
        \nu\langle |Au|^2 \rangle = \Gamma |f|^2/\nu + \tfrac12 \zeta^2 \|A^{1/2}\Phi\|_{\textrm{HS}}^2 = \kappa_0^4\nu^3 (\Gamma \Gd^2 + \tfrac12\Gs^2).
    \] 
    Thus, 
    \[
        \rho^2 = \frac{\Gamma^2 |f|^2}{\kappa_0^4\nu^4 (\Gamma \Gd^2 + \tfrac12\Gs^2)} = \Gamma \frac{\Gamma \Gd^2}{\Gamma \Gd^2 + \tfrac12\Gs^2}.
    \]
    The term $\Gamma \Gd^2 / (\Gamma \Gd^2 + \tfrac12\Gs^2)$ represents the deterministic share of the enstrophy injection term.

    Alternatively, we can write $\Gamma^2 = \rho^2 (\Gamma + (1/2)(\Gs/\Gd)^2)$ and solve for $\Gamma$, to find that 
    \[
        \Gamma=\frac12\left(
            \rho^2+\rho\sqrt{\rho^2+2\left(\frac{G_\Phi}{G_f}\right)^2}
        \right).
    \]
\end{remark}

We next derive lower and upper bounds for $\kappa_\eta/\kappa_0$ in terms of $\Gd$ and $\Gs$.

\begin{theorem}
\label{thm:mixed_dissipation_bounds}
In the mixed-force case, the dissipation wavenumber satisfies
\begin{equation}
\label{eq:mixed_lower}
    \left(\frac{\kappa_\eta}{\kappa_0}\right)^6 \ge \frac{\Gd^2+\frac12\Gs^2}{1+C_A\Gd}
\end{equation}
and
\begin{equation}
\label{eq:kappa_eta_quadratic}
    \frac{\sqrt{\Gd^2+2\Gs^2}-\Gd}{2}
    \le
    \left(\frac{\kappa_\eta}{\kappa_0}\right)^3
    \le
    \frac{\sqrt{\Gd^2+2\Gs^2}+\Gd}{2},
\end{equation}
with \eqref{eq:kappa_eta_quadratic} implying
\begin{equation}
\label{eq:mixed_additive_bounds}
    \frac{\Gs}{\sqrt{2}}-\frac{\Gd}{2}
    \le
    \left(\frac{\kappa_\eta}{\kappa_0}\right)^3
    \le
    \frac{\Gs}{\sqrt{2}}+\Gd.
\end{equation}
\end{theorem}

\begin{proof}
Agmon's and Poincar\'e's inequalities give
\[
    |(B(u,u),f)|
    \le
    C_A |u|^{1/2}|Au|^{1/2}|A^{1/2}u|\,|f|
    \le
    \frac{C_A|f|}{\kappa_0^2}|Au|^2.
\]
Testing \eqref{sto_noise} with $f$ and taking the stationary average yields
\[
    \nu\langle(Au,f)\rangle
    +
    \langle(B(u,u),f)\rangle
    =
    |f|^2.
\]
Combining this identity with the enstrophy balance
\eqref{ens_bal}, we obtain
\[
    \nu^2\langle|Au|^2\rangle
    +
    \langle(B(u,u),f)\rangle
    =
    |f|^2
    +
    \frac12\nu\zeta^2
    \|A^{1/2}\Phi\|_{\mathrm{HS}}^2.
\]
Consequently,
\[
    \left(\nu^2+\frac{C_A|f|}{\kappa_0^2}\right)
    \langle|Au|^2\rangle
    \ge
    |f|^2
    +
    \frac12\nu\zeta^2
    \|A^{1/2}\Phi\|_{\mathrm{HS}}^2.
\]
Dividing by $\nu^4\kappa_0^4$ gives
\eqref{eq:mixed_lower}.

Applying the Cauchy--Schwarz estimate
\[
\left|\left\langle(Au,f)\right\rangle\right|
\le
|f|\left\langle|Au|^2\right\rangle^{1/2}
\]
to the enstrophy balance \eqref{ens_bal} and dividing by
$\nu^3\kappa_0^4$, we obtain
\[
-\Gd\left(\frac{\kappa_\eta}{\kappa_0}\right)^3
+\frac12\Gs^2
\le
\left(\frac{\kappa_\eta}{\kappa_0}\right)^6
\le
\Gd\left(\frac{\kappa_\eta}{\kappa_0}\right)^3
+\frac12\Gs^2.
\]
Solving these quadratic inequalities yields \eqref{eq:kappa_eta_quadratic}.
\end{proof}

We next relate these bounds to the effective Grashof number introduced in \eqref{G_eff}, defined by
    \begin{equation}
        \label{Grashofeffective}
        G_{\mathrm{eff}} = \left(\left(\frac{\bar\ka_f}{\kappa_0}\right)^{3/2}\Gd^{3/2} + \Gs^2\right)^{1/2}.
    \end{equation}

The following remarks give general lower and upper bounds for $\kappa_\eta/\kappa_0$ in terms of $G_{\mathrm{eff}}$.

\begin{remark}
    From the definition \eqref{Grashofeffective} of $G_{\mathrm{eff}}$, we have
    \[
        \Gd^2 + \frac12\Gs^2 = \frac12 G_{\textrm{eff}}^2 + \Gd^{3/2} \left( \Gd^{1/2} - \frac12 \left(\frac{\bar\kappa_f}{\kappa_0}\right)^{3/2} \right).
    \]
    If $\Gd \geq \frac14 (\bar\kappa_f / \kappa_0)^3$, the last term is nonnegative, which gives $\Gd^2 + \frac12\Gs^2 \geq \frac12 G_{\textrm{eff}}^2$.   
    Thus, we find from \eqref{eq:mixed_lower} that
    \[
        \left(\frac{\kappa_\eta}{\kappa_0}\right)^6
        \geq \frac{\Gd^2+\frac12\Gs^2}{1+C_A\Gd} \geq \frac{\frac12 G_{\textrm{eff}}^2}{1+C_A\Gd}.
    \]
    This means that
    \begin{equation}
        \label{keta_lo_bd_wo}
        \frac{\kappa_\eta}{\kappa_0} \gtrsim \frac{G_{\textrm{eff}}^{1/3}}{(1+C_A\Gd)^{1/6}}.
    \end{equation}
    Combined with the upper bound \eqref{eq:mixed_Geff_upper}, this expresses $\kappa_\eta/\kappa_0$ in terms of $G_{\mathrm{eff}}^{1/3}$ up to logarithmic corrections from above and a factor of the order of $\Gd^{1/6}$ from below.
\end{remark}

\begin{remark}
    When the deterministic forcing dominates, it makes sense to drop the stochastic Grashof number in \eqref{eq:mixed_lower} and write
    \[
        \left(\frac{\kappa_\eta}{\kappa_0}\right)^6 \ge \frac{\Gd^2}{1 + C_A\Gd}.
    \]
    If $\Gd \geq 1/C_A$, then $\Gd / (1 + C_A\Gd) \geq 1/(2C_A) \sim 1$, and we are left with a single power of $\Gd$ on the right hand side, yielding
    \begin{equation}
        \label{FMTestMixedForcing}
        \frac{\kappa_\eta}{\kappa_0} \gtrsim \Gd^{1/6}.
    \end{equation} 
    This recovers the deterministic lower bound in \eqref{FMTest}, and it is sharper than \eqref{keta_lo_bd_wo} when $\Gd^2 \geq \frac12 G_{\textrm{eff}}^2$.
\end{remark}

\begin{remark}
    Using $(\Gd+\Gs/\sqrt{2})^2 \leq (a+b)(\Gd^2/a + (\Gs/\sqrt{2})^2/b),$ with $a = (\bkap/\ka_0)^{3/2}\Gd^{3/2}$ and $b = \Gs^2$, we obtain from \eqref{eq:mixed_additive_bounds} that 
    \begin{equation} 
        \label{keta_up_bd_wo}
        \left(\frac{\kappa_\eta}{\kappa_0}\right)^6 \le 
        \left(G_f+\frac{G_\Phi}{\sqrt2}\right)^2 \leq \left[ \left(\frac{\kappa_0}{\bar\kappa_f}\right)^{3/2}G_f^{1/2}+\frac12 \right]G_{\mathrm{eff}}^2 .
    \end{equation}
    As $\Gs \to 0$, we recover the deterministic upper bound $\kappa_\eta/\kappa_0 \le \Gd^{1/3}$ of \eqref{FMTest}. The upper bound expresses $\kappa_\eta/\kappa_0$ in terms of $G_{\mathrm{eff}}^{1/3}$ up to a multiplicative factor of order $\Gd^{1/12}$.
\end{remark}

\subsubsection{Bounds for turbulent flows}

Assuming the $\kappa^{-3}$ Kraichnan spectrum, a characteristic of turbulent flows, further bounds can be obtained.  We also assume $0<\ckr\leq 1$,
consistent with the compensated spectra in Figure~\ref{Fig:NSE_CES}. We start with an estimate of the enstrophy dissipation rate within the inertial range denoted by $\eta_{\underline \ka_i, \overline \ka_i}$.

\begin{proposition}
    \label{propetainertialrangebounds}
    Assume the Kraichnan spectrum $\mathcal{E}(\kappa)\approx \ckr\eta^{2/3}\kappa^{-3}$ holds within a range $\underline{\kappa}_i \leq \kappa \leq \bar{\kappa}_i \leq \kappa_\eta$ with $\underline{\kappa}_i \ll \bar{\kappa}_i$. Then,
    \begin{equation}
        \label{etaklowikhiiapprox}
        \eta_{\underline{\kappa}_i, \bar{\kappa}_i} \approx  \frac{\ckr\bar{\kappa}_i^2}{2\kappa_\eta^2} \eta,
    \end{equation}
    and
    \begin{equation}
        \label{etaklowikhiietabothends}
        \frac{\eta_{\bar{\kappa}_i,\infty}}{\eta} \lessapprox 1 - \frac{\ckr\bar{\kappa}_i^2}{2\kappa_\eta^2}.
    \end{equation}
\end{proposition}

\begin{proof}
    From the assumption on the spectrum we obtain
    \[
        \eta_{\underline{\kappa}_i, \bar{\kappa}_i} \approx \nu\int_{\underline{\kappa}_i}^{\bar\kappa_i} \kappa^4 \mathcal{E}(\kappa)\,d\kappa \approx \nu\ckr\eta^{2/3} \int_{\underline{\kappa}_i}^{\bar\kappa_i} \kappa\,d\kappa \approx \frac{1}{2}\ckr\nu\eta^{2/3} \left(\bar{\kappa}_i^2 - \underline{\kappa}_i^2 \right).
    \] 
    Since $\underline{\kappa}_i \ll \bar{\kappa}_i$ we find that 
    \[
        \eta_{\underline{\kappa}_i, \bar{\kappa}_i} \approx \frac{1}{2}\ckr\nu\eta^{2/3} \bar{\kappa}_i^2 = \frac{1}{2}\ckr \nu \eta^{2/3}\frac{\bar{\kappa}_i^2}{\kappa_\eta^2}\kappa_\eta^2 = \frac{\ckr\bar{\kappa}_i^2}{2\kappa_\eta^2} \eta,
    \]
    which proves \eqref{etaklowikhiiapprox}.

    Then, since $\eta_{\underline{\kappa}_i, \bar{\kappa}_i} \leq \eta_{\underline{\kappa}_i,\infty} \leq \eta$, estimate \eqref{etaklowikhiiapprox} also says that
    \begin{equation}
        \label{etaklowikhiieta}
        \eta_{\bar{\kappa}_i,\infty} = \eta_{\underline{\kappa}_i,\infty} - \eta_{\underline{\kappa}_i, \bar{\kappa}_i} \leq \eta - \eta_{\underline{\kappa}_i, \bar{\kappa}_i} \lessapprox \left(1 - \frac{\ckr\bar{\kappa}_i^2}{2\kappa_\eta^2}\right)\eta,
    \end{equation}  
    which proves the upper bound in \eqref{etaklowikhiietabothends}.
    
    Notice from \eqref{etaklowikhiietabothends} that we must have
    \begin{equation}
        \label{conditionsonckrandinertialend}
        \frac{\ckr\bar{\kappa}_i^2}{\kappa_\eta^2} \leq 2.
    \end{equation}
\end{proof}

The estimates in Proposition \ref{propetainertialrangebounds} allow us to obtain bounds for the high-pass Taylor-like wavenumber, with, in particular, the upper bound scaling similarly to the dissipation wavenumber, up to a logarithmic term.

\begin{theorem}
    \label{thmhighpassksigmaketa}
    Assume the Kraichnan spectrum $\mathcal{E}(\kappa)\approx \ckr\eta^{2/3}\kappa^{-3}$ holds within a range $\underline{\kappa}_i \leq \kappa \leq \bar{\kappa}_i \leq \kappa_\eta$ with $\underline{\kappa}_i \ll \bar{\kappa}_i$. Then,
    \begin{equation}
        \label{eqhighpassksigmaketa}
        \frac{\bar\kappa_i^2}{2\left(\ln(\bar{\kappa}_i/\underline{\kappa}_i) + \frac{\kappa_\eta^2}{\ckr\bar\kappa_i^2} - \frac12\right)} \lessapprox \kappa_{\sigma, \underline{\kappa}_i}^2 \lessapprox \frac{\kappa_\eta^2}{\ckr\ln(\bar{\kappa}_i/\underline{\kappa}_i)}.
    \end{equation}
\end{theorem}

\begin{proof}
    The high-pass Taylor-like wavenumber \eqref{highpassTaylorlike} can be written as 
    \[
        \kappa_{\sigma, \underline{\kappa}_i}^2 = \frac{\eta_{\underline{\kappa}_i,\infty} }{\epsilon_{\underline{\kappa}_i,\infty}}\;,      
    \]
    so we estimate both the numerator and the denominator. 
    The estimates for the numerator are given in Proposition \ref{propetainertialrangebounds}. It remains to estimate the denominator. We write
    \[ 
        \epsilon_{\underline{\kappa}_i, \infty} = \epsilon_{\underline{\kappa}_i, \bar\kappa_i} + \epsilon_{\bar\kappa_i,\infty}.
    \]
    Using the assumption on the spectrum within the inertial range, we obtain
    \[
        \epsilon_{\underline{\kappa}_i, \bar\kappa_i} \approx \nu\int_{\underline{\kappa}_i}^{\bar\kappa_i} \kappa^2 \mathcal{E}(\kappa)\,d\kappa \approx \ckr\nu\eta^{2/3} \int_{\underline{\kappa}_i}^{\bar\kappa_i} \kappa^{-1}\,d\kappa \approx \ckr\nu\eta^{2/3} \ln(\bar{\kappa}_i/\underline{\kappa}_i).
    \]
    Since $\epsilon_{\underline{\kappa}_i, \bar\kappa_i} \leq \epsilon_{\underline{\kappa}_i, \infty}$, this yields
    \begin{equation}
        \label{epsilonkiupandeta23leftbound}
        \epsilon_{\underline{\kappa}_i, \infty} \gtrapprox \ckr\nu\eta^{2/3} \ln(\bar{\kappa}_i/\underline{\kappa}_i).
    \end{equation}
    Using \eqref{epsilonkiupandeta23leftbound}, we obtain the upper bound
    \begin{equation}
        \label{eqhighpassksigmaketaupper}
        \kappa_{\sigma, \underline{\kappa}_i}^2 = \frac{\eta_{\underline{\kappa}_i,\infty}}{\epsilon_{\underline{\kappa}_i,\infty}} \lessapprox \frac{\eta}{\ckr\nu\eta^{2/3}\ln(\bar{\kappa}_i/\underline{\kappa}_i)} = \frac{\kappa_\eta^2}{\ckr\ln(\bar{\kappa}_i/\underline{\kappa}_i)}.
    \end{equation}

    Now, using the upper bound in \eqref{etaklowikhiietabothends},
    \[  
        \epsilon_{\bar\kappa_i,\infty} \leq \frac{1}{\bar\kappa_i^2} \eta_{\bar\kappa_i,\infty} \lessapprox \frac{1}{\bar\kappa_i^2}\left(1 - \frac{\ckr\bar{\kappa}_i^2}{2\kappa_\eta^2}\right)\eta = \frac{\kappa_\eta^2}{\bar\kappa_i^2}\left(1 - \frac{\ckr\bar{\kappa}_i^2}{2\kappa_\eta^2}\right)\frac{\eta}{\kappa_\eta^2} = \left(\frac{\kappa_\eta^2}{\ckr\bar\kappa_i^2} - \frac{1}{2}\right)\ckr\nu\eta^{2/3}.
    \]
    Adding up, we obtain
    \begin{equation}
        \label{epsilonkiupandeta23rightbound}
        \epsilon_{\underline{\kappa}_i, \infty} = \epsilon_{\underline{\kappa}_i, \bar\kappa_i} + \epsilon_{\bar\kappa_i,\infty} \lessapprox \left(\ln(\bar{\kappa}_i/\underline{\kappa}_i) + \frac{\kappa_\eta^2}{\ckr\bar\kappa_i^2} - \frac{1}{2}\right) \ckr\nu\eta^{2/3}.
    \end{equation}
    Then, combining \eqref{etaklowikhiiapprox} with the upper bound in \eqref{epsilonkiupandeta23rightbound}, we find the lower bound
    \begin{equation}
        \label{eqhighpassksigmaketalower}
        \kappa_{\sigma, \underline{\kappa}_i}^2 = \frac{\eta_{\underline{\kappa}_i,\infty}}{\epsilon_{\underline{\kappa}_i,\infty}} \geq \frac{\eta_{\underline{\kappa}_i,\bar\kappa_i}}{\epsilon_{\underline{\kappa}_i,\infty}} \gtrapprox \frac{\frac{1}{2}\ckr\nu\eta^{2/3} \bar{\kappa}_i^2}{\ckr\nu\eta^{2/3}\left(\ln(\bar{\kappa}_i/\underline{\kappa}_i) + \frac{\kappa_\eta^2}{\ckr\bar\kappa_i^2} - \frac{1}{2}\right)} = \frac{\bar\kappa_i^2}{2\left(\ln(\bar{\kappa}_i/\underline{\kappa}_i) + \frac{\kappa_\eta^2}{\ckr\bar\kappa_i^2} - \frac12\right)}.
    \end{equation}
    Estimates \eqref{eqhighpassksigmaketalower} and \eqref{eqhighpassksigmaketaupper} yield \eqref{eqhighpassksigmaketa}.    
\end{proof}

The previous bounds yield an estimate for the fraction of the energy dissipation that occurs within the inertial range and beyond. Indeed, consider the quantity
\begin{equation} \label{def:r_QP_alt}
    r_{\underline{\kappa}_i}
    =
    \frac{
    \langle |A^{1/2}Q_{\underline{\kappa}_i}u|^2 \rangle
    }{
    \langle |A^{1/2}u|^2 \rangle 
    } .
\end{equation}
We have the following corollary concerning $r_{\underline{\kappa}_i}$.

\begin{coro} \label{rbndcor}
    Under the assumptions of Theorem \ref{thmhighpassksigmaketa}, the quantity $r_{\underline{\kappa}_i}$ defined in \eqref{def:r_QP_alt} satisfies the following bounds:
    \begin{equation} 
        \label{general_keta_ksigma_relation_r_alt}
        \ckr\frac{\kappa_\sigma^2}{\kappa_\eta^2} \ln(\bar{\kappa}_i/\underline{\kappa}_i) \lessapprox r_{\underline{\kappa}_i} \lessapprox \ckr \frac{\kappa_\sigma^2}{\kappa_\eta^2}\left(\ln(\bar{\kappa}_i/\underline{\kappa}_i) + \frac{\kappa_\eta^2}{\ckr\bar\kappa_i^2} - \frac{1}{2}\right).
    \end{equation}
\end{coro}

\begin{proof}
    We can write $r_{\underline{\kappa}_i} = \epsilon_{\underline{\kappa}_i,\infty}/\epsilon$. Then, using \eqref{epsilonkiupandeta23leftbound} and the identity $\kappa_\sigma^2 = \eta / \epsilon$,
    \[ 
        r_{\underline{\kappa}_i} = \frac{\epsilon_{\underline{\kappa}_i,\infty}}{\epsilon} \gtrapprox \frac{\ckr\nu\eta^{2/3}}{\epsilon} \ln(\bar{\kappa}_i/\underline{\kappa}_i) = \ckr\frac{\nu}{\eta^{1/3}}\frac{\eta}{\epsilon} \ln(\bar{\kappa}_i/\underline{\kappa}_i) = \ckr\frac{\kappa_\sigma^2}{\kappa_\eta^2} \ln(\bar{\kappa}_i/\underline{\kappa}_i).
    \]
    Now, using \eqref{epsilonkiupandeta23rightbound},
    \[
        r_{\underline{\kappa}_i} = \frac{\epsilon_{\underline{\kappa}_i,\infty}}{\epsilon} \lessapprox \frac{\left(\ln(\bar{\kappa}_i/\underline{\kappa}_i) + \frac{\kappa_\eta^2}{\ckr\bar\kappa_i^2} - \frac{1}{2}\right) \ckr\nu\eta^{2/3}}{\epsilon} = \left(\ln(\bar{\kappa}_i/\underline{\kappa}_i) + \frac{\kappa_\eta^2}{\ckr\bar\kappa_i^2} - \frac{1}{2}\right) \ckr \frac{\kappa_\sigma^2}{\kappa_\eta^2}.
    \]
    Combining both estimates yields \eqref{general_keta_ksigma_relation_r_alt}.
\end{proof}

\begin{remark}
    \label{rmknegligeablequotientr}
    In the purely stochastic case, we have seen in Theorem \ref{Thm:pure_sto} that $\kappa_\sigma$ stays pinned to the forced scales. As a result, it follows from Corollary \ref{rbndcor} that, in turbulent flows driven by purely stochastic forces, as $\kappa_\eta \rightarrow \infty$, the quotient $r_{\underline{\kappa}_i}$ decays to zero, provided $\overline{\ka}_i \to \infty$. This would mean that the energy dissipation within the inertial range and beyond becomes negligible, as the stochastic Grashof number increases.
\end{remark}

The following result relates, more directly, the enstrophy dissipation scale $\kappa_\eta$ and the relative mean enstrophy injection rate $\Gamma$ to the deterministic and stochastic Grashof numbers.

\begin{theorem}
    \label{thmketaGammaturbulent}
    In the mixed-force case, assume the Kraichnan spectrum $\mathcal{E}(\kappa)\approx \ckr\eta^{2/3}\kappa^{-3}$ holds within a range $\underline{\kappa}_i \leq \kappa \leq \bar{\kappa}_i \leq \kappa_\eta$ with $\underline{\kappa}_i \ll \bar{\kappa}_i$. Assume, moreover, that the energy dissipation within the deterministic forcing range is controlled by that in the inertial range and beyond, in the sense that
    \begin{equation}
        \label{condepsilonforcebound}
        \epsilon_{\underline\ka_f, \bar\ka_f} \lesssim \epsilon_{\underline\ka_i, \infty}.
    \end{equation}
    Then,
    \begin{equation}
        \label{turbulentboundkappaetamixed}
        \left(\frac{\kappa_\eta}{\kappa_0}\right)^2 \lesssim \left(\frac{\bar\ka_f}{\kappa_0}\right)^{1/2}\Gd^{1/2}\left(\frac{\kappa_\eta^2}{\bar\kappa_i^2} + \ckr\ln\left(\frac{\bar{\kappa}_i}{\underline{\kappa}_i}\right)\right)^{1/4} + \Gs^{2/3},
    \end{equation}
    and
    \begin{equation}
        \label{turbulentboundongammamixed}
        |\Gamma| \lesssim \left(\frac{\bar\ka_f}{\kappa_0}\right)^{3/2}\Gd^{-1/2}\left(\frac{\kappa_\eta^2}{\bar\kappa_i^2} + \ckr\ln\left(\frac{\bar{\kappa}_i}{\underline{\kappa}_i}\right)\right)^{3/4} + \frac{\bar\ka_f}{\kappa_0}\frac{\Gs^2}{\Gd^2}
        \left(\frac{\kappa_\eta^2}{\bar\kappa_i^2} + \ckr\ln\left(\frac{\bar{\kappa}_i}{\underline{\kappa}_i}\right)\right)^{1/2}.
    \end{equation}
\end{theorem}

\begin{proof}
    With the assumption on the spectrum, Theorem \ref{thmhighpassksigmaketa} applies. In particular, the bound \eqref{epsilonkiupandeta23rightbound} in the proof of Theorem \ref{thmhighpassksigmaketa} holds. Combining this bound with the assumption \eqref{condepsilonforcebound}, we find that
    \begin{equation}
        \label{boundonepsilonforcebyeta23}
        \epsilon_{\underline\ka_f, \bar\ka_f} \lesssim \left(\frac{\kappa_\eta^2}{\bar\kappa_i^2} + \ckr\ln\left(\frac{\bar{\kappa}_i}{\underline{\kappa}_i}\right)\right) \nu\eta^{2/3}.
    \end{equation}
    Using estimate \eqref{boundonepsilonforcebyeta23}, we find that
    \begin{align*}
        \langle |Au_{\underline\ka_f, \bar\ka_f}|^2 \rangle \leq \bar\ka_f^2 \langle |A^{1/2}u_{\underline\ka_f, \bar\ka_f}|^2 \rangle &= \bar\ka_f^2 \frac{\epsilon_{\underline\ka_f, \bar\ka_f}}{\kappa_0^2\nu} \\
        &\lesssim \frac{\bar\ka_f^2}{\kappa_0^2} \eta^{2/3} \left(\frac{\kappa_\eta^2}{\bar\kappa_i^2} + \ckr\ln\left(\frac{\bar{\kappa}_i}{\underline{\kappa}_i}\right)\right) = \nu^2 \frac{\bar\ka_f^2}{\kappa_0^2} \kappa_\eta^4 \left(\frac{\kappa_\eta^2}{\bar\kappa_i^2} + \ckr\ln\left(\frac{\bar{\kappa}_i}{\underline{\kappa}_i}\right)\right).
    \end{align*}
    With that, taking into account that $f$ is restricted to the modes between $\underline\ka_f$ and $\bar\ka_f$, we estimate
     \begin{align*}
  |\langle (f, Au) \rangle |           
        = | \langle (f, Au_{\underline\ka_f, \bar\ka_f}) \rangle | \leq |f|\langle |Au_{\underline\ka_f, \bar\ka_f}| \rangle &\leq |f| \langle |Au_{\underline\ka_f, \bar\ka_f}|^2 \rangle^{1/2} \\ 
        &\lesssim |f| \nu \frac{\bar\ka_f}{\kappa_0} \kappa_\eta^2 \left(\frac{\kappa_\eta^2}{\bar\kappa_i^2} + \ckr\ln\left(\frac{\bar{\kappa}_i}{\underline{\kappa}_i}\right)\right)^{1/2}.               
     \end{align*}   

    Dividing by $\nu^3\kappa_0^4$,
    \begin{equation} \label{fAU_bound}
        \frac{  
        |\langle (f, Au) \rangle|}{\nu^3\kappa_0^4} \lesssim \frac{\bar\ka_f}{\kappa_0} \frac{|f|}{{\nu^2\kappa_0^2}}\frac{\kappa_\eta^2}{\kappa_0^2} \left(\frac{\kappa_\eta^2}{\bar\kappa_i^2} + \ckr\ln\left(\frac{\bar{\kappa}_i}{\underline{\kappa}_i}\right)\right)^{1/2}.
    \end{equation}
    Using the definitions of $\Gamma$ and $\Gd$, this reads exactly as
    \begin{equation}
        \label{Gdsquarebound}
        |\Gamma|\Gd^2 \lesssim \frac{\bar\ka_f}{\kappa_0}\left(\frac{\kappa_\eta}{\kappa_0}\right)^2\Gd \left(\frac{\kappa_\eta^2}{\bar\kappa_i^2} + \ckr\ln\left(\frac{\bar{\kappa}_i}{\underline{\kappa}_i}\right)\right)^{1/2}.
    \end{equation}
    Inserting the estimate \eqref{Gdsquarebound}  into \eqref{kappaetaintermsofGammaandGrashofs}, we obtain
    \[
        \left(\frac{\kappa_\eta}{\kappa_0}\right)^6 \lesssim \frac{\bar\ka_f}{\kappa_0}\left(\frac{\kappa_\eta}{\kappa_0}\right)^2\Gd \left(\frac{\kappa_\eta^2}{\bar\kappa_i^2} + \ckr\ln\left(\frac{\bar{\kappa}_i}{\underline{\kappa}_i}\right)\right)^{1/2} + \tfrac12\Gs^2.
    \]
    Using that, if $s, \alpha, \beta \geq 0$ with $s^3 \leq \alpha s + \beta$, then $s \leq (2\alpha)^{1/2} + (2\beta)^{1/3}$ (otherwise $s^2 > 2\alpha$, $s^3 > 2\beta$ and thus $s^3 = s^3/2 + s^3/2 > \alpha s + \beta$), 
we obtain \eqref{turbulentboundkappaetamixed}.

Inserting \eqref{turbulentboundkappaetamixed}  into \eqref{Gdsquarebound} yields
    \[
        |\Gamma|\Gd^2 \lesssim \frac{\bar\ka_f}{\kappa_0}\left(\left(\frac{\bar\ka_f}{\kappa_0}\right)^{1/2}\Gd^{1/2}\left(\frac{\kappa_\eta^2}{\bar\kappa_i^2} + \ckr\ln\left(\frac{\bar{\kappa}_i}{\underline{\kappa}_i}\right)\right)^{1/4} + \Gs^{2/3}\right)\Gd \left(\frac{\kappa_\eta^2}{\bar\kappa_i^2} + \ckr\ln\left(\frac{\bar{\kappa}_i}{\underline{\kappa}_i}\right)\right)^{1/2}.
    \]
    Using Young's inequality,
    \[
        \Gs^{2/3}\Gd \leq \tfrac23\Gd^{3/2} + \tfrac13\Gs^2.
    \]
    Thus,
    \[
        |\Gamma|\Gd^2 \lesssim \frac{\bar\ka_f}{\kappa_0}\left(\left(\frac{\bar\ka_f}{\kappa_0}\right)^{1/2}\Gd^{3/2}\left(\frac{\kappa_\eta^2}{\bar\kappa_i^2} + \ckr\ln\left(\frac{\bar{\kappa}_i}{\underline{\kappa}_i}\right)\right)^{1/4} + \Gs^2\right)\left(\frac{\kappa_\eta^2}{\bar\kappa_i^2} + \ckr\ln\left(\frac{\bar{\kappa}_i}{\underline{\kappa}_i}\right)\right)^{1/2}.
    \]
    Dividing by $\Gd^2$ proves \eqref{turbulentboundongammamixed}.
\end{proof}

The following corollary follows directly from estimate \eqref{turbulentboundkappaetamixed} and establishes a more explicit bound for $\kappa_\eta$ in terms of the known parameters of the flow.

\begin{coro}
    \label{corokappaetaGeff}
    In the mixed-force case, under the conditions of Theorem \ref{thmketaGammaturbulent}, we have
    \begin{equation}
        \label{coroineqkappaetaGeff}
        \frac{\kappa_\eta}{\kappa_0} \lesssim \left( 1 + \left(\frac{\ckr}{2}\right)^{1/3} + \left(\frac{4}{3}\right)^{1/4}\left(\frac{\kappa_\eta^2}{\bar\kappa_i^2} + \frac{\ckr}{2}\ln G_{\mathrm{eff}}^{2/3}\right)^{1/4} \right)^{1/2} G_{\mathrm{eff}}^{1/3},
    \end{equation}
    for the effective Grashof number defined in \eqref{Grashofeffective}.

\end{coro}

\begin{proof}
    From the definition \eqref{Grashofeffective} of $G_{\mathrm{eff}}$, the first two factors of the first term in \eqref{turbulentboundkappaetamixed} satisfy
    \[
        \left(\frac{\bar\ka_f}{\kappa_0}\right)^{1/2}\Gd^{1/2} = \left(\left(\frac{\bar\ka_f}{\kappa_0}\right)^{3/2}\Gd^{3/2}\right)^{1/3} \leq G_{\mathrm{eff}}^{2/3},
    \]
    while the second term satisfies $\Gs^{2/3} \leq G_{\mathrm{eff}}^{2/3}$. Thus, \eqref{turbulentboundkappaetamixed} yields
    \[
        \left(\frac{\kappa_\eta}{\kappa_0}\right)^2 \lesssim \left(\left(\frac{\kappa_\eta^2}{\bar\kappa_i^2} + \ckr\ln\left(\frac{\bar{\kappa}_i}{\underline{\kappa}_i}\right)\right)^{1/4} + 1 \right)G_{\mathrm{eff}}^{2/3}.
    \]
    Using that $\kappa_0 \leq \underline{\kappa}_i \leq \bar\kappa_i \leq \kappa_\eta$, we have
    \[
        \left(\frac{\kappa_\eta}{\kappa_0}\right)^2 \lesssim \left(\left(\frac{\kappa_\eta^2}{\bar\kappa_i^2} + \frac{\ckr}{2}\ln\left(\frac{\kappa_\eta}{\kappa_0}\right)^2\right)^{1/4} + 1 \right)G_{\mathrm{eff}}^{2/3}.
    \]

Set
\[
s=\left(\frac{\kappa_\eta}{\kappa_0}\right)^2,
\qquad
a=\frac{\kappa_\eta^2}{\bar\kappa_i^2},
\qquad
b=\frac{\ckr}{2},
\qquad
y=(a+b\ln s)^{1/4},
\qquad
K=G_{\mathrm{eff}}^{2/3}.
\]
Then
\[
s\lesssim \bigl(1+(a+b\ln s)^{1/4}\bigr)K = \bigl(1+y\bigr)K .
\]
Since $\bar\kappa_f\geq\kappa_0$,
the definition \eqref{Grashofeffective} gives
$G_f\leq G_{\mathrm{eff}}^{4/3}$ and
$G_\Phi\leq G_{\mathrm{eff}}$.
Together with \eqref{kappaetaintermsofGammaandGrashofs},
the upper bound in \eqref{boundsforGamma}, and Young's
inequality, these imply
\[
\left(\frac{\bar\kappa_i}{\underline{\kappa}_i}\right)^6
\leq s^3
=\Gamma G_f^2+\tfrac12G_\Phi^2
\leq \tfrac32(G_f^2+G_\Phi^2)
\leq 3\max\{G_{\mathrm{eff}}^{8/3},G_{\mathrm{eff}}^2\}.
\]
Since $\underline{\kappa}_i \ll \bar\kappa_i$, this bound implies $G_{\mathrm{eff}}\gg1$ and hence $K\geq1$. Taking logarithms in $s\leq C(1+y)K$ and using $\ln(1+y)\leq y$ and Young's inequality, we obtain
\[
\begin{aligned}
y^4
&\leq a+b\ln C+b\ln K+b\ln(1+y)\\
&\leq a+b\ln C+b\ln K+\frac14y^4+\frac34b^{4/3}.
\end{aligned}
\]
Subtracting $\frac14y^4$ from both sides and using $b\ln C\lesssim a$
since $a\geq1$ and $0<b\leq1/2$, it follows that
\[
y
\lesssim \left(\frac43(a+b\ln K)+b^{4/3}\right)^{1/4}
\leq \left(\frac43\right)^{1/4}(a+b\ln K)^{1/4}
+b^{1/3}.
\]
We substitute this bound into $s\lesssim (1+y)K$.
Since $K=G_{\mathrm{eff}}^{2/3}$, we find that

    \[
        \left(\frac{\kappa_\eta}{\kappa_0}\right)^2 \lesssim \left( 1 + \left(\frac{\ckr}{2}\right)^{1/3} + \left(\frac{4}{3}\right)^{1/4}\left(\frac{\kappa_\eta^2}{\bar\kappa_i^2} + \frac{\ckr}{2}\ln G_{\mathrm{eff}}^{2/3}\right)^{1/4} \right)G_{\mathrm{eff}}^{2/3}.
    \]
    Taking the square root yields \eqref{coroineqkappaetaGeff}.
\end{proof}

The following result rewrites \eqref{coroineqkappaetaGeff} in a simpler form, which will be used in the proofs of the subsequent theorems.

\begin{coro}
    \label{corokappaetaGeff2}
    Under the hypotheses of Corollary~\ref{corokappaetaGeff}, assuming in addition that $(\ckr/2)^{1/6} \lesssim 1$ and $(\kappa_\eta/\bar\kappa_i)^{1/4} \lesssim 1$, we have
    \begin{equation} 
        \label{eq:mixed_Geff_upper}
        \frac{\kappa_\eta}{\kappa_0} \lesssim \left( 1 + \ln G_{\mathrm{eff}}^{2/3}\right)^{1/8} G_{\mathrm{eff}}^{1/3}.
    \end{equation}
    Moreover, for $\kappa_0\le\underline\kappa_i\le\bar\kappa_i\le\kappa_\eta$, we obtain
    \begin{equation}
    \label{eq:spectral_bracket_log_bound}
        \frac{\kappa_\eta^2}{\bar\kappa_i^2}
        +\ckr\ln\frac{\bar\kappa_i}{\underline\kappa_i}
        \lesssim
        1+\ln\frac{\kappa_\eta}{\kappa_0}\lesssim
        1+\ln G_{\mathrm{eff}}^{2/3}.
    \end{equation}
\end{coro}

\begin{proof}
    By subadditivity of the root powers, \eqref{coroineqkappaetaGeff} implies
    \[ 
        \frac{\kappa_\eta}{\kappa_0} \lesssim \left( 1 + \left(\frac{\ckr}{2}\right)^{1/6} + \left(\frac{4}{3}\right)^{1/8}\max\left\{\left(\frac{\kappa_\eta}{\bar\kappa_i}\right)^{1/4}, \left(\frac{\ckr}{2}\right)^{1/8}\right\}\left(1 + \ln G_{\mathrm{eff}}^{2/3}\right)^{1/8}\right) G_{\mathrm{eff}}^{1/3}.
    \]
    Under the assumptions $(\ckr/2)^{1/6} \lesssim 1$ and $(\kappa_\eta/\bar\kappa_i)^{1/4} \lesssim 1$, this implies \eqref{eq:mixed_Geff_upper}. Taking logarithms in \eqref{eq:mixed_Geff_upper} yields then \eqref{eq:spectral_bracket_log_bound}. 
\end{proof}

Under the Kraichnan spectrum assumption, the following result gives a lower bound for $\kappa_\eta/\kappa_0$ in terms of $G_{\mathrm{eff}}^{1/3}$, up to a logarithmic correction, provided that $G_\Phi/G_{\mathrm{eff}}$ is bounded away from zero ($G_\Phi/G_{\mathrm{eff}} \gtrsim 1$).

\begin{theorem}
\label{thmkappaetaGefflowerbound}
Under the assumptions of Theorem \ref{thmketaGammaturbulent} and assuming that $(\ckr/2)^{1/6} \lesssim 1$ and $(\kappa_\eta/\bar\kappa_i)^{1/4} \lesssim 1$, we obtain
\begin{equation} \label{keta_lowerbound}
\frac{\kappa_\eta}{\kappa_0}
\gtrsim
\frac{G_\Phi}
{G_{\mathrm{eff}}^{2/3}
\left(1+\ln G_{\mathrm{eff}}^{2/3}\right)^{1/4}}
= \frac{\Gs}{G_{\mathrm{eff}}} \frac{G_{\mathrm{eff}}^{1/3}}
{\left(1+\ln G_{\mathrm{eff}}^{2/3}\right)^{1/4}}.
\end{equation}
\end{theorem}

\begin{proof}
    
Dividing the enstrophy balance \eqref{ens_bal} by $\nu^3\kappa_0^4$, then using the energy spectrum conditions and the estimate from \eqref{fAU_bound}, \eqref{eq:mixed_Geff_upper} and \eqref{eq:spectral_bracket_log_bound}, gives
\[
\begin{aligned}
\frac12G_\Phi^2
&=
\left(\frac{\kappa_\eta}{\kappa_0}\right)^6
-\frac{\langle(f,Au)\rangle}{\nu^3\kappa_0^4}\\
&\lesssim
\left(\frac{\kappa_\eta}{\kappa_0}\right)^6
+
\frac{\bar\kappa_f}{\kappa_0}G_f
\left(\frac{\kappa_\eta}{\kappa_0}\right)^2
\left(\frac{\kappa_\eta^2}{\bar\kappa_i^2} + \ckr\ln\left(\frac{\bar{\kappa}_i}{\underline{\kappa}_i}\right)\right)^{1/2}\\
&\lesssim
\left(\frac{\kappa_\eta}{\kappa_0}\right)^2
\left(1+\ln G_{\mathrm{eff}}^{2/3}\right)^{1/2}G_{\mathrm{eff}}^{4/3} + \frac{\bar\kappa_f}{\kappa_0}G_f
\left(\frac{\kappa_\eta}{\kappa_0}\right)^2
\left(1+\ln G_{\mathrm{eff}}^{2/3}\right)^{1/2} \\
&\lesssim
\left(\frac{\kappa_\eta}{\kappa_0}\right)^2
G_{\mathrm{eff}}^{4/3}
\left(1+\ln G_{\mathrm{eff}}^{2/3}\right)^{1/2}.
\end{aligned}
\]
The last inequality follows from the definition of $G_{\mathrm{eff}}$. Taking square roots and rearranging proves \eqref{keta_lowerbound}.
\end{proof}

In the regime $G_\Phi/G_{\mathrm{eff}}\to0$, the following theorem gives a lower bound for $\kappa_\eta/\kappa_0$ in terms of $G_{\mathrm{eff}}^{1/3}$, up to a logarithmic correction, with a prefactor involving $r_{\underline{\kappa}_i}^{1/4}$, where $r_{\underline{\kappa}_i}$ is defined in \eqref{def:r_QP_alt}. Numerical computations suggest that the mixed flow retains the deterministic turbulent property $r_{\underline{\kappa}_i}\gtrsim1$ in this regime (see Figure~\ref{Fig:Geff_new24} (right)), so the prefactor remains bounded away from zero.

\begin{theorem}
\label{thm:mixed_lower_with_r}
Assume that the conditions of Theorem~\ref{thmketaGammaturbulent} hold and that
$
    \Gd \ge
    \frac{2}{c_L}
    \left(\frac{\bar\kappa_f}{\kappa_0}\right)^{3/2}
$
and that $(\ckr/2)^{1/6} \lesssim 1$ and $(\kappa_\eta/\bar\kappa_i)^{1/4} \lesssim 1$.
Then, with $r_{\underline{\kappa}_i}$ defined in \eqref{def:r_QP_alt},
\begin{equation}
\label{eq:mixed_lower_with_r}
    \frac{\kappa_\eta}{\kappa_0}
    \gtrsim
    r_{\underline{\kappa}_i}^{1/4}
    \left(\frac{\kappa_0}{\bar\kappa_f}\right)^{1/8}
    \frac{\Gd^{1/4}}
    {\left(1+\ln G_{\mathrm{eff}}^{2/3}\right)^{1/4}}=
r_{\underline{\kappa}_i}^{1/4}
\left(\frac{\kappa_0}{\bar\kappa_f}\right)^{3/8}
\left[1-\left(\frac{G_\Phi}{G_{\mathrm{eff}}}\right)^2\right]^{1/6}
\frac{G_{\mathrm{eff}}^{1/3}}
{\left(1+\ln G_{\mathrm{eff}}^{2/3}\right)^{1/4}}.
\end{equation}
\end{theorem}

\begin{proof}
Following the argument in \cite{Dascaliuc2008}, we test \eqref{eqnsemixed} against $f$ and take the long-time average. Applying Ladyzhenskaya's and Poincar\'e's inequalities then gives
\[
\begin{aligned}
|f|^2
&=\nu\langle(Au,f)\rangle
  +\langle(B(u,u),f)\rangle\\
&\le
\nu\bar\kappa_f|f|
\langle|A^{1/2}u|^2\rangle^{1/2}
+
c_L\left(\frac{\bar\kappa_f}{\kappa_0}\right)^{1/2}
|f|\langle|A^{1/2}u|^2\rangle.
\end{aligned}
\]
Dividing by $\nu^2\kappa_0^2|f|$ and solving the resulting quadratic inequality, the assumption on $\Gd$ yields
\begin{equation} \label{thm417_no_r}
    \frac{\langle|A^{1/2}u|^2\rangle}
         {\nu^2\kappa_0^2}
    \ge
    \frac{1}{2c_L}
    \left(\frac{\kappa_0}{\bar\kappa_f}\right)^{1/2}
    \Gd.
\end{equation}
On the other hand, by \eqref{epsilonkiupandeta23rightbound} and \eqref{eq:spectral_bracket_log_bound}, after dividing by $\nu^3\kappa_0^4$, we obtain
\begin{equation} \label{thm417_with_r}
\begin{aligned}
r_{\underline{\kappa}_i} \frac{\langle|A^{1/2}u|^2\rangle}{\nu^2\kappa_0^2}
=
\frac{\langle|A^{1/2}Q_{\underline\kappa_i}u|^2\rangle}
     {\nu^2\kappa_0^2}
&\lesssim
\left(\frac{\kappa_\eta}{\kappa_0}\right)^4
\left(
    \frac{\kappa_\eta^2}{\bar\kappa_i^2}
    +\ckr\ln\frac{\bar\kappa_i}{\underline\kappa_i}
\right)\\
&\lesssim
\left(\frac{\kappa_\eta}{\kappa_0}\right)^4
\left(1+\ln G_{\mathrm{eff}}^{2/3}\right).
\end{aligned}
\end{equation}
Combining the estimates \eqref{thm417_no_r} and \eqref{thm417_with_r} proves the inequality in \eqref{eq:mixed_lower_with_r}. The equality in \eqref{eq:mixed_lower_with_r} follows from the definition of $G_{\mathrm{eff}}$ in \eqref{Grashofeffective}.
\end{proof}

Suppose the quotient $\Gs / G_{\mathrm{eff}}$ is fixed, or more generally that $\Gs / G_{\mathrm{eff}} \gtrsim 1$. Under the Kraichnan spectrum assumptions, the equation \eqref{keta_lowerbound} provides a lower bound for $\kappa_\eta/\ka_0$ in terms of $G_{\mathrm{eff}}^{1/3}$. Combining this with the upper bound \eqref{eq:mixed_Geff_upper}, we obtain
\begin{equation} \label{mixed_force_kappa_relation}
    \frac{\kappa_\eta}{\ka_0}
    \sim
    G_{\mathrm{eff}}^{1/3}
\end{equation}
up to logarithmic corrections. This relation removes the additional algebraic dependence on $\Gd$ that appears in the prefactors of \eqref{keta_lo_bd_wo} and \eqref{keta_up_bd_wo}. To keep the ratio $\Gs / G_{\mathrm{eff}}$ fixed, we can either vary only the viscosity $\nu$ or change the stochastic forcing amplitude in proportion to the $3/4$ power of the deterministic forcing amplitude. 

In the regime $\Gs/G_{\mathrm{eff}}\to0$, we consider mixed flows that retain the deterministic turbulent property $r_{\underline{\kappa}_i}\gtrsim1$. 
Then \eqref{eq:mixed_lower_with_r} provides a lower bound for $\kappa_\eta/\kappa_0$ in terms of $G_{\mathrm{eff}}^{1/3}$, up to logarithmic corrections. Together with \eqref{eq:mixed_Geff_upper}, this gives \eqref{mixed_force_kappa_relation} in this regime as well. Details of the numerical simulations exploring both regimes can be found in Subsection \ref{mixed_force_simulations}.

\section{Numerical results} \label{num_sec_5}

Although the theoretical framework allows the deterministic and stochastic forcings to act on any prescribed finite set of Fourier modes, all numerical experiments in Section~\ref{num_sec_5} use the same Fourier shell of active modes in both cases. More precisely, in the computations we take the independent representative modes to be
\begin{equation} \label{sto_phi}
    K_{\rm num}
    :=
    \left\{
    k=(k_x,k_y): k_x,k_y\in\{6,7,8,9\},\;
    81 < k_x^2+k_y^2\le 144
    \right\}.
\end{equation}
The corresponding conjugate modes are included through the reality condition. Thus $K_{\rm num}$ should be viewed as the particular finite subset of the Fourier shell used in the numerical implementation.
The deterministic forcing is scaled by
$
f=\phi f_0,
$
where $f_0$ is fixed, with randomly chosen Fourier coefficients supported on the shell $9 < |k|\le 12$. Here $\phi$ is a dimensionless scaling parameter, with $f_0$ carrying the dimensions of $f$. The noise amplitude $\zeta$ has dimensions $LT^{-3/2}$ under our dimensionless definition of $\Phi$ specified in \eqref{phi_def_speci}, where $L$ and $T$ denote length and time, respectively.

In the numerical simulations, we fix the units of length and time and set all the parameter values as plain numbers, interpreted physically in terms of the corresponding units. This includes the Fourier coefficients of $f_0$ and the noise amplitude $\zeta$. We set $L=2\pi$, so that $\kappa_0 = 1$, and let the viscosity take specific values within the range $3 \times 10^{-5} \leq \nu \leq 5 \times 10^{-3}$, as detailed below.

In Sections~\ref{num_time}--\ref{num_wave_rel}, the purely deterministic case with $\phi=1.0 \times 10^{-2}$ and the purely stochastic case with $\zeta=1.2 \times 10^{-3}$ are considered. The two pure cases are compared with varying forcing amplitudes in Subsection~\ref{Num:2}. The mixed case is considered in Section~\ref{mixed_force_simulations}. For both the stochastic and deterministic simulations, the initial condition is taken to be the zero state, $u_0=0$.

\subsection{Time series plots} \label{num_time}
\begin{figure}[ht]
\centerline{
\includegraphics[width=8.2cm, height=6.5cm]{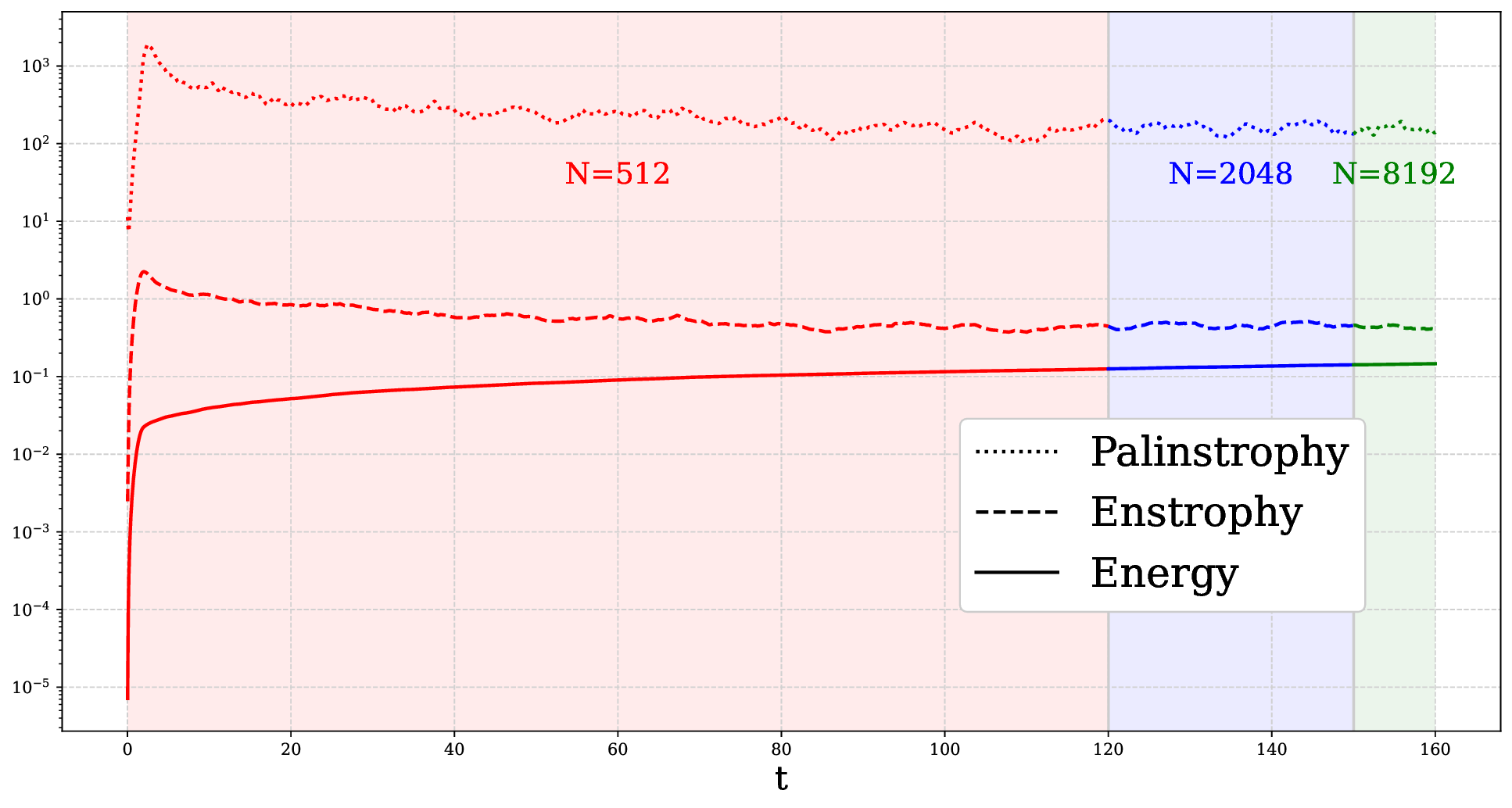}\
\includegraphics[width=8.2cm, height=6.5cm]{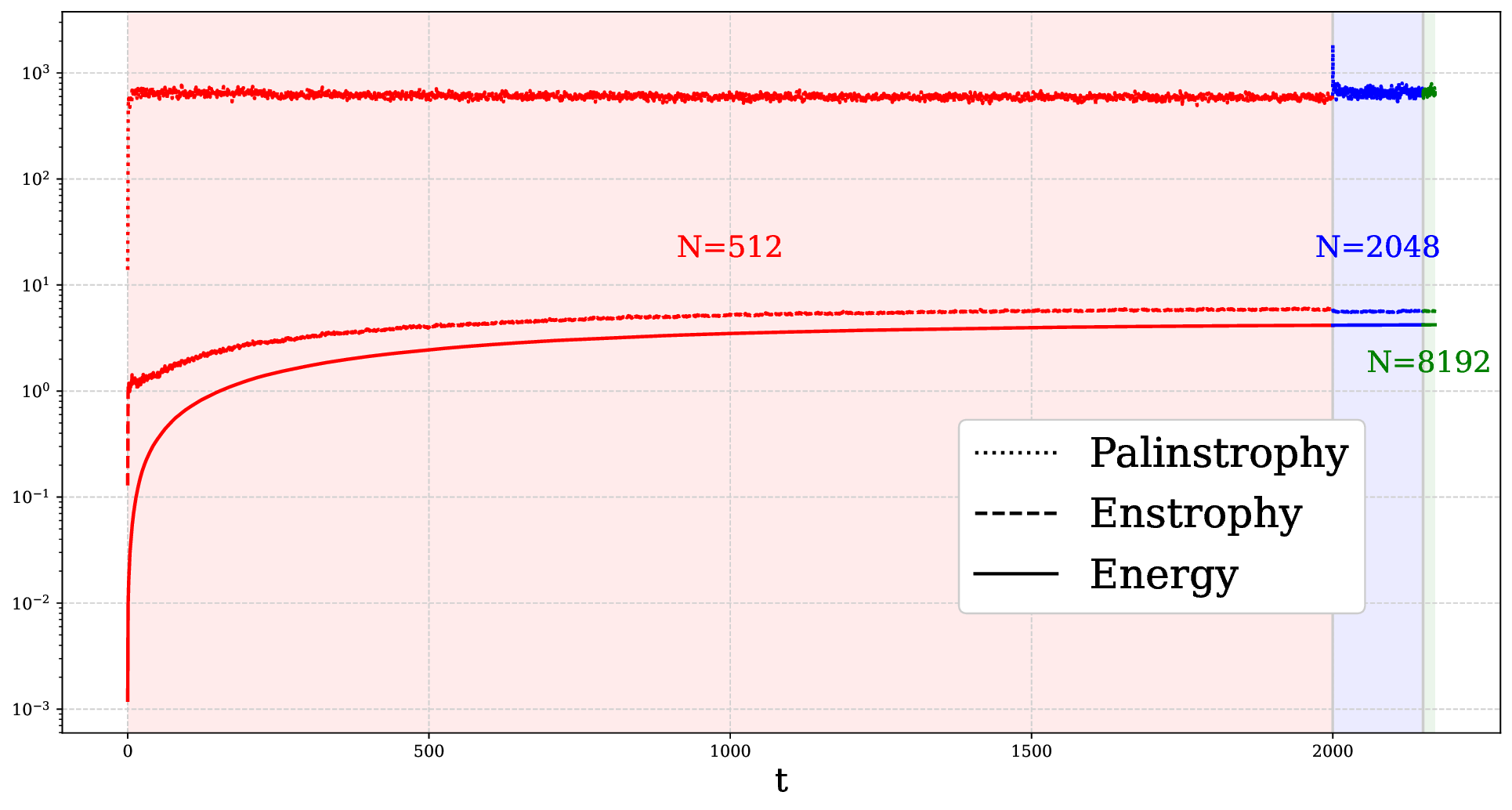}}
\caption{Time series plots for $\nu=2.5\times10^{-4}$. Left: Deterministic. Right: Stochastic.}
\label{Fig:Time_series_plot}
\end{figure}

Time integration of the deterministic NSE dynamics is carried out using a third-order Adams--Bashforth (AB3) scheme \cite{cheng2017long}. In the stochastic simulations, the same AB3 scheme is used for the drift, while the additive white-in-time forcing is discretized using the Euler--Maruyama (EM) method \cite{feng2024high,higham2001algorithmic}. The time step size depends on the numerical resolution $N$, the forcing factors $\phi$ and $\zeta$, and the viscosity $\nu$.  As time evolves, the spatial resolution is progressively increased, as illustrated by the time series plots in Figure~\ref{Fig:Time_series_plot} (left), which shows the instantaneous energy $|u|^2$, enstrophy $|A^{1/2}u|^2$, and palinstrophy $|Au|^2$. We observe that, in the stochastic case, the energy and enstrophy require a longer integration time to reach a statistically stationary regime. Therefore, we evolve the stochastic simulation over a longer time interval, as shown in Figure~\ref{Fig:Time_series_plot} (right).

\begin{figure}[ht]
\centerline{
\includegraphics[width=8.2cm, height=6cm]{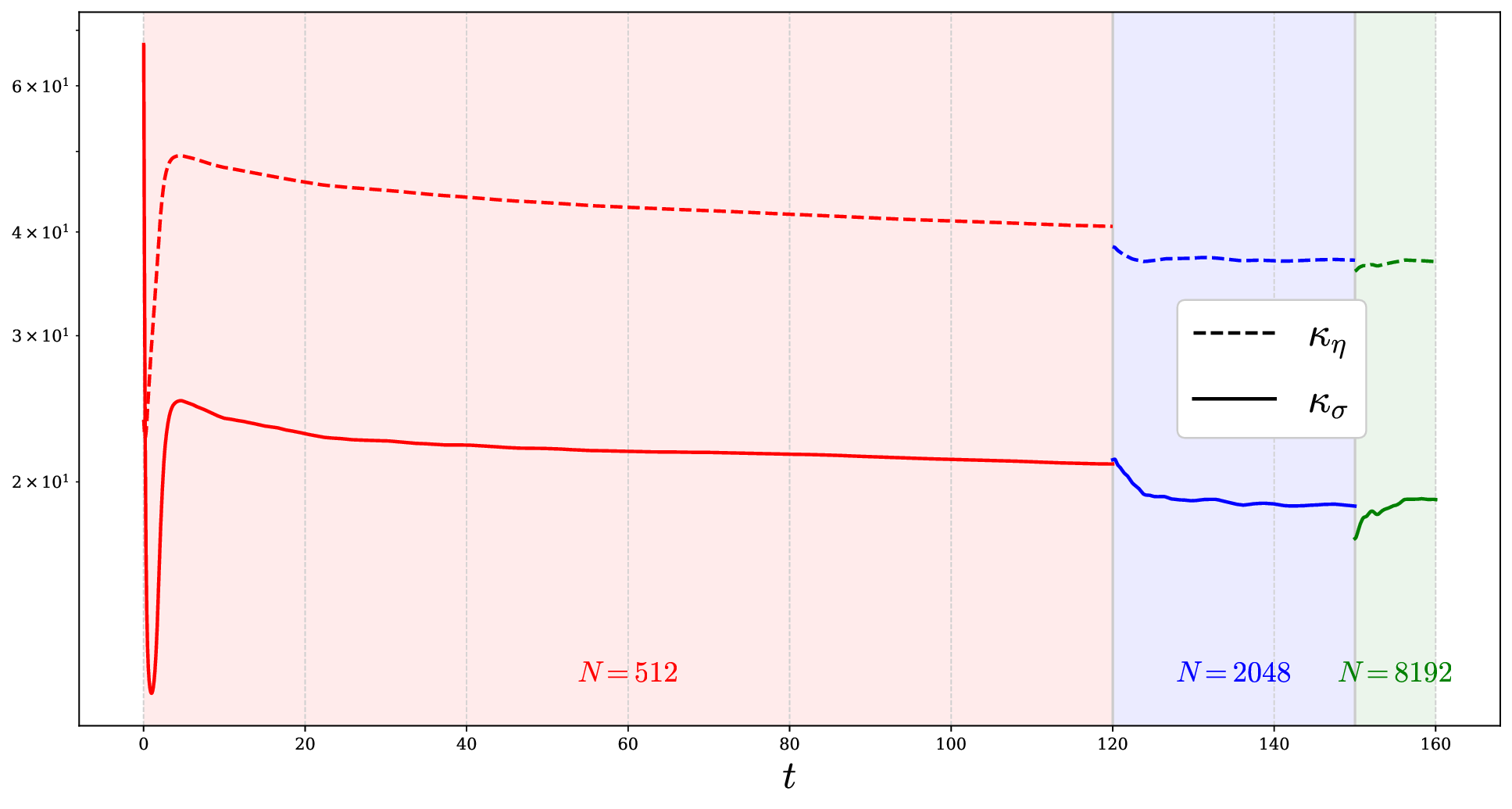}\
\includegraphics[width=8.2cm, height=6cm]{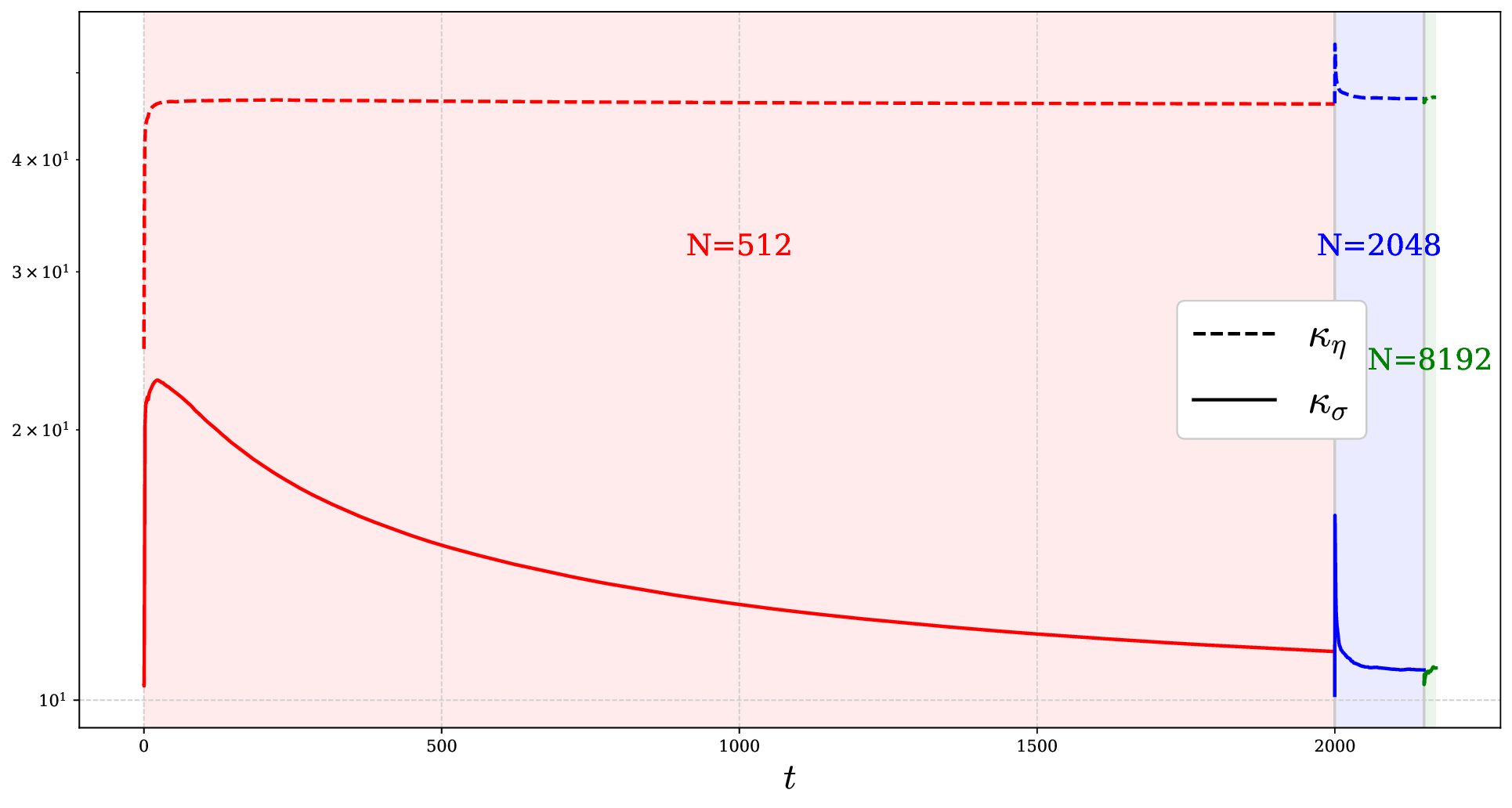}}
\caption{Time series plots for $\kappa_\sigma$ and $\kappa_\eta$ with $\nu=2.5\times10^{-4}$. The wavenumbers are computed from cumulative time averages that restart at each change in resolution. Left: Deterministic case. Right: Stochastic case.}
\label{Fig:Time_series_wave}
\end{figure}

Figure~\ref{Fig:Time_series_wave} shows the time evolution of the
wavenumbers $\kappa_\sigma$ and $\kappa_\eta$. We observe that $\kappa_\eta$ stays at relatively large values in both the deterministic and stochastic simulations. By contrast, $\kappa_\sigma$ remains relatively large in the deterministic case, while in the stochastic case it decreases and approaches $10.5$. This behavior is consistent with \eqref{kappa_pure_sto}, which shows that, in the purely stochastic case, $\kappa_\sigma$ depends only on $\Phi$. Since $\Phi$ is fixed as in \eqref{sto_phi}, we obtain the rigorous value $\kappa_\sigma \approx 10.48$, which is in close agreement with the numerical results.

\begin{figure}[ht]
\centerline{
\includegraphics[width=8.2cm, height=6.5cm]{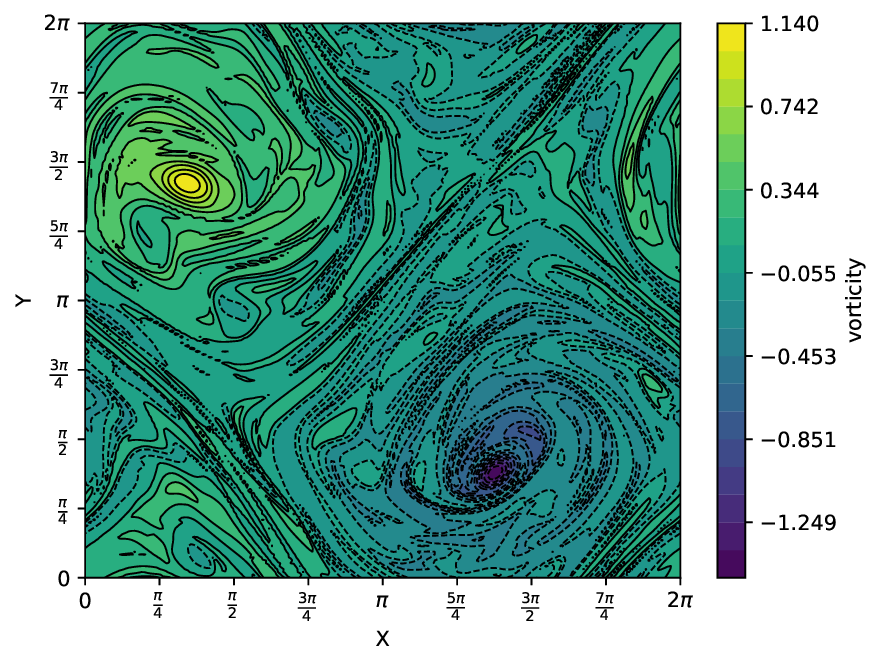}\
\includegraphics[width=8.2cm, height=6.5cm]{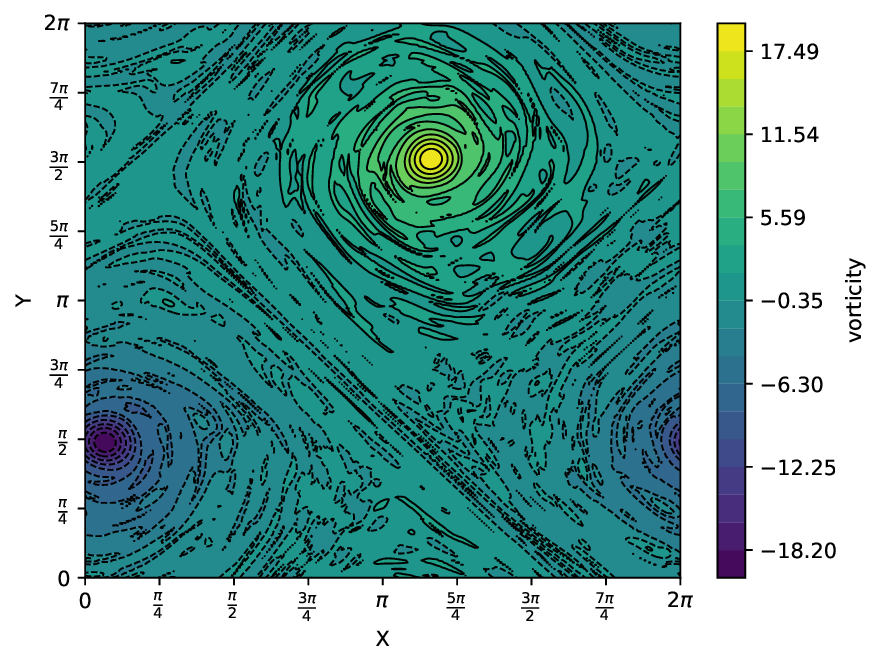}}
\caption{Physical space plots for $\nu=2.5\times10^{-4}$. Left: Deterministic. Right: Stochastic.}
\label{Fig:phys_plot}
\end{figure}

Figure~\ref{Fig:phys_plot} shows typical physical-space snapshots of the vorticity fields associated with the deterministic and stochastic solutions at the final time of the $N=2048$ computations shown in Figure~\ref{Fig:Time_series_plot}. In both the deterministic and stochastic cases, large-scale coherent structures are observed, consistent with inverse transfer of energy to the large scales. The stochastic case exhibits larger extrema and a more pronounced pair of opposing large-scale vortices, which might be related to the fact that $\kappa_\sigma$ is pinned to the forcing wavenumbers, piling up more energy in the larger scales.

\subsection{Computed energy spectra}

\begin{figure}[ht]
\centerline{\includegraphics[width=8.2cm, height=6cm]{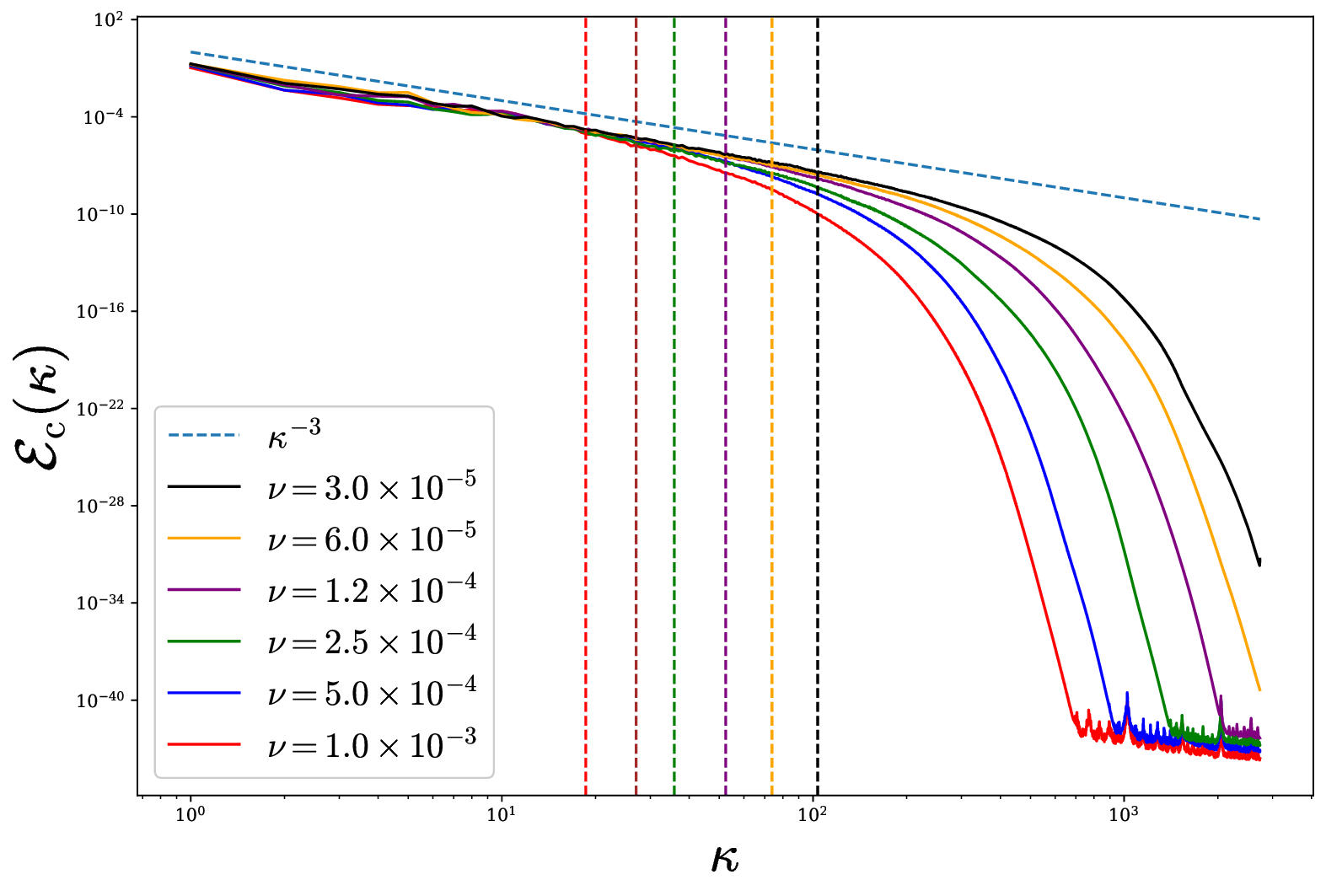}\ 
\includegraphics[width=8.2cm, height=6cm]{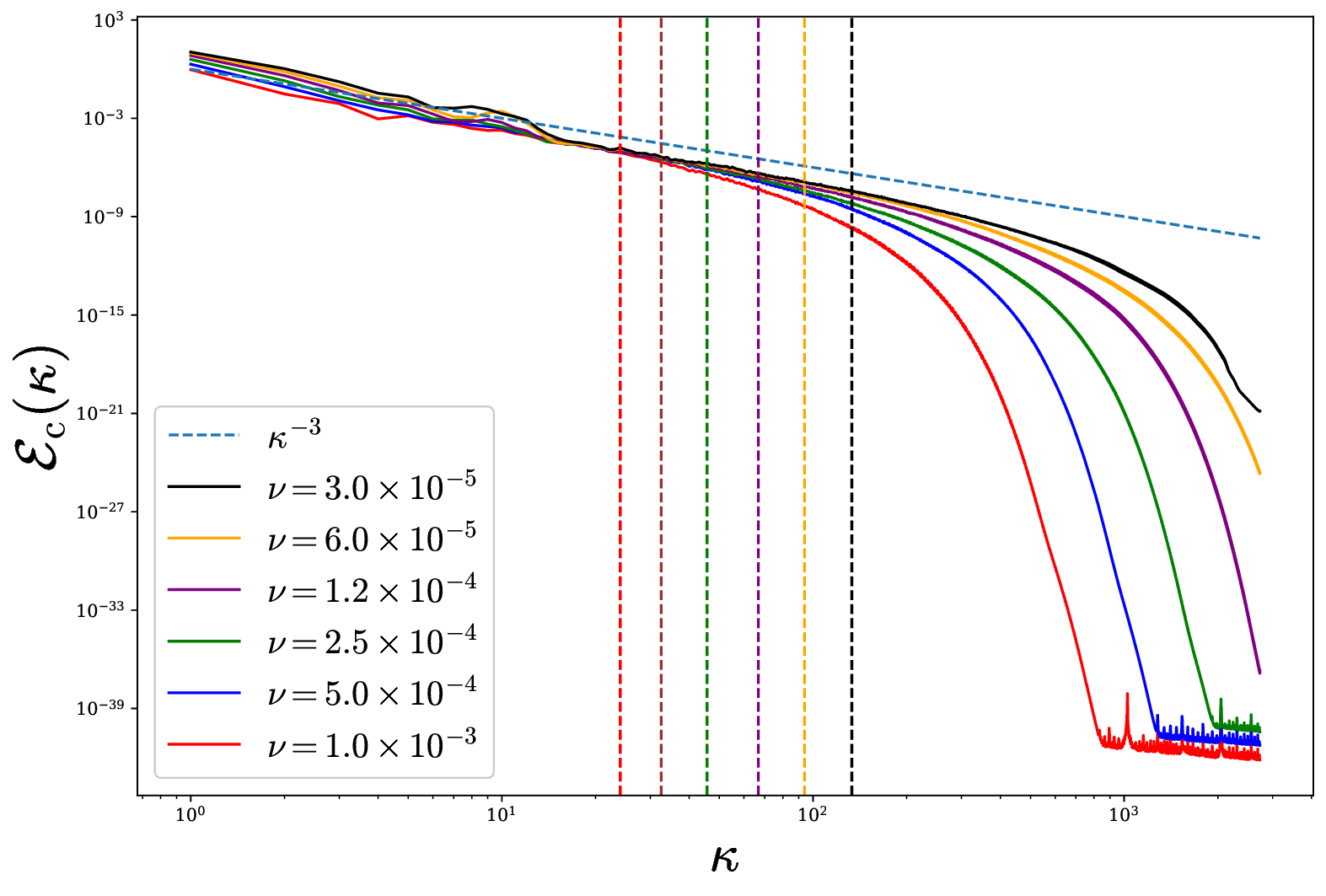}}
\caption{Computed energy spectra, $N=8192$. Left: Deterministic case. Right: Stochastic case. The vertical lines indicate the values of $\ka_\eta$.}
\label{Fig:NSE_ES}
\end{figure}

In this subsection, we fix $\phi = 1.0 \times 10^{-2}$ for the deterministic simulations and $\zeta = 1.2 \times 10^{-3}$ for the stochastic simulations, while varying the viscosity $\nu$ over the six values shown in Figure~\ref{Fig:NSE_ES}. Our goal is to compare the resulting energy spectra for the deterministic and stochastic simulations and to examine how well they agree with the theoretical predictions \eqref{cons:ckr}.

\setlength{\intextsep}{1pt}

The computed energy spectra for both the deterministic and stochastic simulations are shown in Figure~\ref{Fig:NSE_ES}. In both cases, the spectra appear to exhibit $\ka^{-3}$ scaling, which is consistent with the theoretical prediction of \cite{FJMR2002, PhysRevE}.

\setlength{\intextsep}{1pt}
\begin{figure}[H]
\centerline{\includegraphics[width=8.2cm, height=6cm]{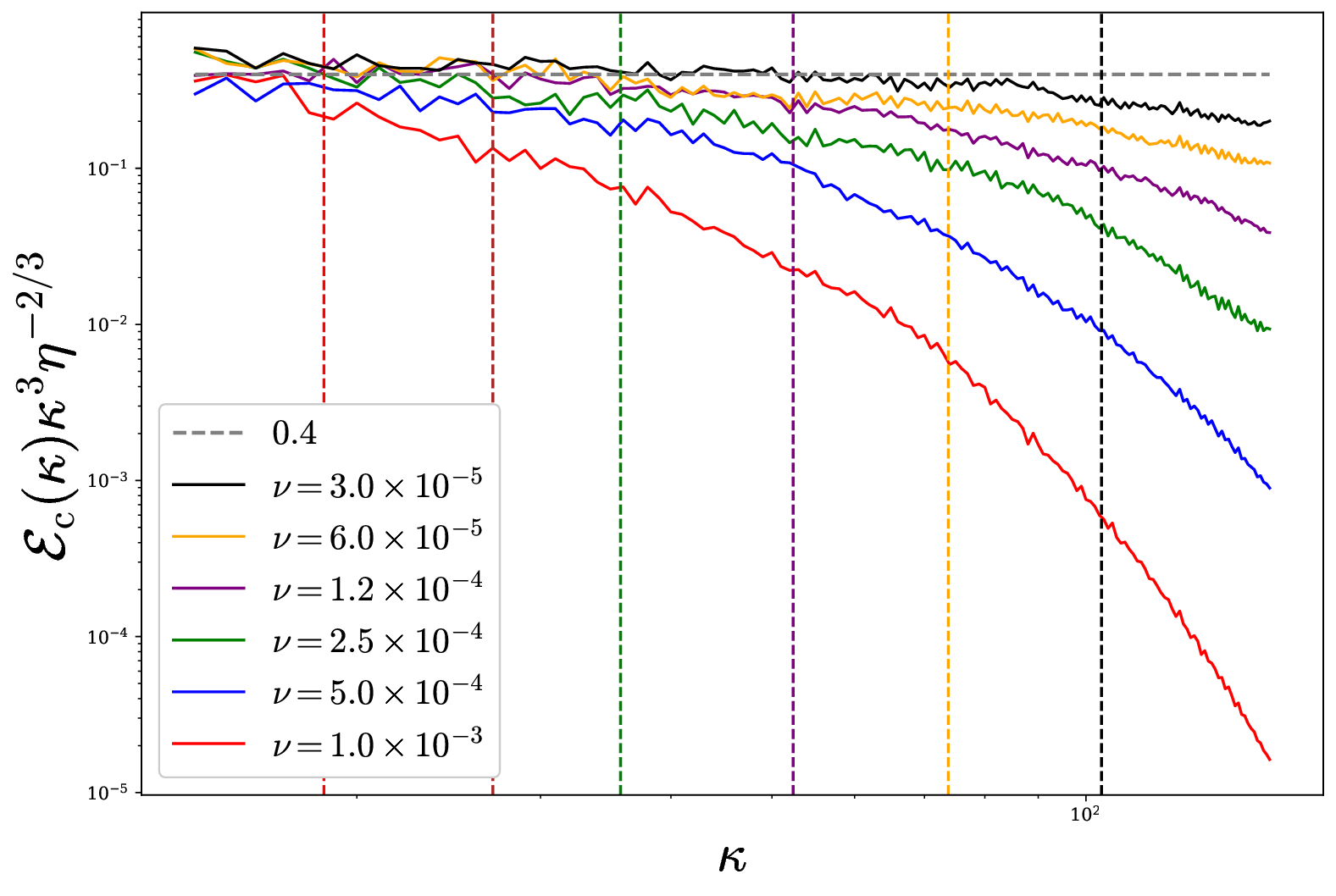}\ 
\includegraphics[width=8.2cm, height=6cm]{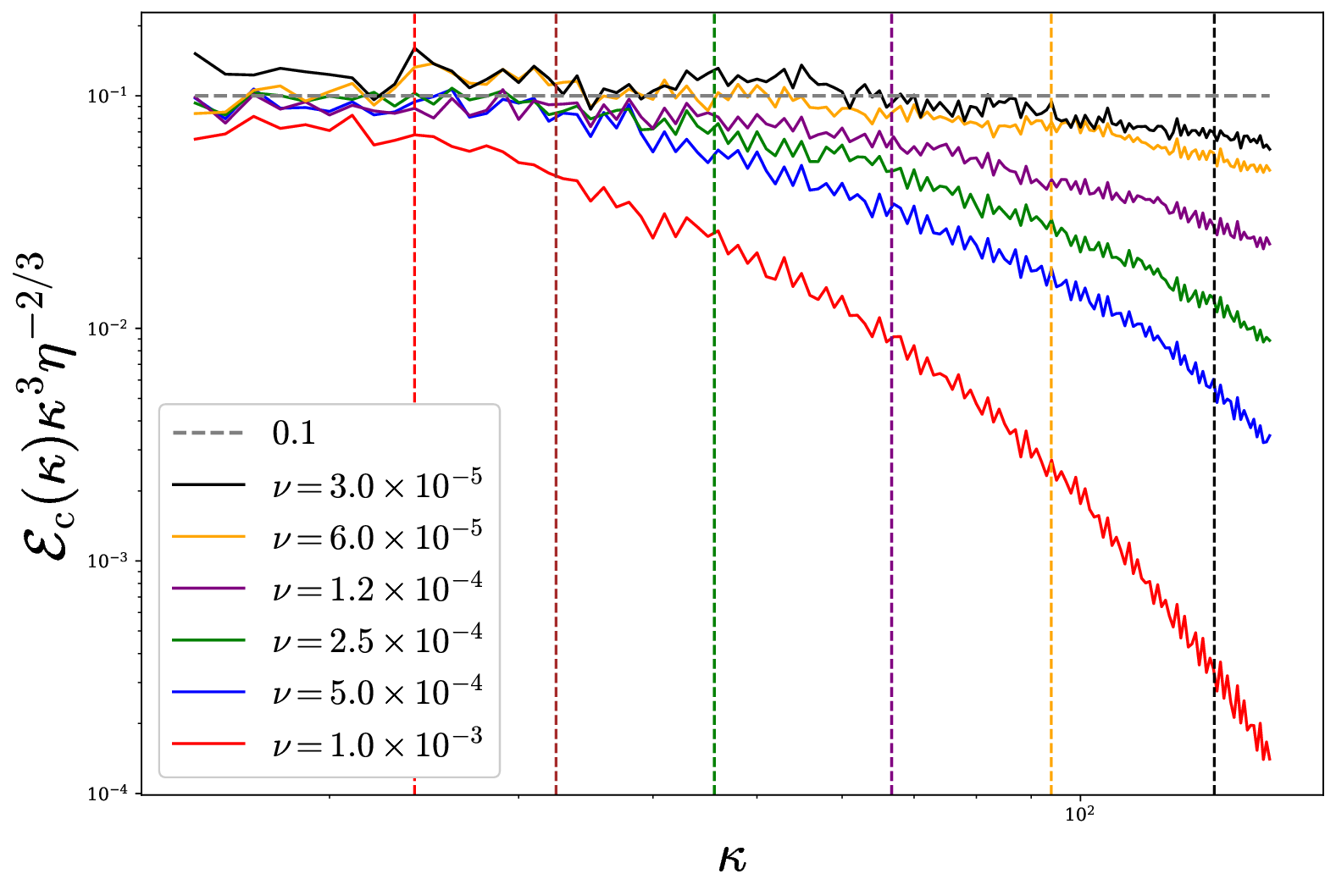}}
\caption{Compensated computed energy spectra over the range $\kappa\in[15,150]$, $N=8192$. Left: Deterministic case. Right: Stochastic case. The vertical lines indicate the values of $\ka_\eta$.}
\label{Fig:NSE_CES}
\end{figure}

To better gauge the power law, we plot the compensated spectrum in Figure~\ref{Fig:NSE_CES}. In both the deterministic and stochastic simulations the compensated spectra are approximately flat over the inertial range, confirming the expected $\kappa^{-3}$ scaling. We also observe that, as $\nu$ decreases, the inertial range becomes wider and the spectra more closely follow the $-3$ scaling.
For the deterministic case, the compensated values are close to $0.4$, indicating that $\ckr$ in \eqref{cons:ckr} is of order one. In contrast, the compensated values for the stochastic case lie well below one, with a value of approximately $0.1$.

\begin{figure}[ht]
\centerline{
\includegraphics[width=8.2cm, height=5.5cm]{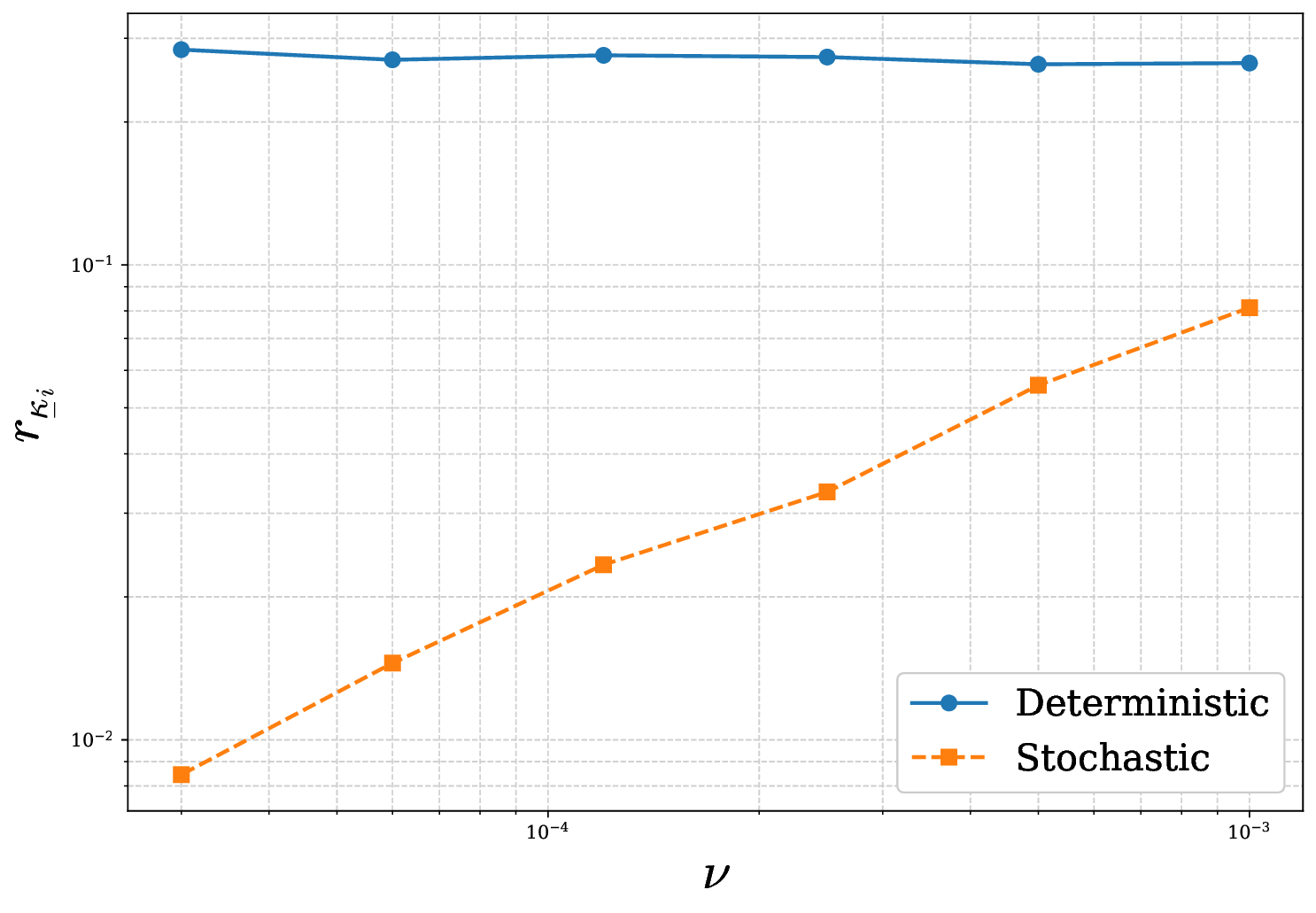}\
\includegraphics[width=8.2cm, height=5.5cm]{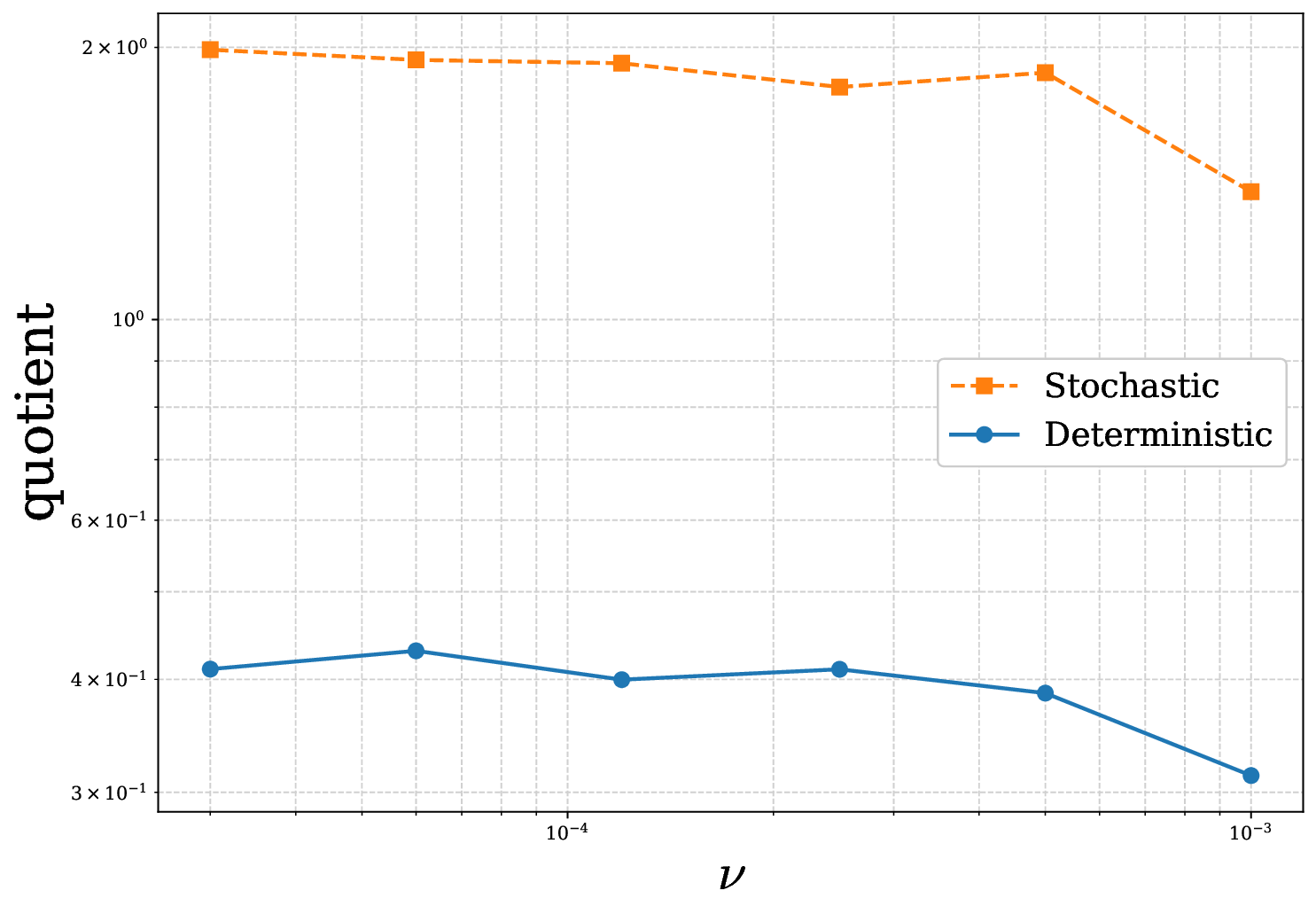}}
\caption{$N=8192$, $\underline{\kappa}_i = 15$. Left: $r_{\underline{\kappa}_i}$ versus $\nu$. Right: the quotient of the right-hand side of \eqref{wnum_rel} by the left-hand side in the deterministic case, and
$\kappa_{\sigma,\underline{\kappa}_i}^2
\ln(\kappa_\eta/\underline{\kappa}_i)/\kappa_\eta^2$
in the stochastic case.}
\label{Fig:bestfit}
\end{figure}

We also observe from Figure~\ref{Fig:NSE_ES} (right) that the stochastic spectrum takes significantly larger values in the low-wavenumber range $\kappa\in[1,\underline{\kappa}_i]$ than in the inertial range. This behavior suggests that the quotient $r_{\underline{\kappa}_i}$, defined in \eqref{def:r_QP_alt}, is relatively small. Therefore, to investigate the failure of \eqref{wnum_rel} in the stochastic case, we choose $\underline{\kappa}_i = 15$ for all values of $\nu$ in both the deterministic and stochastic cases. The resulting values are plotted in Figure~\ref{Fig:bestfit} (left). The plot shows that the quotient $r_{\underline{\kappa}_i}$ in \eqref{def:r_QP_alt} remains nearly constant in the deterministic case, while it decreases as $\nu$ decreases in the stochastic case. This indicates that the relation \eqref{wnum_rel} indeed does not hold in the stochastic case.

\setlength{\intextsep}{1pt}

In Figure~\ref{Fig:bestfit} (right), we test the predicted relations for the wavenumbers. For the deterministic case, we use the computed values of the wavenumbers $\kappa_\sigma, \kappa_\eta$ to test \eqref{wnum_rel}. For the stochastic case, the global relation \eqref{wnum_rel} is not expected to hold, since $\kappa_\sigma$ remains constant. We therefore use the high-pass wavenumber $\kappa_{\sigma,\underline{\kappa}_i}$ defined in
\eqref{highpassTaylorlike}. Taking $\bar{\kappa}_i$ comparable to $\kappa_\eta$, \eqref{eqhighpassksigmaketa} suggests that
$\kappa_{\sigma,\underline{\kappa}_i}^2
\sim \kappa_\eta^2/\ln(\kappa_\eta/\underline{\kappa}_i)$, up to constants and logarithmic corrections. Hence, the quantity
$\kappa_{\sigma,\underline{\kappa}_i}^2
\ln(\kappa_\eta/\underline{\kappa}_i)/\kappa_\eta^2$ should remain
approximately constant, as observed numerically for small $\nu$.

\subsection{Computed enstrophy flux}
\label{seccomputedenstrophyflux}

\begin{figure}[H]
\centerline{\includegraphics[width=8.2cm, height=6cm]{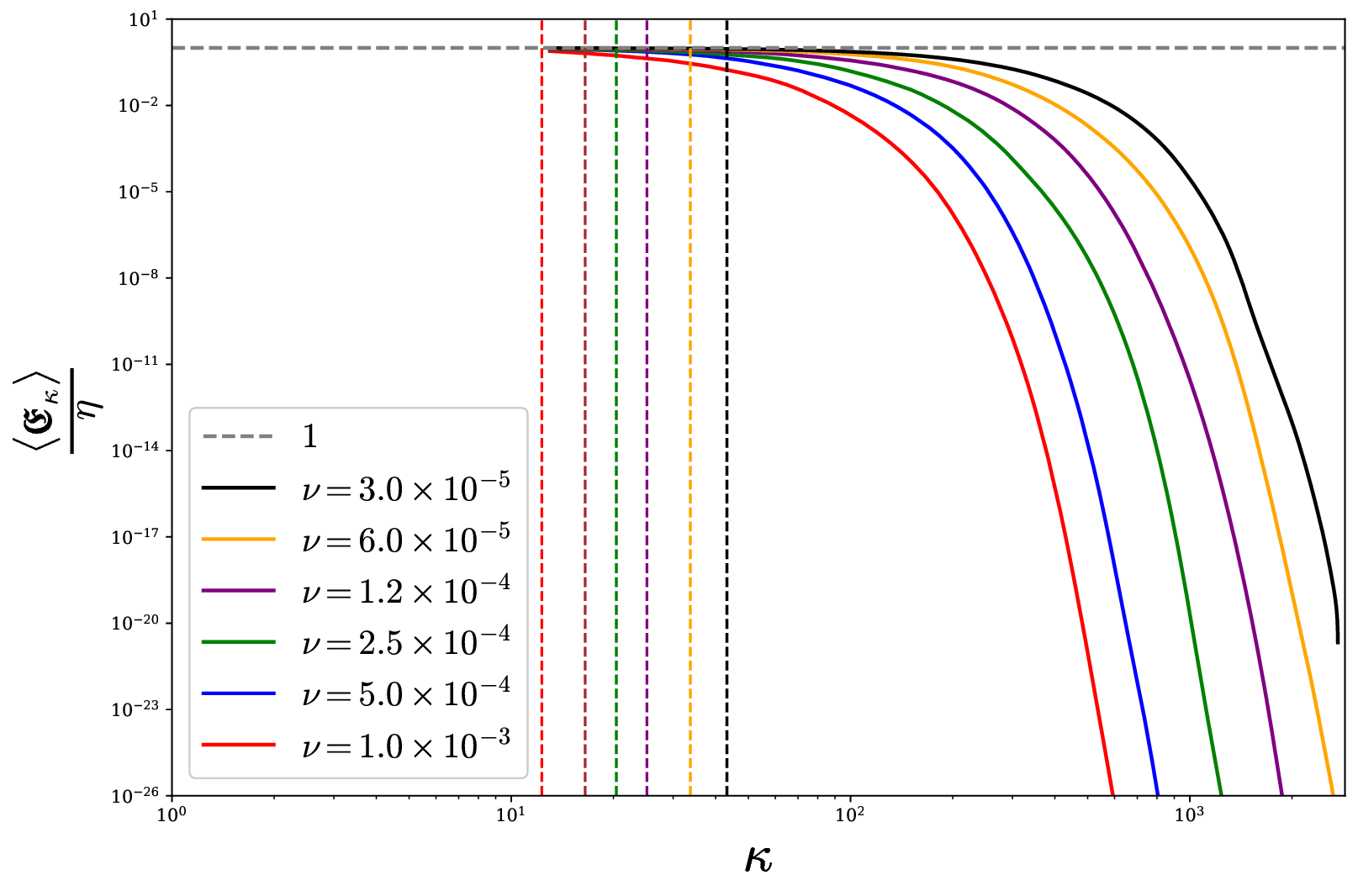}\ 
\includegraphics[width=8.2cm, height=6cm]{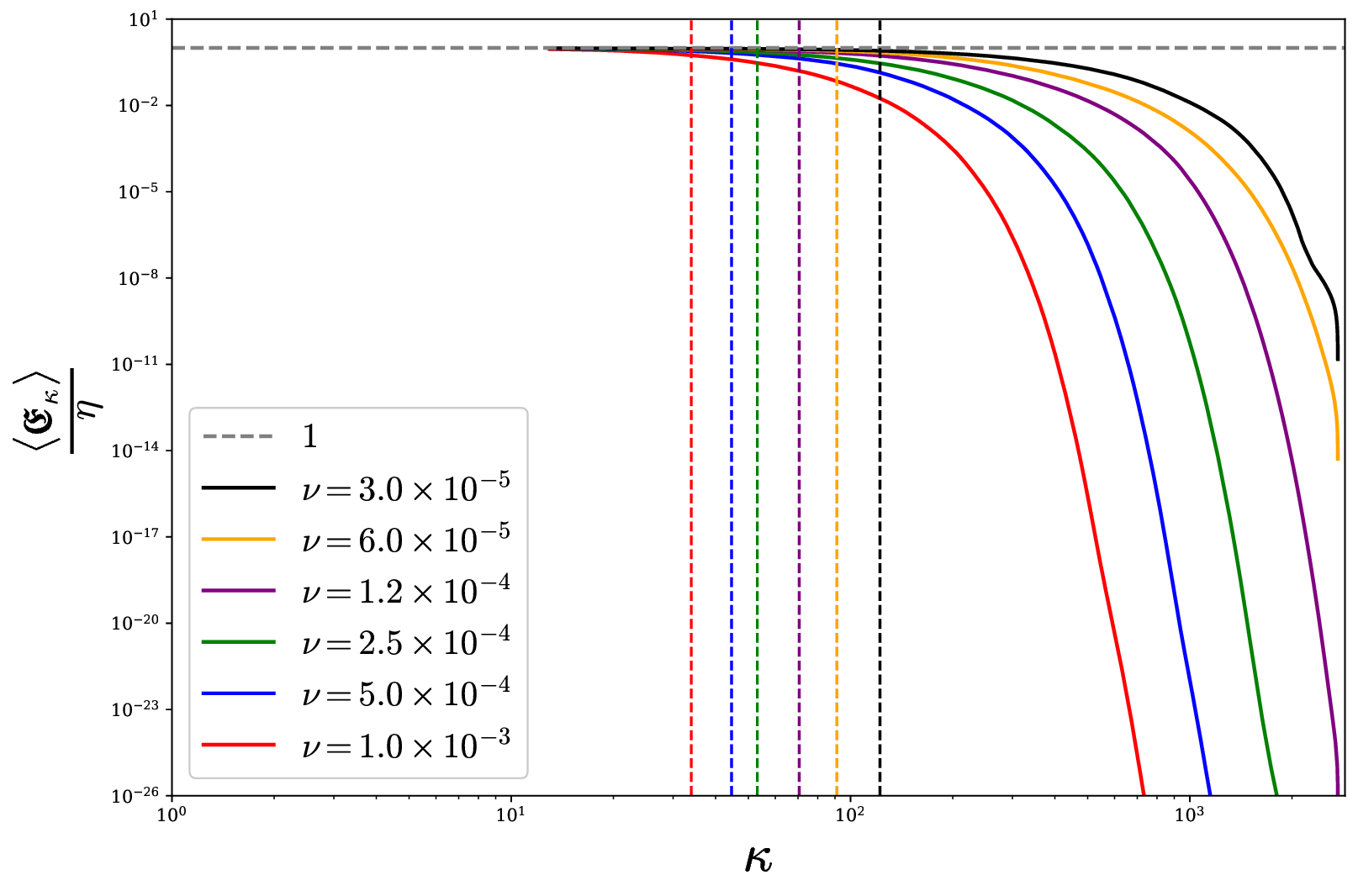}}
\caption{Compensated enstrophy flux for the NSE, $\underline{\kappa}_i = 15$, $N=8192$. Left: deterministic case, vertical lines indicate $\ka_\sigma$. Right: stochastic case, vertical lines indicate $\ka_{\sigma,\underline{\ka}_i}$.}
\label{Fig:NSE_CEF}
\end{figure}

Figure~\ref{Fig:NSE_CEF} shows the computed enstrophy flux for both the deterministic and stochastic simulations. In the deterministic case, we see that as $\nu$ is decreased, $\kappa_\sigma$ increases, forcing the compensated enstrophy flux to remain close to $1$ over ever wider ranges of wavenumbers. Similarly, for the stochastic case, a well-developed enstrophy cascade is observed as, instead, $\ka_{\sigma,\underline{\ka}_i}$ increases. 

\setlength{\intextsep}{1pt}

\subsection{Root-mean-square velocities}

\begin{figure}[H]
\centerline{\includegraphics[width=8.2cm, height=6.5cm]{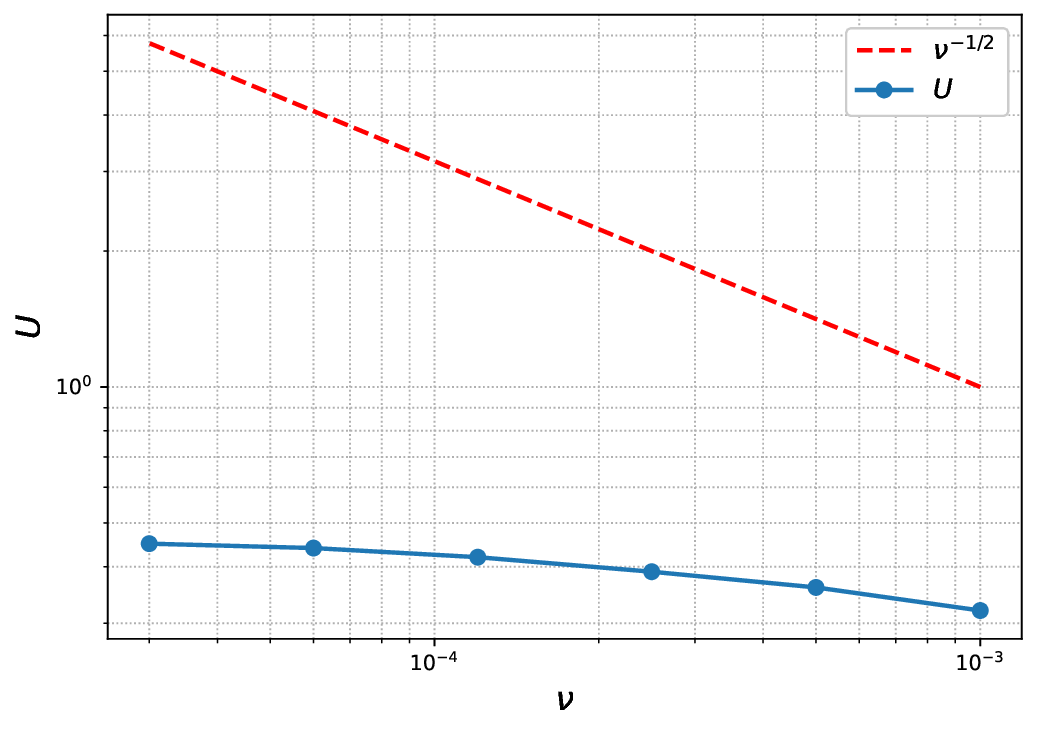}\ 
\includegraphics[width=8.2cm, height=6.5cm]{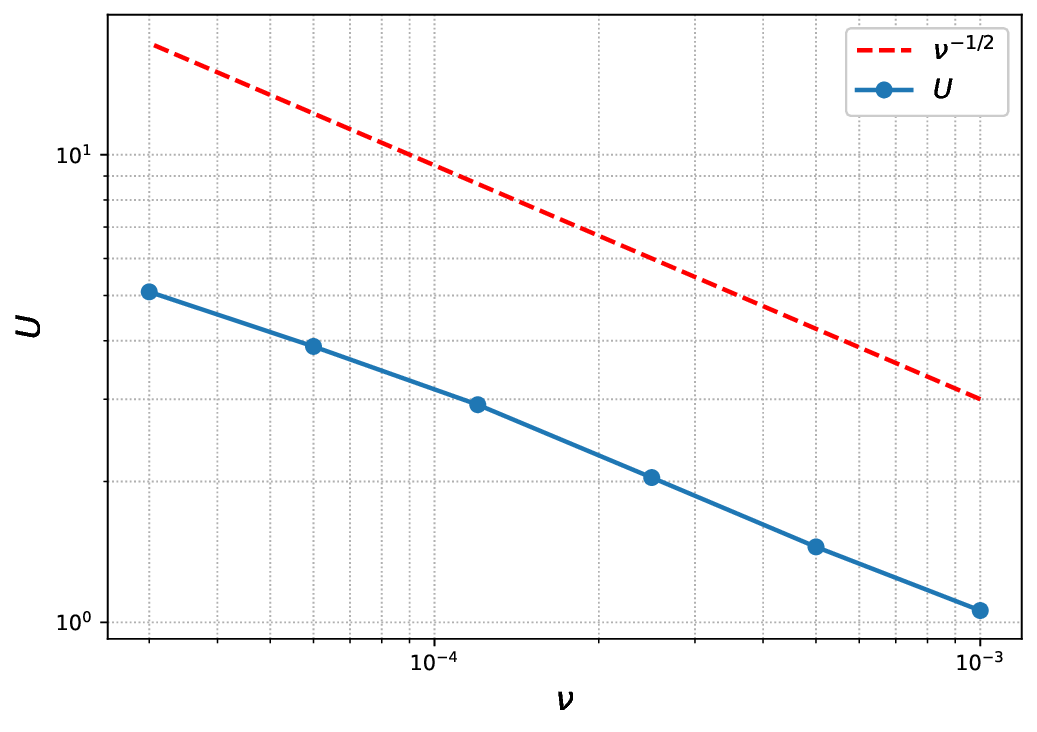}}
\caption{$U$ versus $\nu$. Left: deterministic cases. Right: stochastic cases.}
\label{Fig:velocityU}
\end{figure}

Figure~\ref{Fig:velocityU} shows the dependence of the root-mean-square velocity
$U$, defined in \eqref{rel:etau_NSE}, on the viscosity $\nu$, for both
the deterministic and purely stochastic simulations. In the
stochastic case, shown in the right panel, $U$ increases as $\nu$
decreases and closely follows the scaling $U \propto \nu^{-1/2}$ as in \eqref{rel:U_bounds}. In the deterministic case, shown
in the left panel, $U$ also increases as $\nu$ decreases, but at a
significantly slower rate than $\nu^{-1/2}$.

\setlength{\intextsep}{1pt}

\subsection{Wavenumber relations} \label{num_wave_rel}

In this subsection, we verify the relations in \eqref{keta4_a}, \eqref{keta4_b}, and \eqref{kappa_pure_sto}. The numerical setting is the same as in the
previous simulations: we fix $\phi$ and $\zeta$, while varying
$\nu$.

\setlength{\intextsep}{1pt}
\begin{figure}[H]
\centerline{\includegraphics[width=8.2cm, height=6.5cm]{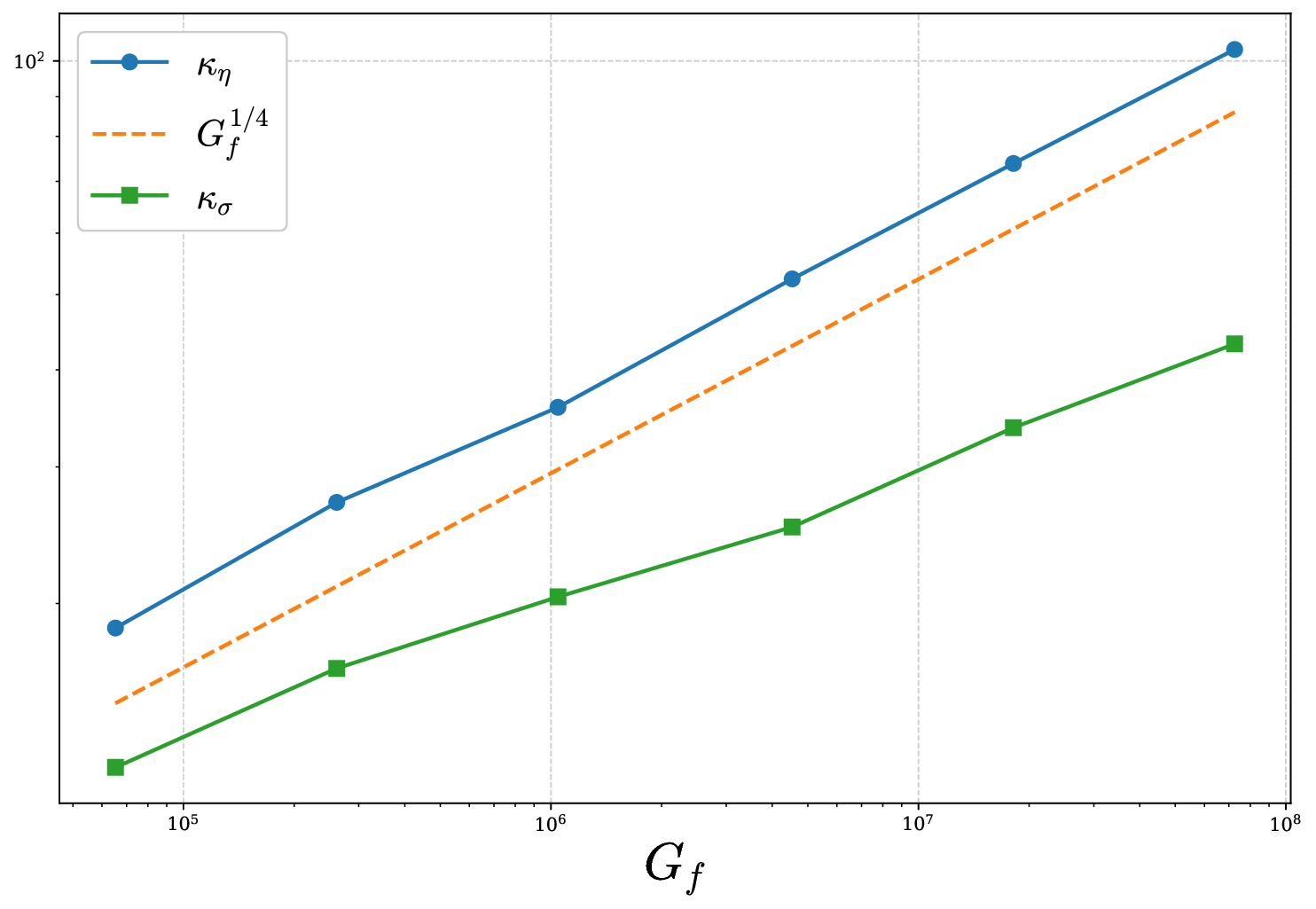}\ 
\includegraphics[width=8.2cm, height=6.5cm]{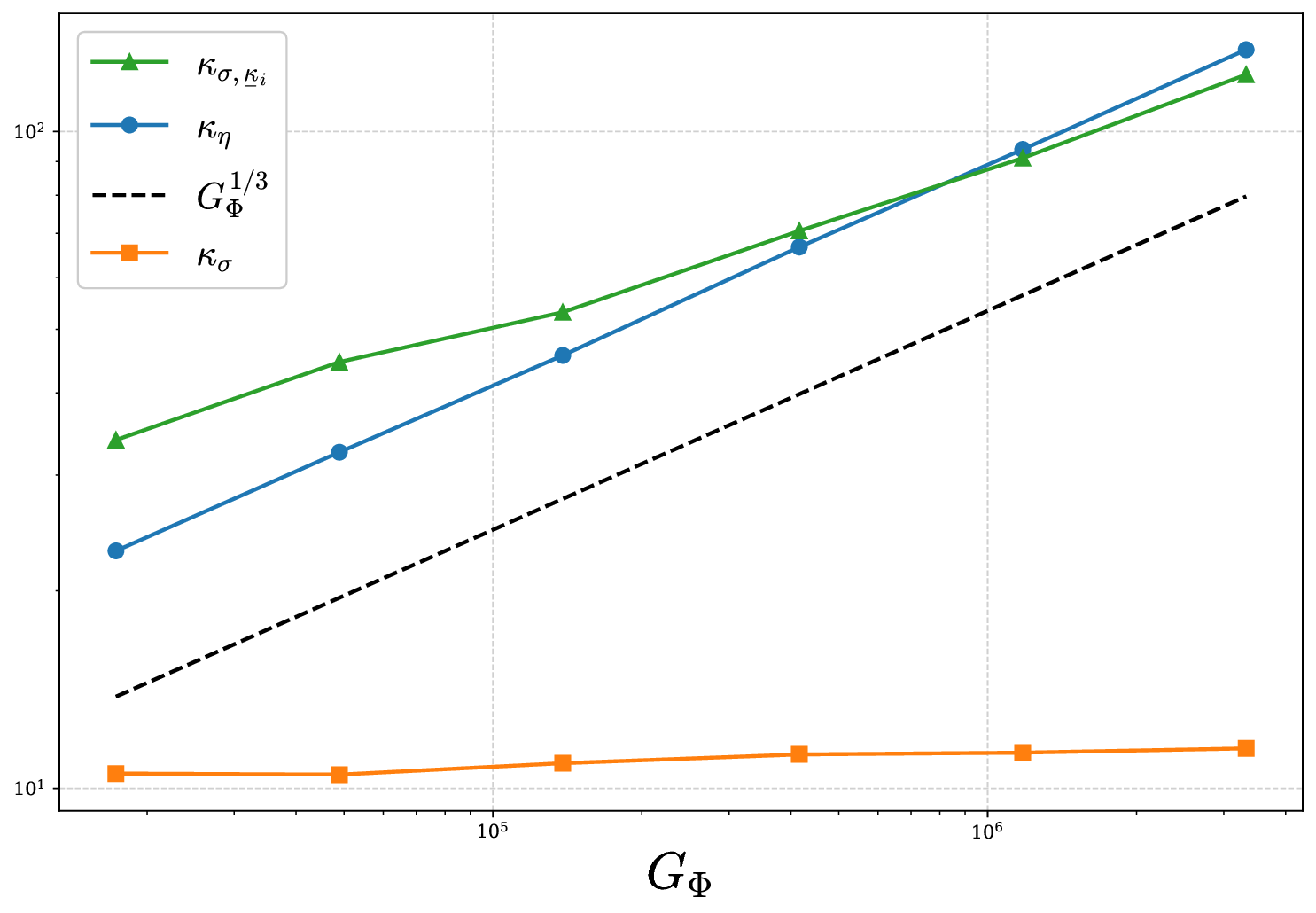}}
\caption{Left: deterministic case. Right: stochastic case.}
\label{Fig:wavekappa}
\end{figure}

From Figure~\ref{Fig:wavekappa} (left), we observe that both wavenumbers
increase at the rate $\Gd^{1/4}$, as expected. In Figure~\ref{Fig:wavekappa} (right), $\kappa_\eta$ increases at the rate
$\Gs^{1/3}$, while $\kappa_\sigma$ is nearly constant as it converges to the value in \eqref{kappa_pure_sto}. The high-pass wavenumber $\kappa_{\sigma,\underline{\kappa}_i}$ also increases, although at a rate slightly slower than $\Gs^{1/3}$, consistent with \eqref{eqhighpassksigmaketa}.

\subsection{Numerical evidence for the effectiveness of $\Gamma$}
\label{Num:2}

In this subsection, we study the role of the relative mean enstrophy injection rate $\Gamma$ in connecting the stochastic and deterministic Grashof numbers under different forcing configurations. Throughout this subsection, the viscosity is fixed at $\nu=5.0\times10^{-5}$, while the factors $\phi$ and $\zeta$ in the deterministic and stochastic forcing are varied. For each value of $\phi$, we run a purely deterministic simulation and calculate the corresponding values of $\kappa_\eta$, $\Gd$, and $\Gamma$. We then determine the forcing factor $\zeta$ for which the purely stochastic system produces a comparable value of $\kappa_\eta$.

\begin{figure}[ht]
\centerline{
\includegraphics[width=8.2cm, height=6.5cm]{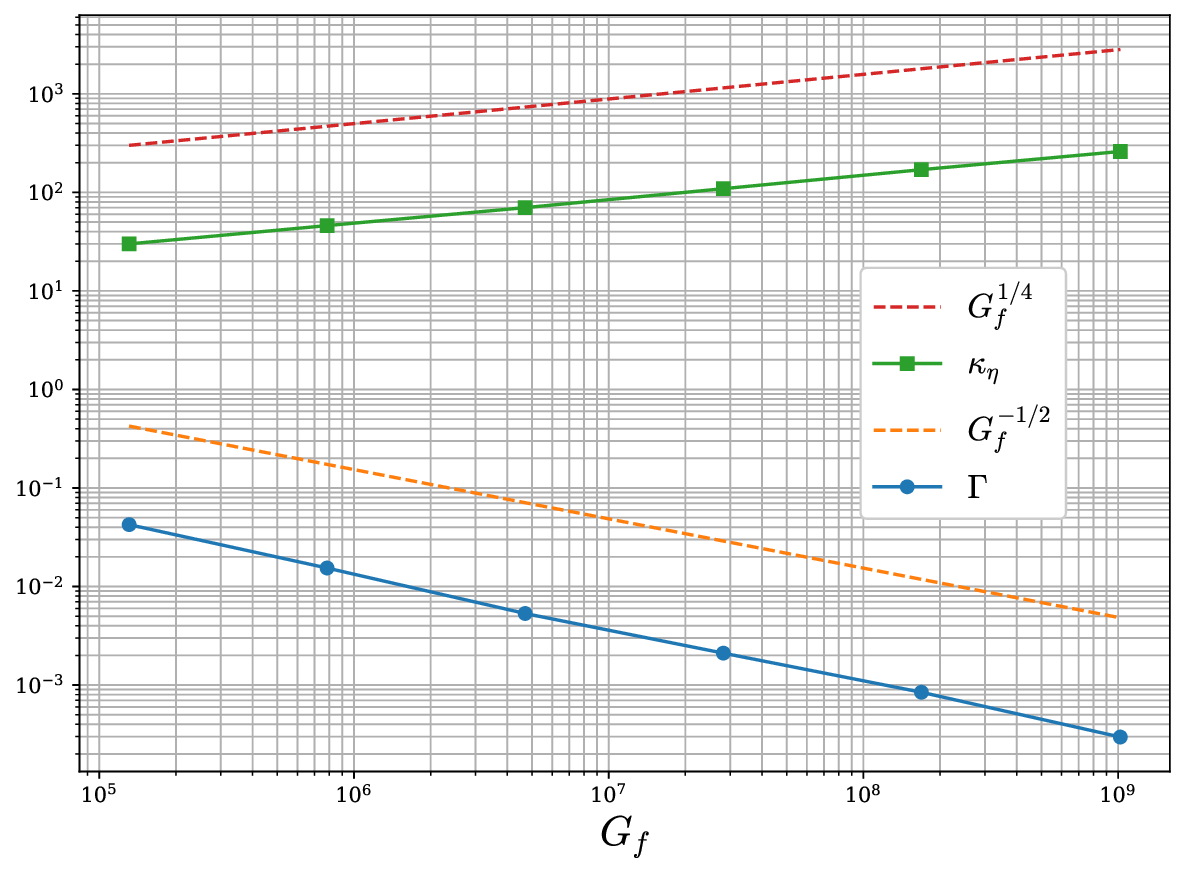}\
\includegraphics[width=8.2cm, height=6.5cm]{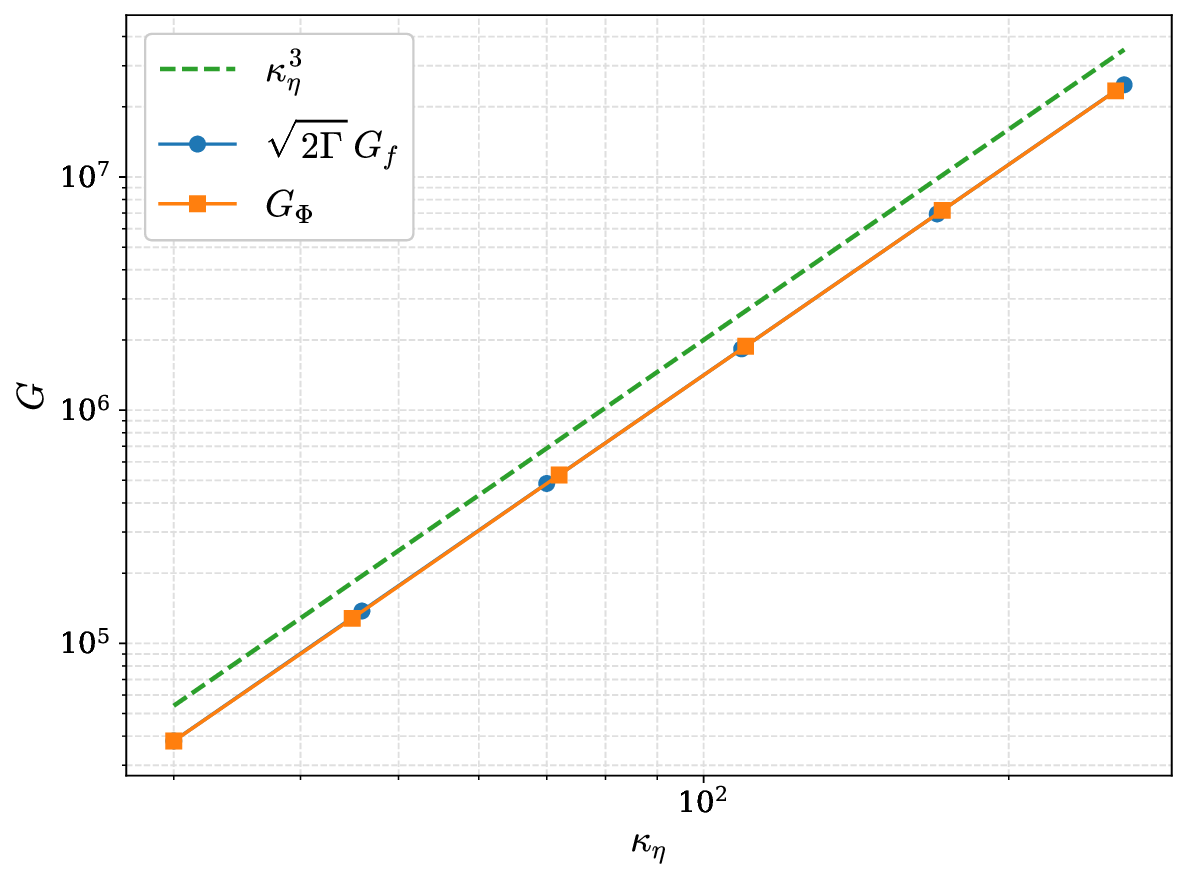}}
\caption{
Left: Numerical values of $\Gamma$ and $\kappa_\eta$ as functions of $\Gd$.
Right: Comparison of the Grashof numbers $\sqrt{2\Gamma}\Gd$ and $\Gs$ as functions of $\kappa_\eta$.
}
\label{Fig:kappaeta}
\end{figure}

From Figure~\ref{Fig:kappaeta} (left), we observe that $\kappa_\eta$ increases approximately at the rate $\Gd^{1/4}$, in agreement with Theorem~\ref{thm:keta4}, while $\Gamma$ decreases approximately as $\Gd^{-1/2}$.  A log--log least-squares fit gives a slope of $-0.55$, close to the predicted value $-1/2$ in \eqref{Gammapower}. When the slope is fixed at $-1/2$, the best-fit prefactor is approximately $11.89$, resulting in $\Gamma\approx 11.89\,\Gd^{-1/2}$. 
For purely deterministic and purely stochastic flows whose dissipation wavenumbers $\kappa_\eta$ have the same value,
\eqref{gamma_det_rel} and \eqref{kappa_pure_sto} give
\begin{equation}
\label{eq:matched_dissipation_grashof}
    \sqrt{2\Gamma}\,\Gd=\Gs.
\end{equation}
Figure~\ref{Fig:kappaeta} (right) shows that $\sqrt{2\Gamma}\Gd$ and $\Gs$ are comparable for similar values of $\kappa_\eta$, consistent with \eqref{eq:matched_dissipation_grashof}, supporting the use of $\Gamma$ to compare the deterministic and stochastic Grashof numbers. 

\begin{figure}[ht]
\centerline{
\includegraphics[width=8.2cm, height=6.5cm]{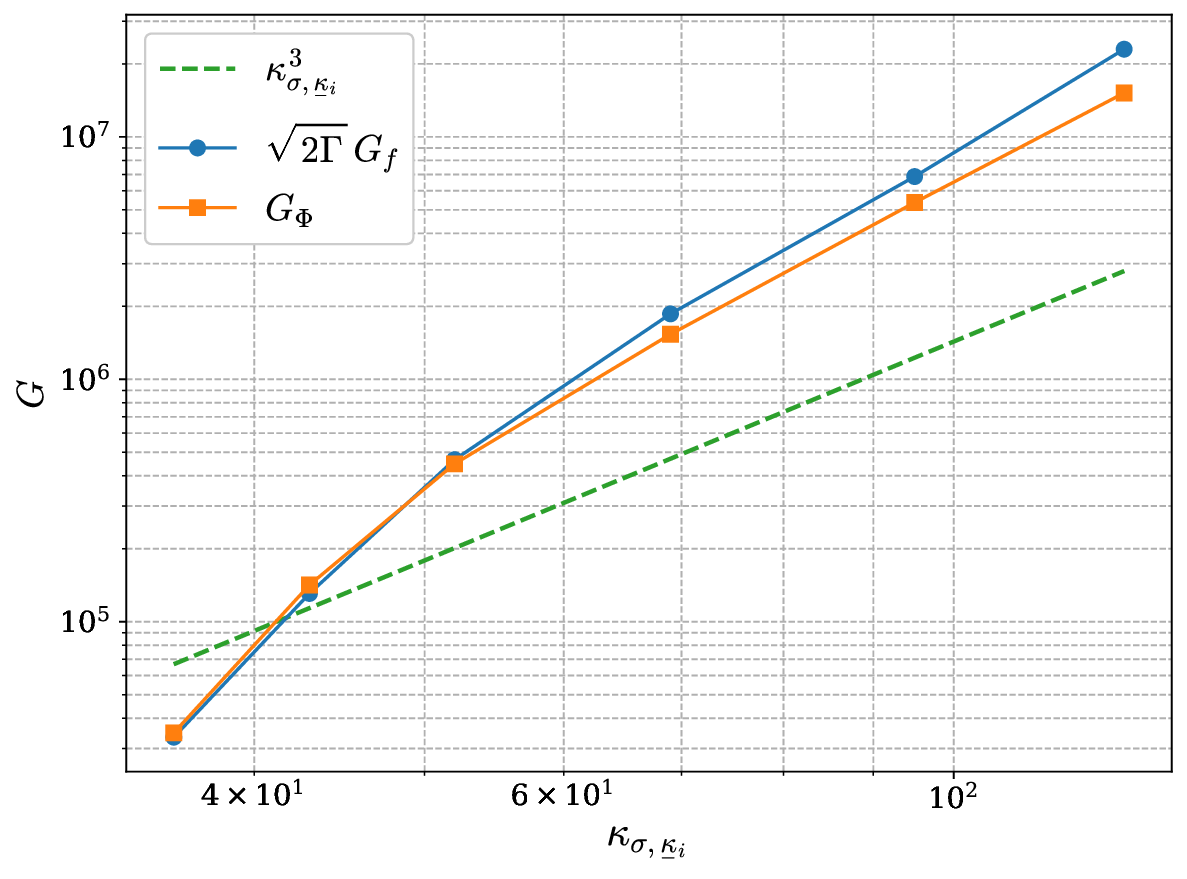}\
\includegraphics[width=8.2cm, height=6.5cm]{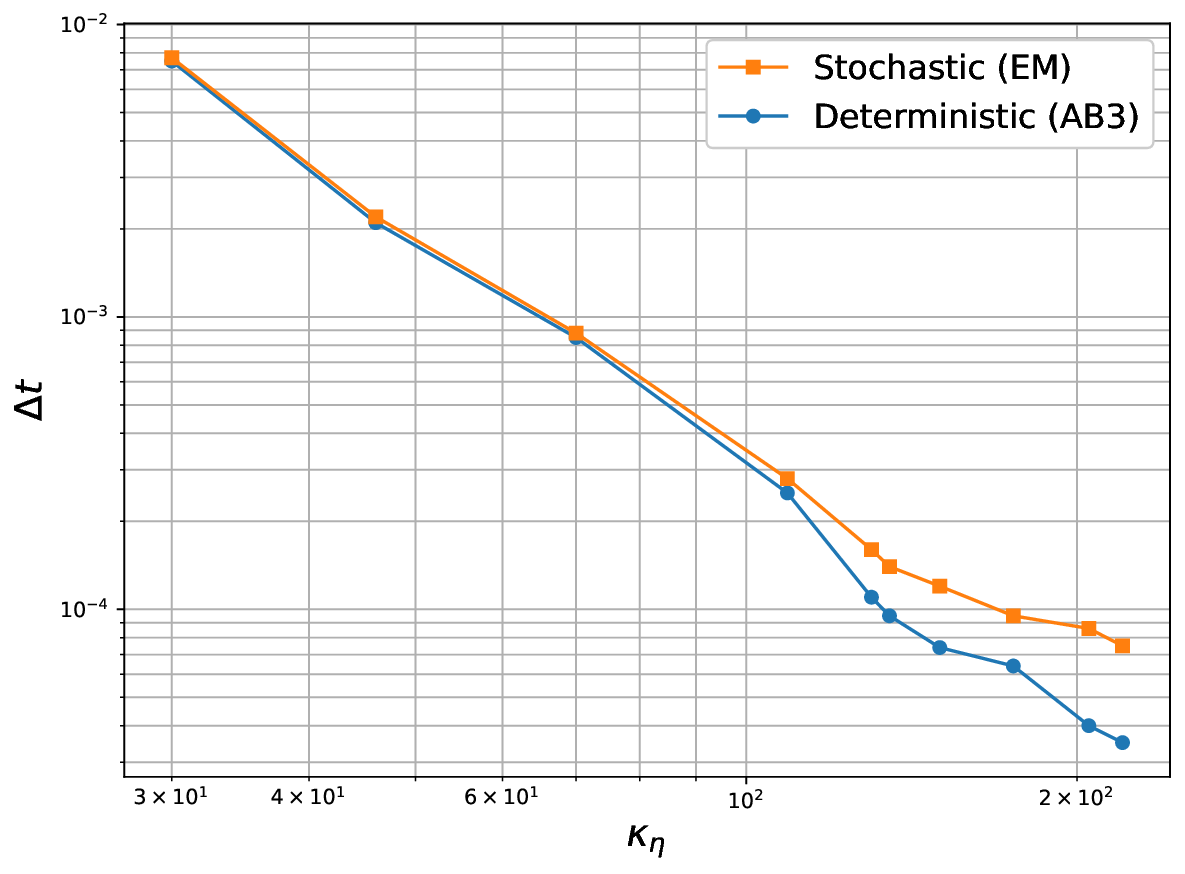}
}
\caption{Left: Comparison of the Grashof numbers $\sqrt{2\Gamma}\Gd$ and $\Gs$ as functions of $\kappa_{\sigma,\underline{\kappa}_i}$, $\underline{\kappa}_i=15$. Right: Time-step size $\Delta t$ as a function of $\kappa_\eta$ for the deterministic and stochastic simulations.
}
\label{Fig:kappaetasigma}
\end{figure}

In the same setting, we also compare $\sqrt{2\Gamma}\Gd$ and $\Gs$ as functions of $\kappa_{\sigma,\underline{\kappa}_i}$, choosing $\underline{\kappa}_i=15$ for all cases. Figure~\ref{Fig:kappaetasigma} (left) shows that these quantities are also comparable for similar high-pass wavenumbers. The observed scaling is approximately consistent with a $\kappa_{\sigma,\underline{\kappa}_i}^{3}$ power law in the large Grashof number regime, up to the logarithmic corrections in \eqref{wnum_rel} and \eqref{eqhighpassksigmaketa}.

Finally, Figure~\ref{Fig:kappaetasigma} (right) compares the time steps $\Delta t$ for the deterministic AB3 and stochastic EM simulations at comparable $\kappa_\eta$. For each case, we report the largest time step tested that
allowed the simulation to reach $t=1000$ without numerical blow-up. The deterministic simulations require smaller stable time steps, and this difference becomes more pronounced as $\kappa_\eta$ increases. However, the stochastic simulations also exhibit substantially longer transient regimes before reaching a statistically stationary state, as illustrated in Figure~\ref{Fig:Time_series_plot}. Therefore, the larger admissible time steps do not necessarily reduce the total computational cost, which also depends on the longer integration time required.

\subsection{Mixed-forcing case} \label{mixed_force_simulations}
We provide numerical evidence supporting the effective Grashof number 
$G_{\mathrm{eff}}$ defined in \eqref{G_eff}. In the previous sections, we observed that, for the choices $\phi=1 \times 10^{-2}$ in the purely deterministic case and $\zeta=1.2 \times 10^{-3}$ in the purely stochastic case, the two forcings produce comparable values of $\kappa_\eta$ for the same value of $\nu$. We therefore perform mixed-forcing simulations in which $G_{\mathrm{eff}}$ is varied either by changing only the viscosity $\nu$ or by changing the forcing amplitudes $(\phi,\zeta)$. We use the same set of viscosities as in the previous subsections,
\begin{equation} \label{G_effnv}
    \nu \in 
    \left\{
    10^{-3},\
    5\times 10^{-4},\
    2.5\times 10^{-4},\
    1.2\times 10^{-4},\
    6\times 10^{-5},\
    3\times 10^{-5}
    \right\},
\end{equation}
and take
\begin{equation} \label{G_effphisigma}
    (\phi,\zeta)
    \in
    \left\{
    (0.01,0.0012),\
    (0.02,0.0020),\
    (0.04,0.0034),\
    (0.08,0.0057)
    \right\}.
\end{equation}

These choices are motivated by \eqref{keta_lowerbound}. When $\phi$ doubles, multiplying $\zeta$ by $2^{3/4}$ keeps the quotient $\Gs/G_{\mathrm{eff}}$ fixed. To examine the scaling in \eqref{mixed_force_kappa_relation} as the quotient $\Gs/G_{\mathrm{eff}}$ varies, we consider an additional set of mixed-forcing simulations. We fix $\phi=0.01$ and choose
\begin{equation}
    \label{G_effnv_variable_ratio}
    \nu \in
    \left\{
    2.5\times10^{-4},\,
    1.2\times10^{-4},\,
    6\times10^{-5}
    \right\},
\end{equation}
and take
\begin{equation}
    \label{G_effzeta_variable_ratio}
    \zeta \in
    \left\{
    1.2\times10^{-4},\,
    3.0\times10^{-4},\,
    6.0\times10^{-4},\,
    9.0\times10^{-4},\,
    1.2\times10^{-3},\,
    2.4\times10^{-3},\,
    4.8\times10^{-3},\,
    7.2\times10^{-3}
    \right\}.
\end{equation}
For each case, we average the enstrophy dissipation rate $\eta$ over three realizations before computing $\kappa_\eta$.

\setlength{\intextsep}{1pt}
\begin{figure}[H]
\centerline{
\includegraphics[width=8.2cm, height=6.5cm]{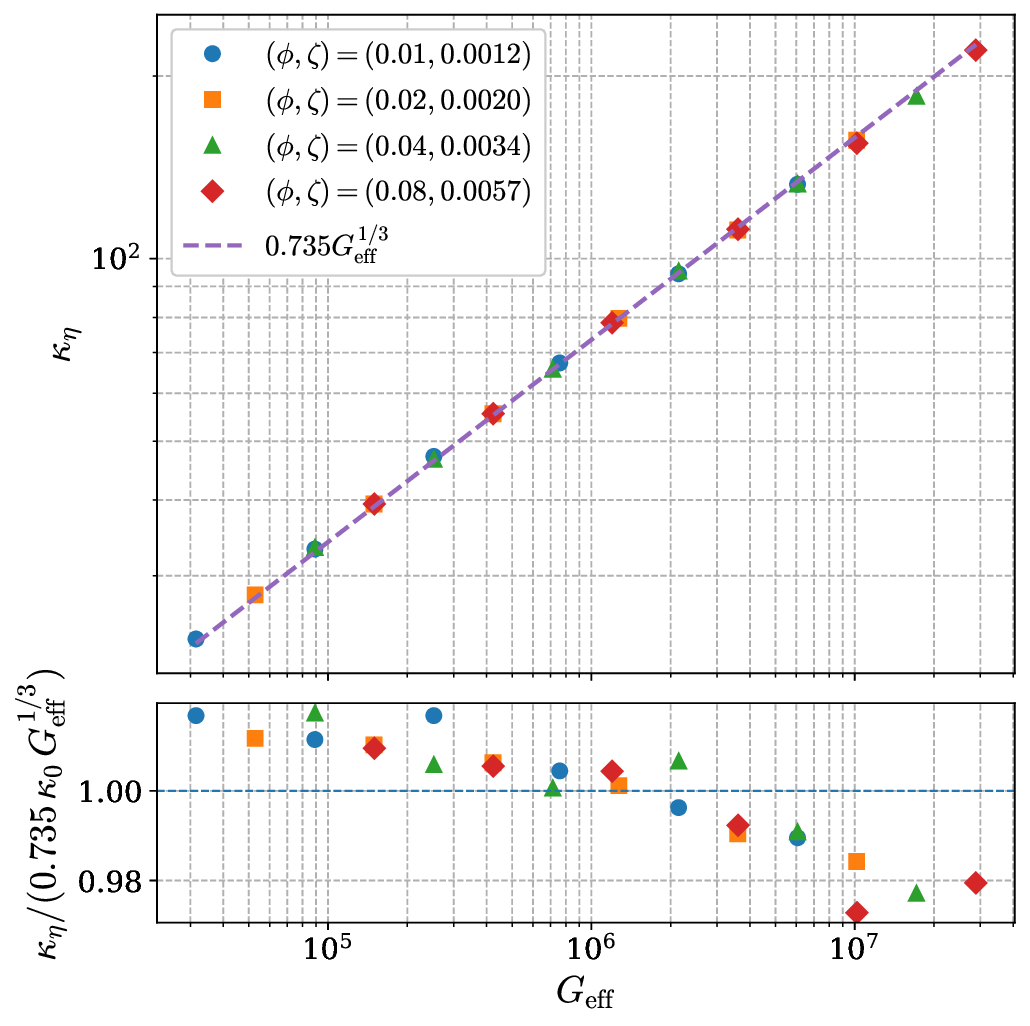}\ 
\includegraphics[width=8.2cm, height=6.5cm]{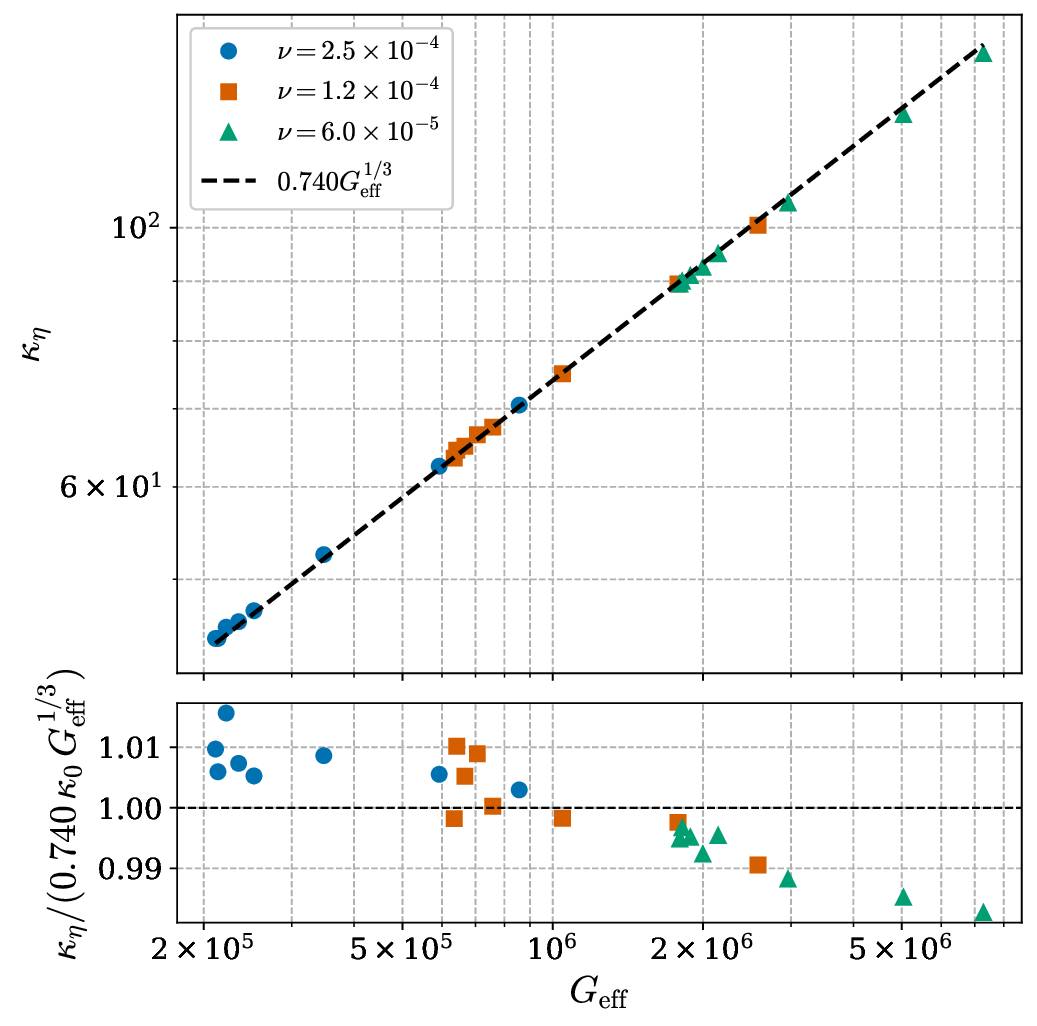}
}
\caption{
$\kappa_\eta/\kappa_0$ versus $G_{\mathrm{eff}}$ for mixed forcing, with the compensated values in the lower panels.
Left: fixed $(\phi,\zeta)$ specified in \eqref{G_effphisigma}, varying $\nu$ over the values in \eqref{G_effnv}.
Right: fixed $\phi=0.01$ and parameters given in \eqref{G_effnv_variable_ratio}--\eqref{G_effzeta_variable_ratio}.
}
\label{Fig:Geff}
\end{figure}

Figure~\ref{Fig:Geff} shows that both sets of mixed-forcing simulations agree well with the scaling $\kappa_\eta/\kappa_0 \sim G_{\mathrm{eff}}^{1/3}$, up to logarithmic corrections, as predicted by \eqref{mixed_force_kappa_relation}. Since the data points overlap substantially in the main plots, we include compensated plots in the lower panels. The compensated ratios remain close to $1$ and show a slight overall decrease as $G_{\mathrm{eff}}$ increases, consistent with the logarithmic corrections in the lower bounds \eqref{keta_lowerbound} and \eqref{eq:mixed_lower_with_r}. These results suggest that $G_{\mathrm{eff}}$ successfully captures the combined effect of the deterministic and stochastic forcing for both fixed and varying $\Gs/G_{\mathrm{eff}}$.

\setlength{\intextsep}{5pt}
\begin{figure}[H]
\centerline{
\includegraphics[width=8.2cm, height=6.5cm]{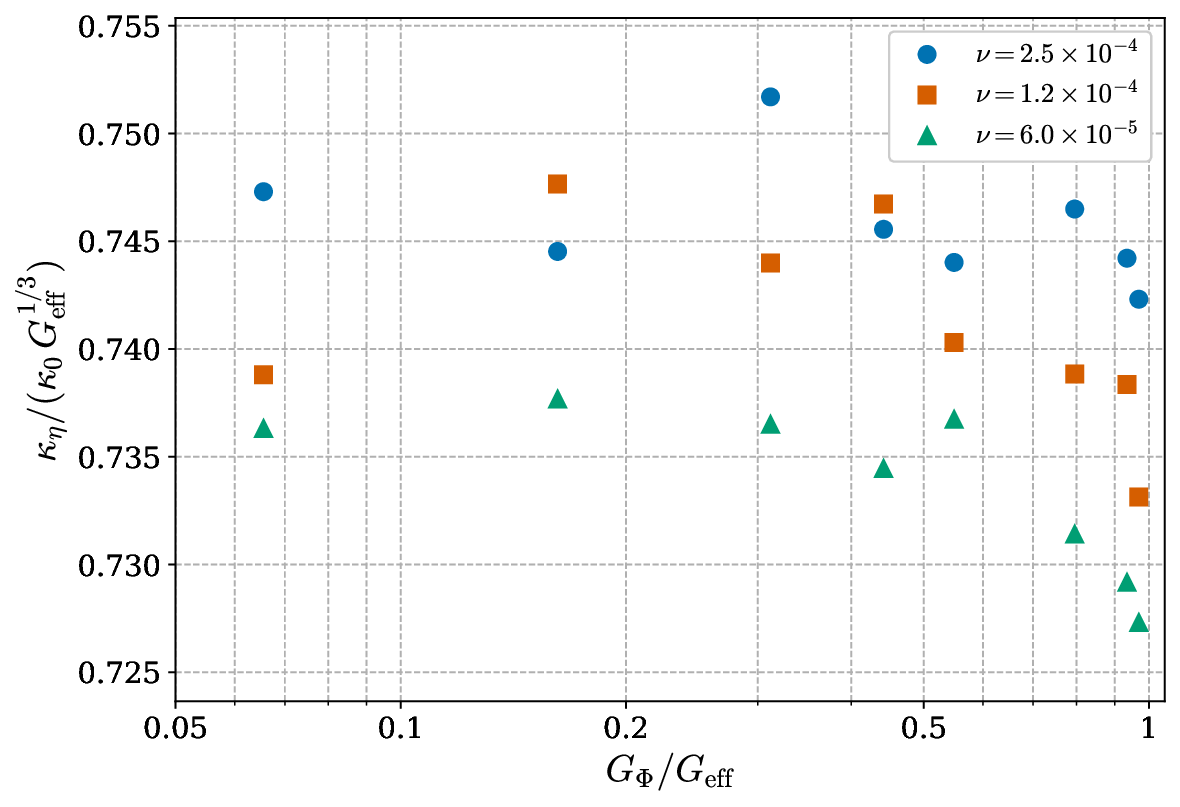}\ 
\includegraphics[width=8.2cm, height=6.5cm]{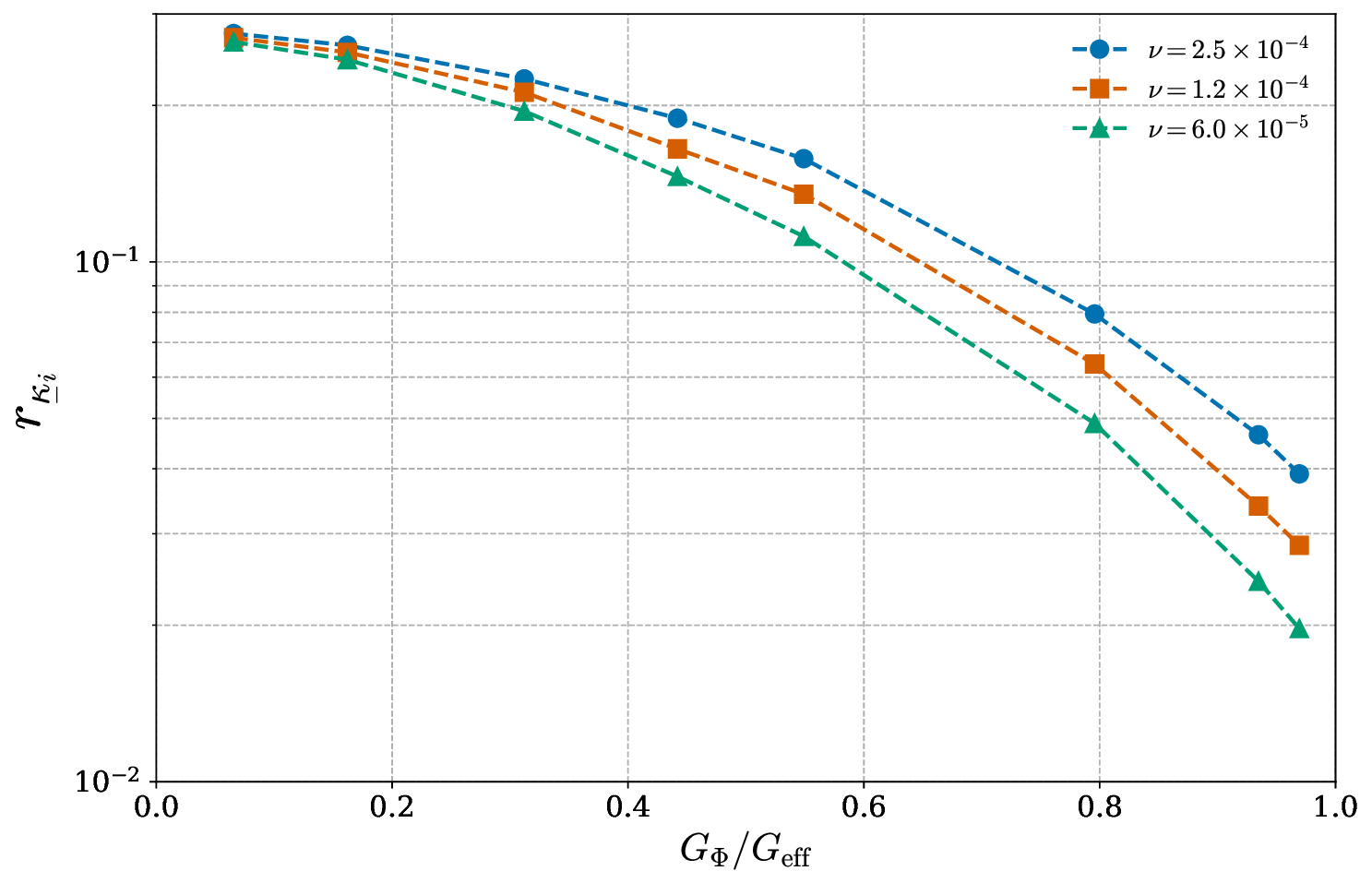}
}
\caption{
Mixed forcing with $\phi=0.01$ and parameters given in
\eqref{G_effnv_variable_ratio}--\eqref{G_effzeta_variable_ratio}. Left: $\kappa_\eta/(\kappa_0 G_{\mathrm{eff}}^{1/3})$ versus $\Gs/G_{\mathrm{eff}}$. Right: $r_{\underline{\kappa}_i}$ from \eqref{def:r_QP_alt} versus $\Gs/G_{\mathrm{eff}}$, with $\underline{\kappa}_i = 15$.
}
\label{Fig:Geff_new24}
\end{figure}

Figure~\ref{Fig:Geff_new24} (left) shows that $\kappa_\eta/(\kappa_0 G_{\mathrm{eff}}^{1/3})$ remains nearly constant as $\Gs/G_{\mathrm{eff}}$ varies. Choosing $\underline{\kappa}_i=15$ for all cases, we observe in Figure~\ref{Fig:Geff_new24} (right) that $r_{\underline{\kappa}_i}$ increases and its values for the three viscosities become closer as $\Gs/G_{\mathrm{eff}}$ decreases. This behavior supports the assumption that the mixed flow retains the deterministic turbulent property $r_{\underline{\kappa}_i} \gtrsim 1$ as $\Gs/G_{\mathrm{eff}}\to0$. Under this assumption, \eqref{mixed_force_kappa_relation} follows in this regime.

\setlength{\intextsep}{5pt}
\begin{figure}[H]
\centerline{\includegraphics[width=8.2cm, height=6.5cm]{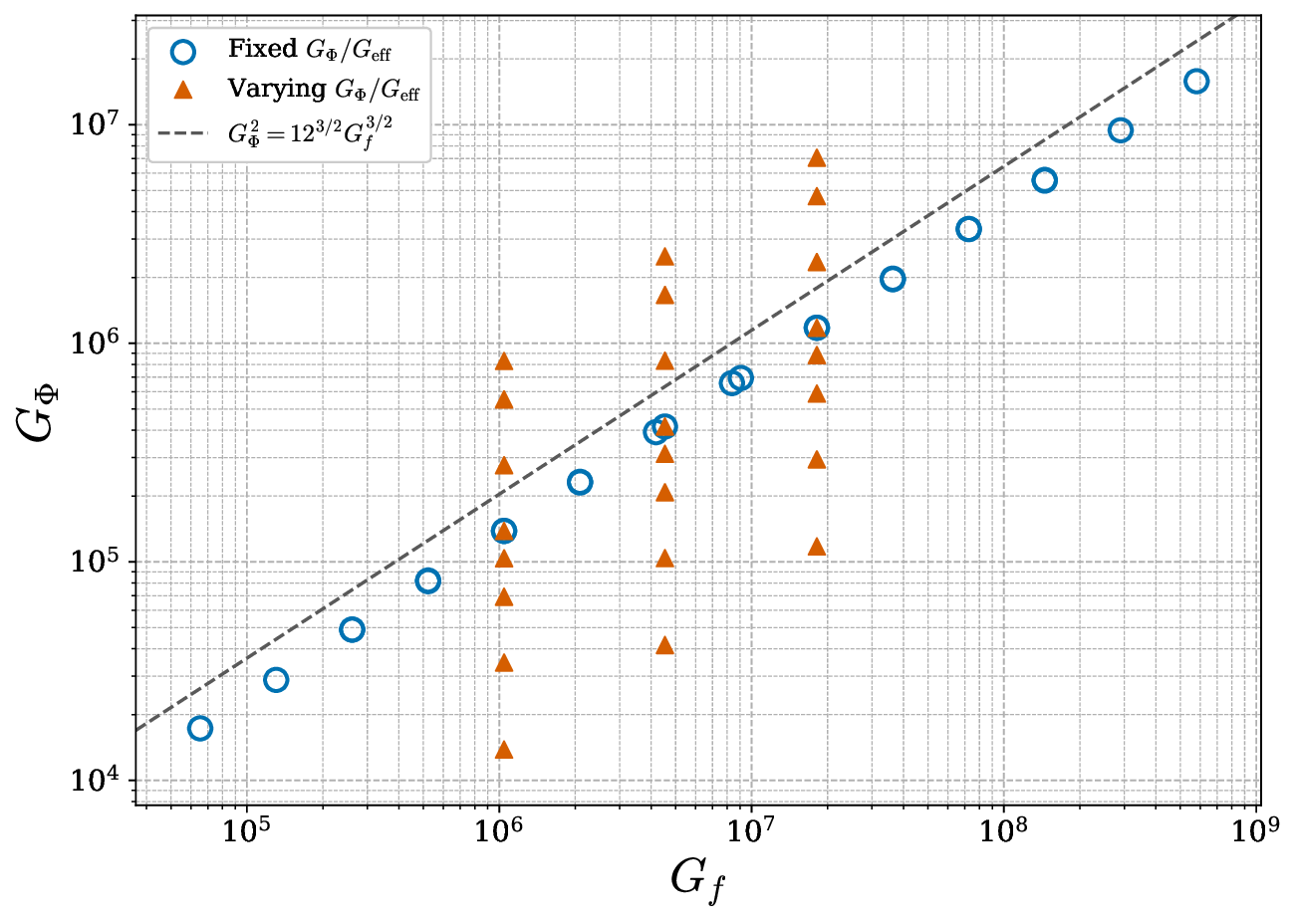}\ 
\includegraphics[width=8.2cm, height=6.5cm]{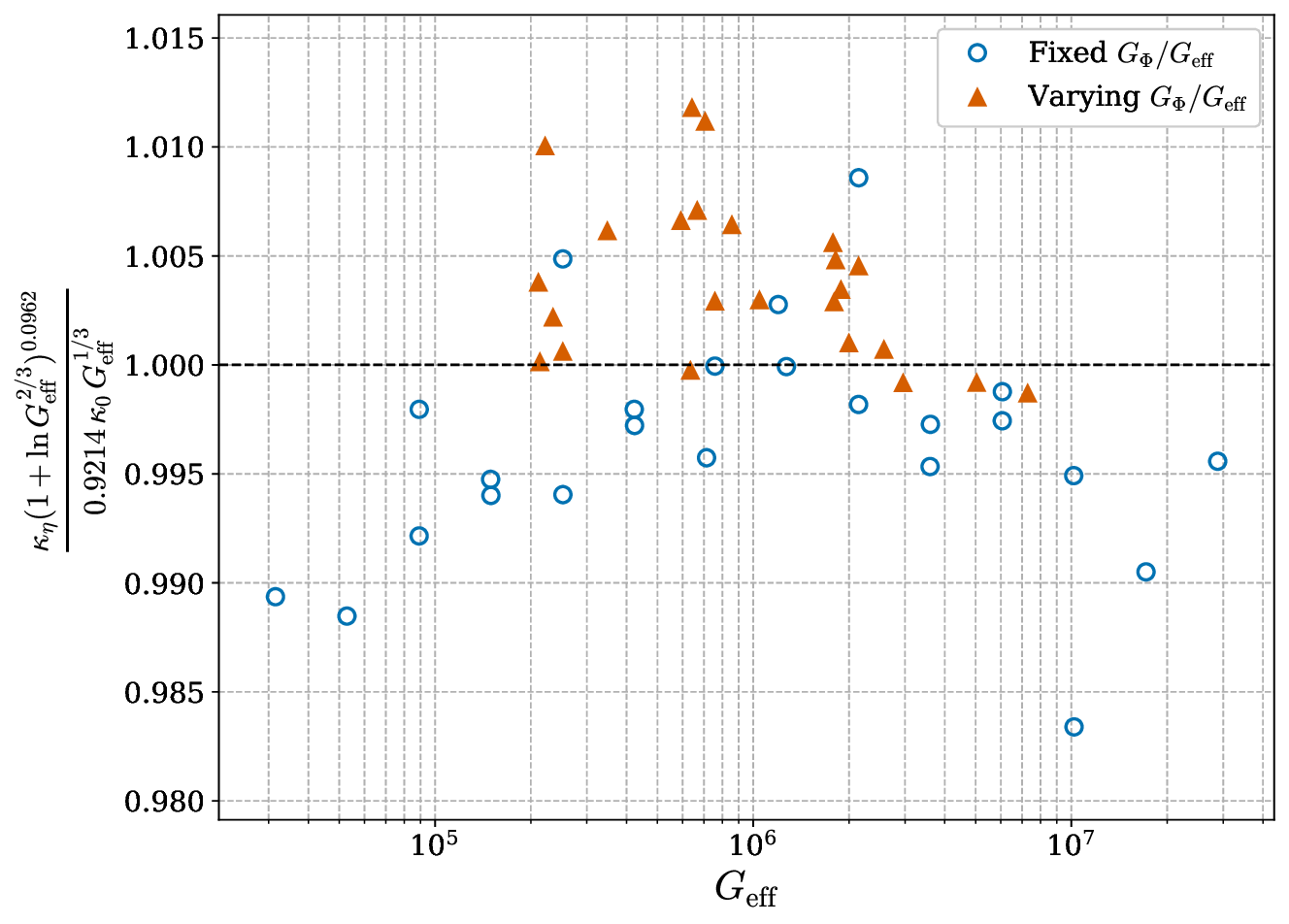}}
\caption{
Mixed-forcing simulations with parameters given in \eqref{G_effnv}--\eqref{G_effphisigma} and \eqref{G_effnv_variable_ratio}--\eqref{G_effzeta_variable_ratio}. Left: $G_\Phi$ versus $G_f$, with the dashed line indicating equal contributions to $G_{\mathrm{eff}}$. Right: $\kappa_\eta(1+\ln G_{\mathrm{eff}}^{2/3})^p/(C \kappa_0 G_{\mathrm{eff}}^{1/3})$ versus $G_{\mathrm{eff}}$, with fitted $p=0.0962$ and $C=0.9214$.
}
\label{Fig:Geff_total48}
\end{figure}

Figure~\ref{Fig:Geff_total48} (left) shows the distribution of all simulations in the $(G_f,G_\Phi)$ plane. The cases in \eqref{G_effnv}--\eqref{G_effphisigma} follow a trend parallel to the line where the two contributions to $G_{\mathrm{eff}}^2$ are equal, whereas the cases in \eqref{G_effnv_variable_ratio}--\eqref{G_effzeta_variable_ratio} extend to both sides of this line. To investigate the slight decay in the previous compensated plots in Figure~\ref{Fig:Geff}, we fit the logarithmic exponent $p$ and prefactor $C$ in 
\[
    \frac{\kappa_\eta}{\kappa_0} \approx \frac{C G_{\mathrm{eff}}^{1/3}}{\left(1+\ln G_{\mathrm{eff}}^{2/3}\right)^p}
\]
to all $48$ cases by a linear least-squares fit after taking logarithms. Figure~\ref{Fig:Geff_total48} (right) shows the resulting compensation with $p=0.0962$ and $C=0.9214$, corresponding to a logarithmic correction lying between those in the upper bound \eqref{eq:mixed_Geff_upper} and the lower bounds \eqref{keta_lowerbound} and \eqref{eq:mixed_lower_with_r}.

\section{Lyapunov and fractal dimensions}

For the NSE with deterministic forcing, Constantin, Foias and Temam \cite{CONSTANTIN1988284} derived an upper bound on the fractal dimension of the global attractor in terms of the Landau--Lifshitz asymptotic degrees of freedom $(\ka_\eta/\ka_0)^2$.  Considering the different scaling we have obtained for $\kappa_\eta$ in the stochastic case, in this section we present numerical computations that compare the Lyapunov dimension of the attractor for the two types of forcing.

\subsection{Theory}

The {\it fractal dimension} of the global attractor $\Acal$ is 
$$D_F(\Acal) = \overline{\lim_{\delta\to 0}} \, {\frac{\ln
N_\delta}{\ln \frac{1}{\delta}}}\;,$$
where $N_\delta$ is the smallest number of
balls of radius $\delta$, with centers in $\Acal$, that cover $\Acal$.
In the deterministic case, Constantin, Foias and Temam \cite{CONSTANTIN1988284} first estimated this dimension as
\begin{equation}\label{Adegree}
D_F
\lesssim
\left(\frac{\kappa_\eta}{\kappa_0}\right)^2
\left[
1+\ln\!\left(\frac{\kappa_\eta}{\kappa_0}\right)
\right]^{1/3}.
\end{equation}
They combined that with \eqref{FMTest} to obtain
\begin{equation}\label{AGdest}
D_F
\lesssim
\Gd^{2/3}\left(1+\tfrac13\ln\Gd\right)^{1/3},
\end{equation}
which was shown in \cite{Liu93} to be achieved up to a logarithmic correction for a non-turbulent flow with a 
Marchioro-type deterministic force. 
However, under the turbulence assumptions in Theorem \ref{thm:keta4}, the estimate sharpens for a deterministic force.  Indeed, using \eqref{keta4_a} to bound the $(\ka_\eta/\ka_0)^2$ term and \eqref{FMTest} to bound 
the logarithm in \eqref{Adegree} yields
\begin{equation}\label{Asharp}
D_F
\lesssim
\left(\frac{\bkap}{\ka_0}\right)^{1/2}\Gd^{1/2}\left(\ln\Gd\right)^{7/12}.
\end{equation}

The existence of a random attractor for the stochastic NSE has been established in \cite{Crauel94,Brzezniak18}, and its finite fractal dimensionality has been proved in \cite{LangaRobinson2006,WangGuoLiuNguyen2024}, for every fixed noise amplitude. In the mixed-forcing case, Langa and Robinson \cite{LangaRobinson2006} show that, for each $\delta>0$, the bound $D_F\leq C G_f+\delta$ holds whenever the noise amplitude is below a threshold that depends on $\delta$. These results, however, do not directly provide an estimate of the form \eqref{Adegree} in terms of $\kappa_\eta$, as used here.
If such an estimate holds for the random attractor in our setting, then for purely stochastic forcing and sufficiently large $\Gs$, Theorem~\ref{Thm:pure_sto} gives
\begin{equation}\label{AGsest}
D_F\lesssim
\left(\frac{\kappa_\eta}{\kappa_0}\right)^2
\left[
1+\ln\!\left(\frac{\kappa_\eta}{\kappa_0}\right)
\right]^{1/3}
\sim
\Gs^{2/3}\left(1+\tfrac13\ln\Gs\right)^{1/3}.
\end{equation}

We wish to investigate numerically the sharpness of the deterministic upper bound \eqref{Asharp} and the corresponding conjectured stochastic upper bound \eqref{AGsest}.
Since $D_F$ is difficult to compute directly from numerical simulations, the Lyapunov dimension, which can be estimated from the Lyapunov exponents of the flow, is used as a proxy.
Let
\[
\mu_1 \ge \mu_2 \ge \cdots
\]
denote the ordered Lyapunov exponents. Define $j$ to be the largest integer satisfying
\[
\sum_{i=1}^{j}\mu_i \ge 0,
\qquad
\sum_{i=1}^{j+1}\mu_i < 0.
\]
The Lyapunov dimension is then given by
\begin{align}\label{Lformula}
D_{L}
=
j+
\frac{\displaystyle\sum_{i=1}^{j}\mu_i}
{\displaystyle |\mu_{j+1}|}.
\end{align}
This quantity measures the dimension at which infinitesimal volume elements transition from average growth to average contraction.

A fundamental conjecture of Kaplan and Yorke \cite{kaplan1979chaotic}, together with the subsequent work of Douady and Oesterl\'e \cite{douady1980dimension}, suggests that the Lyapunov dimension $D_L$ provides an estimate of the geometric dimension of the attractor. In our simulations, we compute the Lyapunov exponents numerically and use the Kaplan--Yorke formula \eqref{Lformula} to evaluate $D_L$.

\subsection{Numerical results}

Since the computation of the Lyapunov dimension $D_{L}$ is considerably more expensive than the numerical calculations presented in the previous sections, the
simulations in this section are performed at lower spatial resolutions, namely $32^2$, $64^2$, $96^2$, and $128^2$. Accordingly, we modify the forcing configuration so that both the deterministic and stochastic forcings act primarily on low Fourier modes. For the deterministic simulations, the forcing is applied on Fourier modes satisfying $\underline{\kappa}=2$ and $\overline{\kappa}=4$, with forcing magnitude $|f_0|=11.15$. For the stochastic simulations, the forcing is supported on the set
$
K
=
\Bigl\{
k=(k_x,k_y):
\ k_x,k_y\in\{0,1,2,3,4\},
\ 5 \le k_x^2+k_y^2 \le 16
\Bigr\}.
$

\begin{figure}[ht]
\centerline{
\includegraphics[width=8.2cm, height=6.5cm]{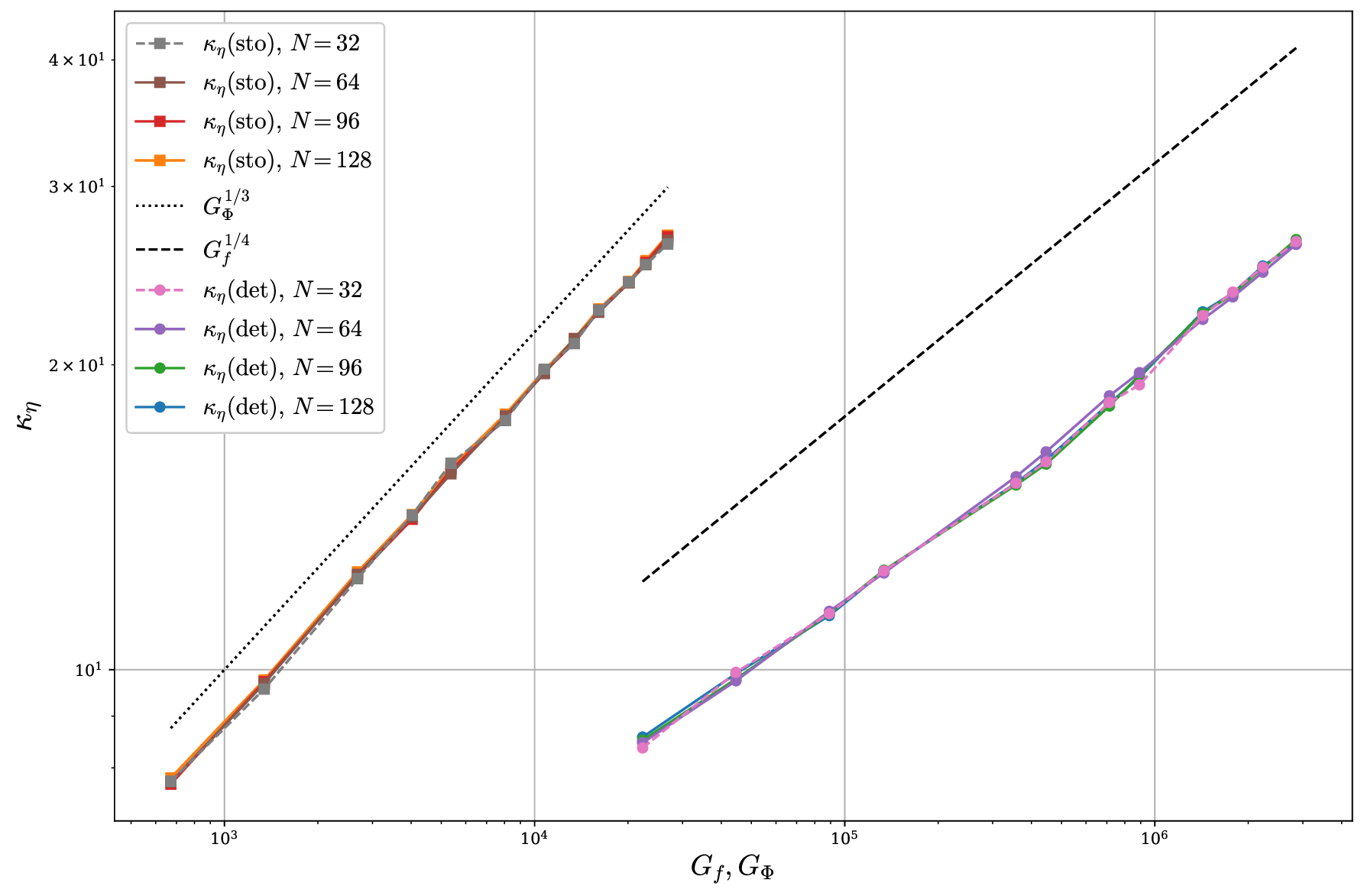}\
\includegraphics[width=8.2cm, height=6.5cm]{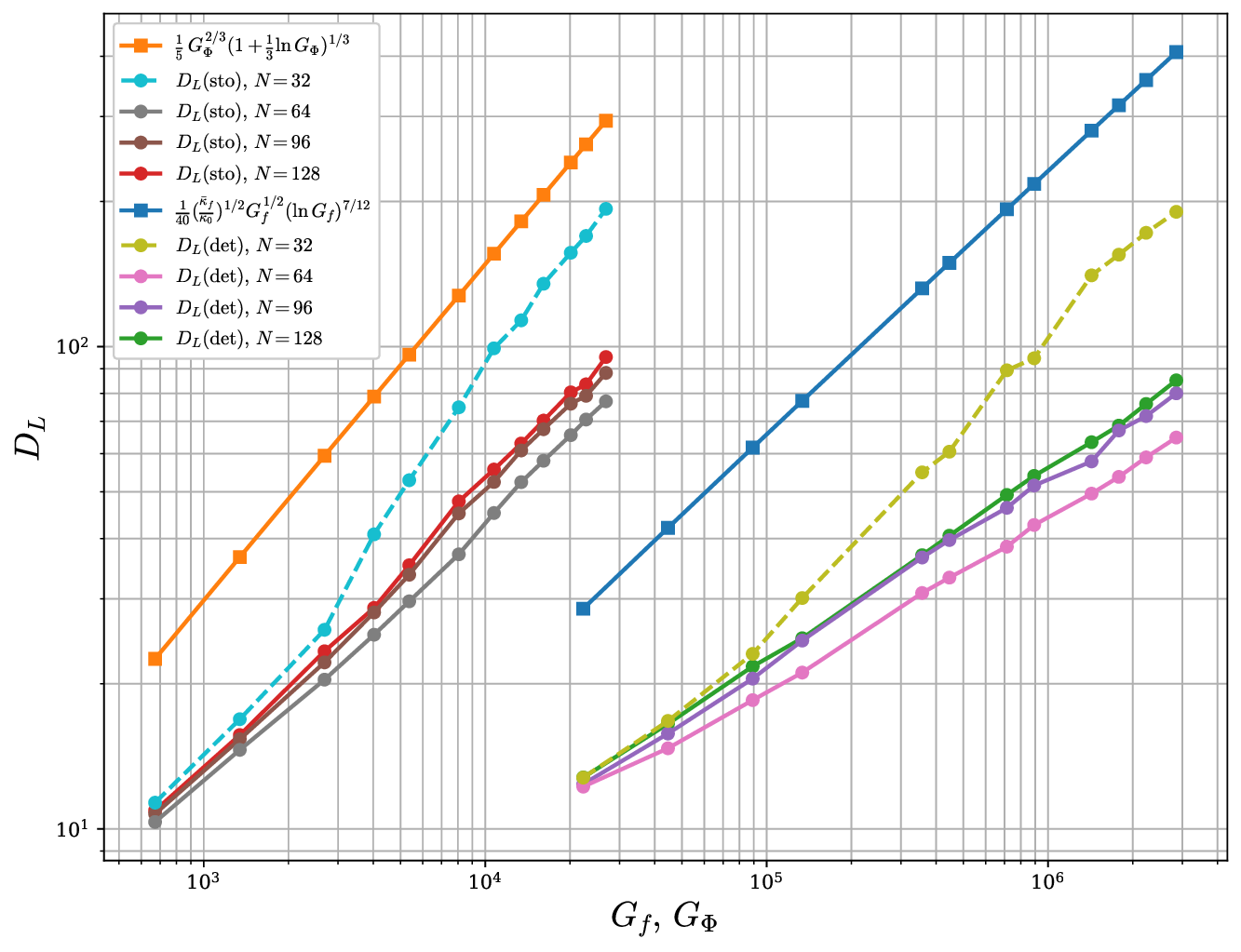}}
\caption{Left: $\kappa_\eta$ as a function of $\Gd$ and $\Gs$. Right: $D_{L}$ and comparison with \eqref{Asharp} and \eqref{AGsest}.}
\label{Fig:DKYcompare}
\end{figure}

Throughout this subsection, the viscosity is fixed at $\nu=5.0\times10^{-3}$. For each forcing regime, we consider three initial conditions: $u_0=0$ and two random initial conditions, one with $|u_0|=10$ and the other with $|u_0|=1000$. Each solution is first evolved until $t=2000$ to reach a statistically stationary regime. The Lyapunov spectrum is then computed using $300$ tangent directions over an additional time interval of approximately $200$. We reorthonormalize the tangent directions using the Gram--Schmidt method approximately once per unit of simulation time. In every simulation, the index $j$ in \eqref{Lformula} satisfies $j<300$, so the computed exponents suffice to determine $D_L$. For both deterministic and stochastic forcing, the computed values of $D_L$ and $\kappa_\eta$ are nearly identical across the three initial conditions, despite the large differences in initial energy.

In Figure~\ref{Fig:DKYcompare} (left), we compare $\kappa_\eta$ with $\Gd$ and $\Gs$. The computed values are consistent with the predicted scalings $\kappa_\eta(\mathrm{det}) \sim \Gd^{1/4}$ and $\kappa_\eta(\mathrm{sto}) \sim \Gs^{1/3}$. Consequently, $\kappa_\eta$ grows faster in the stochastic cases, suggesting faster growth of the upper-bound dimension estimate in \eqref{Adegree}.

The Lyapunov dimensions $D_L$, together with the corresponding dissipation wavenumbers $\kappa_\eta$, are shown in Figure~\ref{Fig:DKYcompare}. The simulations at resolution $32^2$ give the largest values of $D_L$, suggesting that the coarse resolution may introduce spurious unstable directions. The computed dimension is significantly smaller at $64^2$ modes, but shows little change between $96^2$ and $128^2$ modes. This provides numerical evidence that the computed Lyapunov dimensions converge as the spatial resolution is refined.  The numerically computed values of $D_L$ appear to exhibit the scaling in \eqref{AGsest}, while suggesting that the logarithmic correction in the deterministic upper bound \eqref{Asharp} may not be sharp.  As expected, the computed dimensions grow much faster with $\Gs$ than with $\Gd$.

\bibliographystyle{plain}
\bibliography{reference}

\end{document}